\documentclass[a4paper,12pt]{article}
\pdfoutput=1
\usepackage{jheppub}
\usepackage{amsmath}
\usepackage{graphicx}
\usepackage{amssymb}
\usepackage{hyperref}
\usepackage{verbatim}

\usepackage{soul}

\usepackage{booktabs}

\usepackage{color}

\DeclareTextAccent{\caron}{OT1}{20}
\DeclareTextAccent{\caron}{T1}{7}

\def\wfr{\mathfrak{w}}

\title{Molecular dynamics and holography: quasinormal spectra and transport}

\author[a]{Gianluca Gregori,}
\author[b]{Pavel K. Kovtun,}
\author[c]{Andrei O. Starinets}
\author[c,d]{and Petar Tadi\'{c}}

\affiliation[a]{Physics Department, Clarendon Laboratory, University of Oxford, \\ Parks Road,  
Oxford, OX1 3PU, UK}

\affiliation[b]{Department of Mathematics, University of Southampton, \\ Highfield Campus,
Southampton 
SO17 1BJ 
United Kingdom}

\affiliation[c]{The Rudolf Peierls Centre for Theoretical Physics, University of Oxford, \\ Parks Road,  
Oxford, OX1 3PU, UK}

\affiliation[d]{Institute for Interdisciplinary and Multidisciplinary Studies, University of\\
Montenegro, 81000 Podgorica, Montenegro}

\emailAdd{gianluca.gregori@physics.ox.ac.uk}

\emailAdd{P.Kovtun@soton.ac.uk}

\emailAdd{andrei.starinets@physics.ox.ac.uk}

\emailAdd{petar.tadic@physics.ox.ac.uk}

\abstract{
We study the complex-frequency structure of thermal correlation functions and its relation to transport using molecular dynamics (MD), kinetic theory and holography. We simulate the dynamics of 5000 particles in a classical Lennard-Jones (LJ) fluid and resolve the shear-stress autocorrelation function into a finite sum of modes over the measured time intervals. The inferred spectrum contains both purely decaying and damped oscillatory modes and is qualitatively similar to holographic quasinormal spectra at finite density. Following the motion of these modes in the complex frequency plane along isotherms in the LJ phase diagram reveals a rearrangement consistent with a pole collision near the minimum of the kinematic viscosity. The dominant contribution to the shear viscosity shifts between modes as the density increases. Both the mode dynamics and their individual contributions to transport are compared with kinetic theory and holography. We also derive analytic expressions for the time-domain symmetrised current autocorrelation functions of ${\cal N}=4$ supersymmetric Yang-Mills theory at zero and infinite coupling and of the M2-brane theory at infinite coupling, and discuss a possible frequency-domain interpolation between the two coupling limits of the ${\cal N}=4$ theory. These results support the use of MD as a laboratory for investigating quasinormal spectra and their contributions to transport beyond systems admitting a classical gravitational description.
}


\begin{document}
\maketitle
\flushbottom

\section{Introduction}
\label{intro}
Fluid dynamics \cite{LandauLifshitz1987,Kovtun:2012rj}
provides a universal effective description of matter close to
local thermodynamic equilibrium, on timescales and length scales
large compared with the relevant microscopic scales. 
The degrees of freedom in fluid dynamics are the densities
of conserved charges or their conjugate variables: the temperature,
the fluid velocity and the chemical potentials.
The constitutive relations express the stress tensor and conserved currents in terms of the latter and their derivatives.
One distinguishes
between zeroth-order, first-order and higher-order hydrodynamics
according to the highest derivative order retained in the constitutive relations. Combining these constitutive
relations with the conservation laws yields the Euler
equations at zeroth order, the Navier-Stokes equations at
first order, and higher-order equations, such as the Burnett
equations, at subsequent
orders.\footnote{A complete description of infrared correlations must also
include thermal fluctuations of the hydrodynamic fields
and their nonlinear interactions. These generate long-time
tails and corresponding non-analytic contributions in
frequency space. Modern formulations incorporate dissipation
and fluctuations within a Schwinger-Keldysh effective field
theory
\cite{Liu:2018kfw,Jain:2020HydroEFT}.}

A fundamental feature of this effective description is that the
underlying microscopic dynamics of liquids and gases is encoded in the
equation of state and the transport coefficients that enter the
derivative expansion. In principle, these quantities should be determined
from the underlying microscopic theory. In particular, transport coefficients can be
calculated using Green-Kubo formulae, which relate them
to microscopic correlation functions. For example, for an isotropic
system in $d=3$ spatial dimensions, with coordinates $x,y,z$ and
wave vector $\mathbf{q}$  chosen along the $z$-axis, $\mathbf{q}=(0,0,q)$,  the Green-Kubo formula
for the shear viscosity can be written using a single off-diagonal
stress-tensor component\footnote{We use units with $\hbar=1$, $c=1$ and $k_B=1$, unless stated otherwise.}
\begin{equation}
\eta
=
-\lim_{\omega\to0}
\frac{1}{\omega}\,
\operatorname{Im}
G^{R}_{T_{xy}T_{xy}}(\omega,\mathbf{0}),
\label{shear-visc-kubo-xy}
\end{equation}
where the retarded function is
\begin{equation}
G^{R}_{T_{xy}T_{xy}}(\omega,\mathbf{q})
=
-i\int dt\,d^3\mathbf{x}\,
e^{i\omega t-iqz}\,
\theta(t)\,
\left\langle
\left[
T_{xy}(t,\mathbf{x}),
T_{xy}(0,\mathbf{0})
\right]
\right\rangle.
\label{GK}
\end{equation}
Similar relations exist for other transport coefficients,
including those multiplying higher-derivative terms
\cite{Moore:2010bu}. When hydrodynamic fluctuations are taken into account, extracting the latter requires separating the
non-analytic fluctuation contributions from the local
terms being matched \cite{Kovtun:2011np,Kovtun:2012rj}.

For the classical systems considered below, it is also convenient
to introduce the equilibrium shear-stress autocorrelation function
at zero wave vector,
\begin{equation}
C_{xy}(t)
\equiv
\int d^3x\,
\left\langle
\delta T_{xy}(t,\mathbf x)\,
\delta T_{xy}(0,\mathbf0)
\right\rangle,
\label{Cxy-definition}
\end{equation}
where $\delta T_{xy}=T_{xy}-\langle T_{xy}\rangle$.
In an isotropic equilibrium state, $\langle T_{xy}\rangle=0$.
Its Fourier transform is related to the retarded function
by the classical fluctuation-dissipation relation\footnote{For the quantum generalisation, see Eq.~\eqref{fluc-diss}.} 
\cite{Kovtun:2012rj},
\begin{equation}
C_{xy}(\omega,\mathbf0)
\equiv
\int_{-\infty}^{\infty}dt\,e^{i\omega t}C_{xy}(t)
=
-\frac{2T}{\omega}\,
\operatorname{Im}G^R_{T_{xy}T_{xy}}(\omega,\mathbf0).
\label{Cxy-FDT}
\end{equation}
Accordingly, Eq.~\eqref{shear-visc-kubo-xy} becomes
\begin{equation}
\eta
=
\frac{1}{T}\int_0^\infty dt\,C_{xy}(t)
=
\frac{1}{2T}\, 
\lim_{\omega\to0} C_{xy}(\omega,\mathbf0).
\label{shear-visc-classical-GK}
\end{equation}

As is evident from the Green-Kubo formula
\eqref{shear-visc-kubo-xy}, the low-frequency behaviour of
$G^R_{T_{xy}T_{xy}}(\omega,\mathbf0)$ determines the shear
viscosity. However, the correlation functions appearing in the Green-Kubo formulae are of interest in their own right.
Their analytic structure carries information about collective excitations, their damping rates, and relaxation
towards equilibrium. Isolated poles describe discrete
relaxation modes, whereas branch cuts can give rise to
non-exponential decay, including hydrodynamic long-time tails
\cite{Forster1975,Kovtun:2012rj}. Following these structures in the complex frequency plane 
as temperature, density or coupling is varied provides a way
to characterise changes in the dynamics and investigate their
relation to transport.

The analytic structure of $G^R_{T_{xy}T_{xy}}(\omega,\mathbf q)$ and similar response functions can be investigated by several methods, each having its advantages and limitations. Among them are kinetic theory, molecular dynamics (MD)
and holography, used in their respective domain of applicability. The main purpose of this paper is to demonstrate the advantages of using all three approaches as complementary tools in exploring the behaviour of theoretical models of gases and liquids across the parameter space. We will focus on the response functions  at zero wave vector. Using molecular dynamics, we will show that the stress response functions of a non-relativistic liquid in which particles interact via the Lennard-Jones (LJ) potential exhibit both purely decaying and damped oscillatory modes over the measured time intervals, a feature they share with the quasinormal spectra observed in holography for relativistic theories at finite density. We shall trace the motion of these modes as we move along the isotherms of the phase diagram of the LJ liquid, from the lowest sampled densities to the
dense-liquid regime. We shall analyse the contributions of the inferred relaxation
modes to the shear viscosity and compare the change of the relaxation spectrum with the density 
dependence of the kinematic viscosity $\nu = \eta/\rho$.\footnote{Here $\rho=mn$ is the mass density,
$n$ is the number density and $m$ is the particle mass.}

Our main conclusion is that the description of thermal response in terms of quasinormal modes \cite{Berti:2009kk}, 
familiar from holographic descriptions of strongly
coupled theories \cite{Horowitz:1999jd,Birmingham:2001pj,Son:2002sd,Starinets:2002br,Kovtun:2005ev}, remains qualitatively valid for physical systems where a dual gravity description is not available.\footnote{This does not preclude the existence
of additional non-analytic structures, such as branch cuts associated with
hydrodynamic long-time tails, although our molecular dynamics simulations have not resolved such structures
within the time intervals analysed. See Section~\ref{long-time-tails} for details.}
Our conclusion resonates well with the recent investigations of the relaxation spectra in the Sachdev-Ye-Kitaev (SYK) model where similar observations were made via different methods \cite{Dodelson:2024atp,Dodelson:2026temperature}, and opens up the possibility of using molecular dynamics as a theoretical laboratory for studying the problems of relaxation and transport motivated by holography. Rather than seeking a holographic model of a particular classical fluid, we investigate which features of the spectral description remain useful in a different microscopic setting, and how the inferred modes contribute to macroscopic transport. 
For the comparison with a non-relativistic fluid, we consider relativistic theories at finite density of a conserved charge \cite{Kovtun:2012rj}.

We shall describe our MD findings in more detail below, after a brief overview of what is known about the analytic structure of $G^R_{T_{xy}T_{xy}}(\omega,\mathbf0)$ in kinetic theory and holography.

\subsection*{Kinetic theory}

The retarded shear-stress function
$G^R_{T_{xy}T_{xy}}(\omega,\mathbf0)$ has been studied in
relativistic and non-relativistic kinetic theory for dilute
or weakly interacting systems
\cite{Romatschke:2015gic,Kurkela:2017xis,Moore:2018mma,
Bajec:2024jez,Brants:2024wrx,Rocha:2024cge,
Gavassino:2024rck,Gavassino:2026zsz}.
The standard dilute-gas closure of the BBGKY hierarchy yields
the Boltzmann equation for the one-particle distribution
function $f$
\cite{Bogolyubov1946Kinetic,CercignaniIllnerPulvirenti1994}.
For a spatially homogeneous system, this equation is
$\partial_t f=I[f]$, where the collision integral $I[f]$
depends on the distribution at the same moment of  time, without time
derivatives or dependence on its history.
Linearising about equilibrium, $f=f_0+\delta f$, gives
\begin{equation}
\partial_t\delta f=-\mathcal C\,\delta f,
\qquad
I[f_0+\delta f]=-\mathcal C\,\delta f+O(\delta f^2),
\end{equation}
which defines the linearised collision operator $\mathcal C$.
For collision terms satisfying detailed balance, $\mathcal C$
is self-adjoint and non-negative in the appropriate
equilibrium-weighted inner product, for both classical
and quantum statistics
\cite{MR1313028,CercignaniIllnerPulvirenti1994}, \cite{Moore:2018mma}.
Thus, its relaxation rates $\Gamma$ are real and
non-negative: each mode evolves as $e^{-\Gamma t}$ and has
frequency $\omega=-i\Gamma$.
Consequently, relaxation poles and possible cuts in the
kinetic shear response lie on the non-positive imaginary
frequency axis.\footnote{At non-zero wave vector, the
streaming term can produce propagating modes, such as sound.}
The off-axis poles we find in the MD and holographic response
functions discussed below therefore reflect dynamics beyond
this homogeneous Boltzmann approximation.

\begin{figure}[t]
\centering
\includegraphics[width=0.65\textwidth]{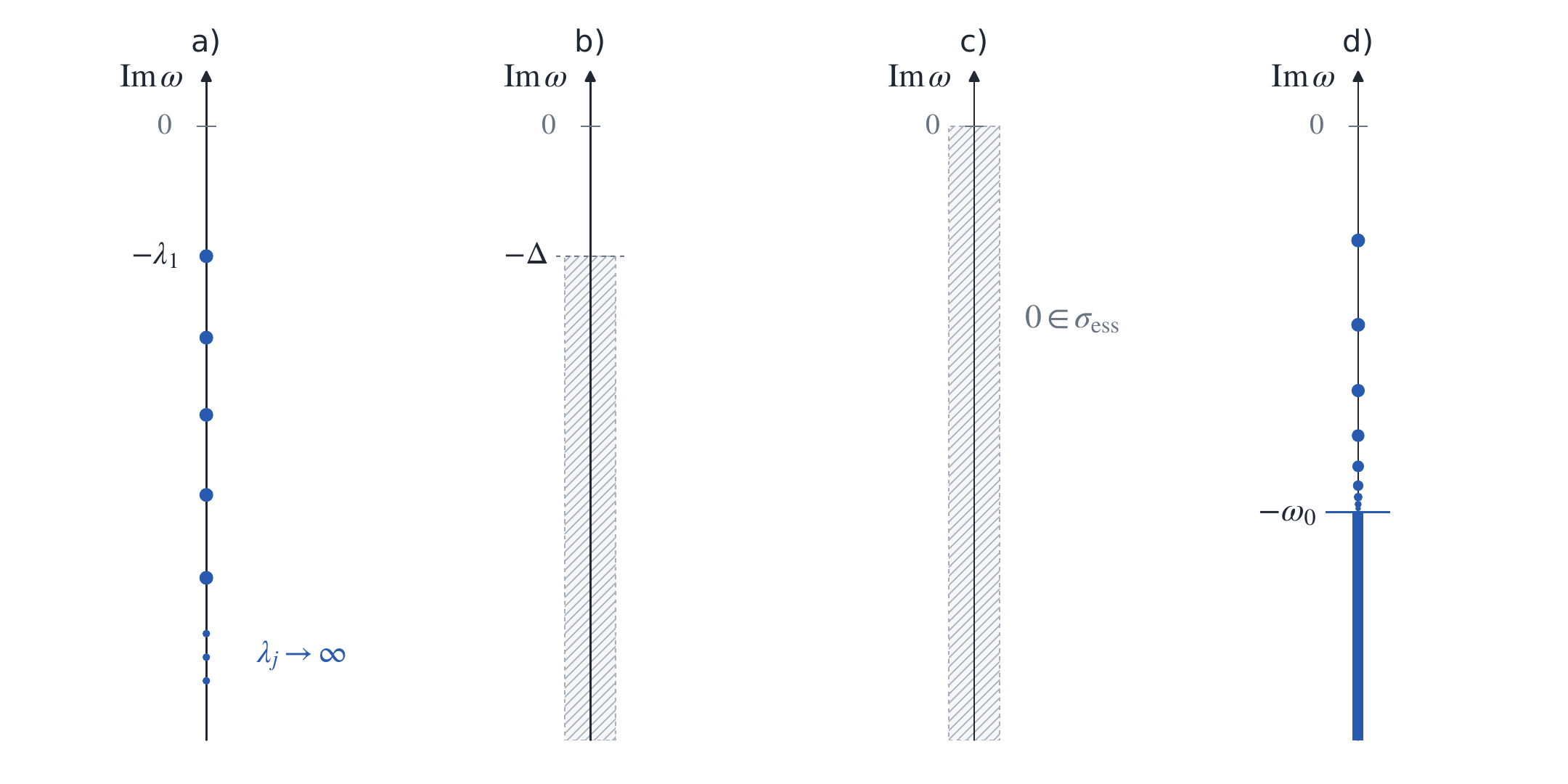}
\caption{
Schematic spectra of the homogeneous linearised Boltzmann collision
operator for a single-component gas in three dimensions, represented
as relaxation frequencies $\omega=-i\lambda$:
a) $p>2$, b) $p=2$, c) $1<p<2$ and d) hard spheres. Panels a)-c) refer to the repulsive potential
$V(r)\propto r^{-p}$ without Grad's angular cutoff.
In panels b) and c), the detailed spectral decomposition
within the shaded regions is not known.
The five zero modes of the operator (the hydrodynamic modes with $q=0$) are not
shown. Only modes with
non-zero shear-stress weight contribute to $C_{xy}(t)$.
}
\label{spectra}
\end{figure}

In classical kinetic theory, the spectrum of the linearised collision
operator has been studied extensively
\cite{cercignani1975theory,Cercignani1990Mathematical}.
Both discrete and continuous spectra occur
\cite{Grad1964Theory,MR155541,Skvortsov1967Spectrum,
Skvortsov1965Propagation,cercignani1975theory,
Cercignani1990Mathematical,MR151255,MR1313028}
(see Fig.~\ref{spectra}). A few results are known analytically. A simple example is provided by the Lorentz limit of the
linear Boltzmann equation, describing classical test
particles scattering elastically from fixed, infinitely
massive centres, with collisions among the test particles
neglected. For the repulsive particle-centre interaction
$V(r)=\epsilon\sigma^4/r^4$, the angular collision operator
at fixed particle speed has a discrete spectrum, with
eigenfunctions $Y_{\ell m}(\widehat{\mathbf p})$, where
$\widehat{\mathbf p}$ is the direction of the particle
momentum. For this potential, the angular relaxation rates
are independent of speed \cite{LacknerPosch1987}.
At zero wave vector, the shear stress probes only the
$\ell=2$ angular sector, so averaging over particle speeds
still gives a single relaxation rate and a lower-half-plane
pole at
$\omega=\omega_*\approx
-i\,8.22208\,n_s\sigma^2\sqrt{\epsilon/m}$,
where $n_s$ is the number density of fixed scattering centres
and $m$ is the mass of a mobile particle.
The homogeneous kinetic shear-stress autocorrelation function
$C_{xy}(t)$ therefore has the simple form:
\begin{equation}
C_{xy}(t)=C_{xy}(0)e^{-i\omega_*|t|}\,.
\end{equation}
Its Fourier image,
\begin{equation}
C_{xy}(\omega,0)
=
\frac{2i\omega_*\,C_{xy}(0)}{\omega^2-\omega_*^2},
\end{equation}
 has poles
at $\omega=\pm\omega_*$, whereas the retarded function has
the relaxation pole at $\omega=\omega_*$ in the lower half-plane.

We now consider a dilute, single-component classical gas in
three dimensions, whose particles interact with one another
through a repulsive pair potential $V(r)\propto r^{-p}$,
where $r$ is the interparticle separation.\footnote{For these potentials, we retain the small-angle singularity
of the collision kernel due to grazing collisions.
Grad's angular cutoff would regularise this singularity
so that the total scattering cross section at fixed relative
speed is finite~\cite{Grad:1963,MouhotStrain2007Spectral}.}
For $p>2$, the linearised operator has a purely discrete
spectrum
\cite{Pao1974Boltzmann1,Pao1974Boltzmann2,
MouhotStrain2007Spectral}
(see Fig.~\ref{spectra}(a)).
The positive eigenvalues correspond to relaxation frequencies
$\omega_k^{(p)}=-i\lambda_k^{(p)}$, leading to the mode decomposition
\begin{equation}
C_{xy}(t)
=
C_{xy}(0)
\sum_{k=1}^{\infty}
w_k^{(p)}
e^{-\lambda_k^{(p)}|t|},
\label{eq:boltzmann-modes}
\end{equation}
where the sum runs over the $\ell =2$ eigenmodes and
$w_k^{(p)}\geq0$ are their spectral weights,
normalised by $\sum_k w_k^{(p)}=1$.
Some of these weights may vanish.
In particular, for Maxwell molecules ($p=4$), the perturbation that carries the shear stress,
$\delta f\propto v_xv_yf_0$, is itself an eigenfunction of
$\mathcal C$, and only one relaxation rate contributes,
although the full collision operator has infinitely many
discrete eigenvalues. For $p=2$, the spectrum $\sigma(\mathcal C)$ of the linearised collision operator
has a gap $\Delta>0$ (see Fig.~\ref{spectra}(b)) 
\cite{MouhotStrain2007Spectral,GressmanStrain2011},
\begin{equation}
\sigma(\mathcal C)
\subset \{0\}\cup[\Delta,\infty).
\end{equation}
The shear-stress autocorrelation function thus  is a weighted superposition
of exponential decays,
\begin{equation}
C_{xy}(t)
=
C_{xy}(0)
\int_{[\Delta,\infty)}
e^{-\lambda|t|}
\,d\mu_{xy}^{(2)}(\lambda).
\end{equation}
For $1<p<2$, there is no positive gap: the collision operator
has non-zero relaxation rates arbitrarily close to zero
(see Fig.~\ref{spectra}(c)) \cite{GressmanStrain2011}.
The corresponding representation is
\begin{equation}
C_{xy}(t)
=
C_{xy}(0)
\int_{(0,\infty)}
e^{-\lambda|t|}
\,d\mu_{xy}^{(p)}(\lambda).
\end{equation}
Here $d\mu_{xy}^{(p)}$ specifies the relative contribution
of different relaxation rates to the shear-stress
autocorrelation. For example, a discrete mode with relaxation rate
$\lambda_k$ and weight $w_k$ contributes the term
$w_k\,\delta(\lambda-\lambda_k)\,d\lambda$
to $d\mu_{xy}^{(p)}(\lambda)$.
The same notation also accommodates a continuous
distribution of relaxation rates. The gap results cited above do not determine whether the
spectrum for $p\leq2$ consists of individual modes,
a continuum, or both. We also note that the contribution of modes  to $C_{xy}$
depends on the overlap of the corresponding modes with
the shear stress. In particular, the five zero modes
associated with conservation of particle number, momentum
and energy have zero weight, since the shear stress is
orthogonal to them.

For a gas of hard spheres,\footnote{The hard-sphere model
formally corresponds to $p\to\infty$, but the limit is
singular.}
the linearised collision operator has a continuous band of
relaxation rates $\lambda\geq\omega_0$, where $\omega_0>0$.
In the $\ell=2$ sector relevant to shear stress, it also has
infinitely many discrete eigenvalues below the band \cite{Klaus1976}:
\begin{equation}
0<\lambda_1\leq\lambda_2\leq\cdots<\omega_0,
\qquad
\lim_{k\to\infty}\lambda_k=\omega_0.
\end{equation}
Figure~\ref{spectra}(d) shows the corresponding frequencies
$\omega=-i\lambda$. The band extends down the imaginary axis
from $\omega=-i\omega_0$, while the discrete frequencies
$\omega_k=-i\lambda_k$ lie between the origin and the band,
accumulating at its upper edge from above.

The shear-stress autocorrelation function therefore takes the form
\begin{equation}
\frac{C_{xy}(t)}{C_{xy}(0)}
=
\sum_{k=1}^{\infty} w_k e^{-\lambda_k|t|}
+
\int_{[\omega_0,\infty)}
e^{-\lambda|t|}\,d\mu_{xy}^{\mathrm{cont}}(\lambda).
\end{equation}
\begin{figure}[ht]
\centering
\includegraphics[width=0.45\textwidth]{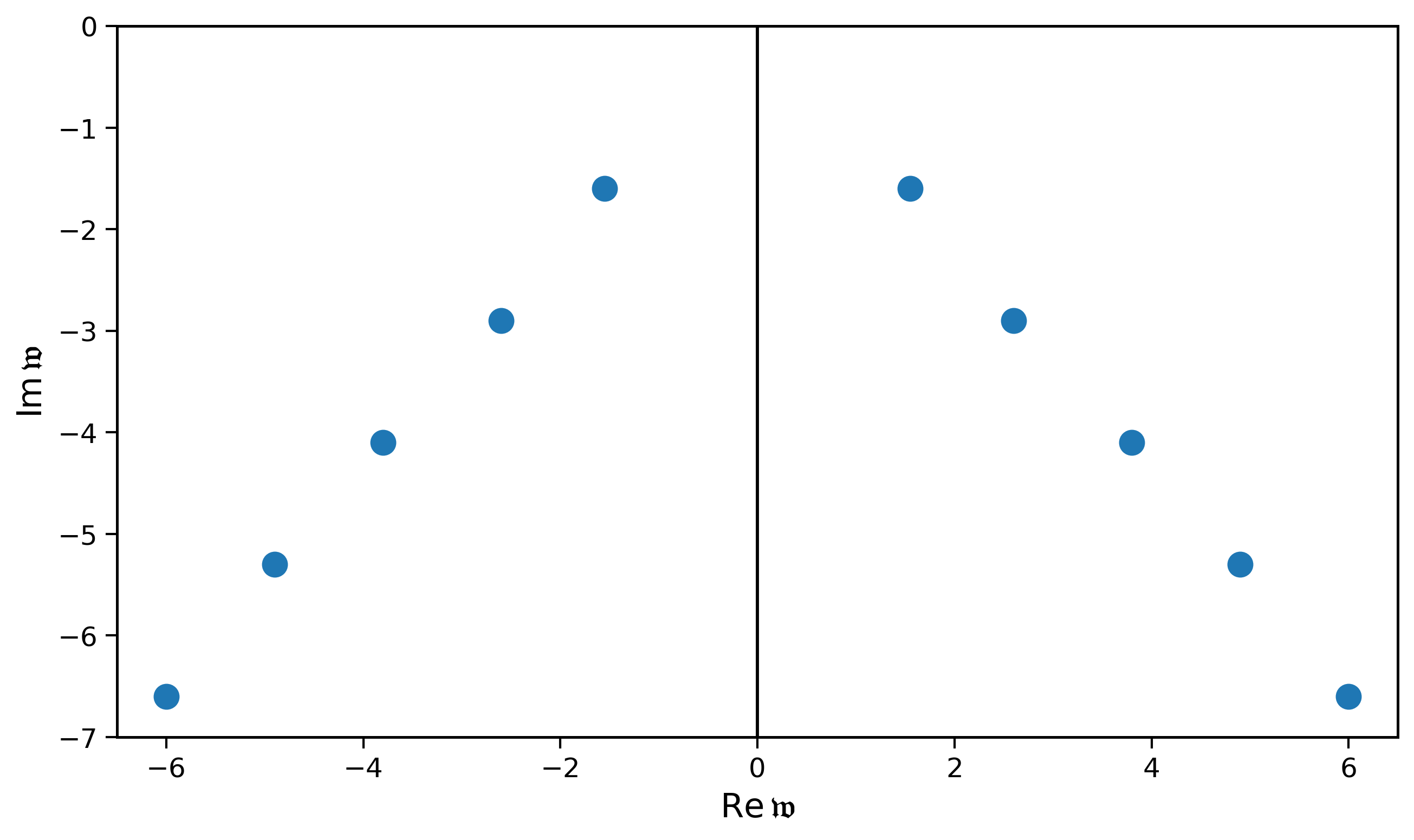}
\hspace{0.05\textwidth}
\includegraphics[width=0.45\textwidth]{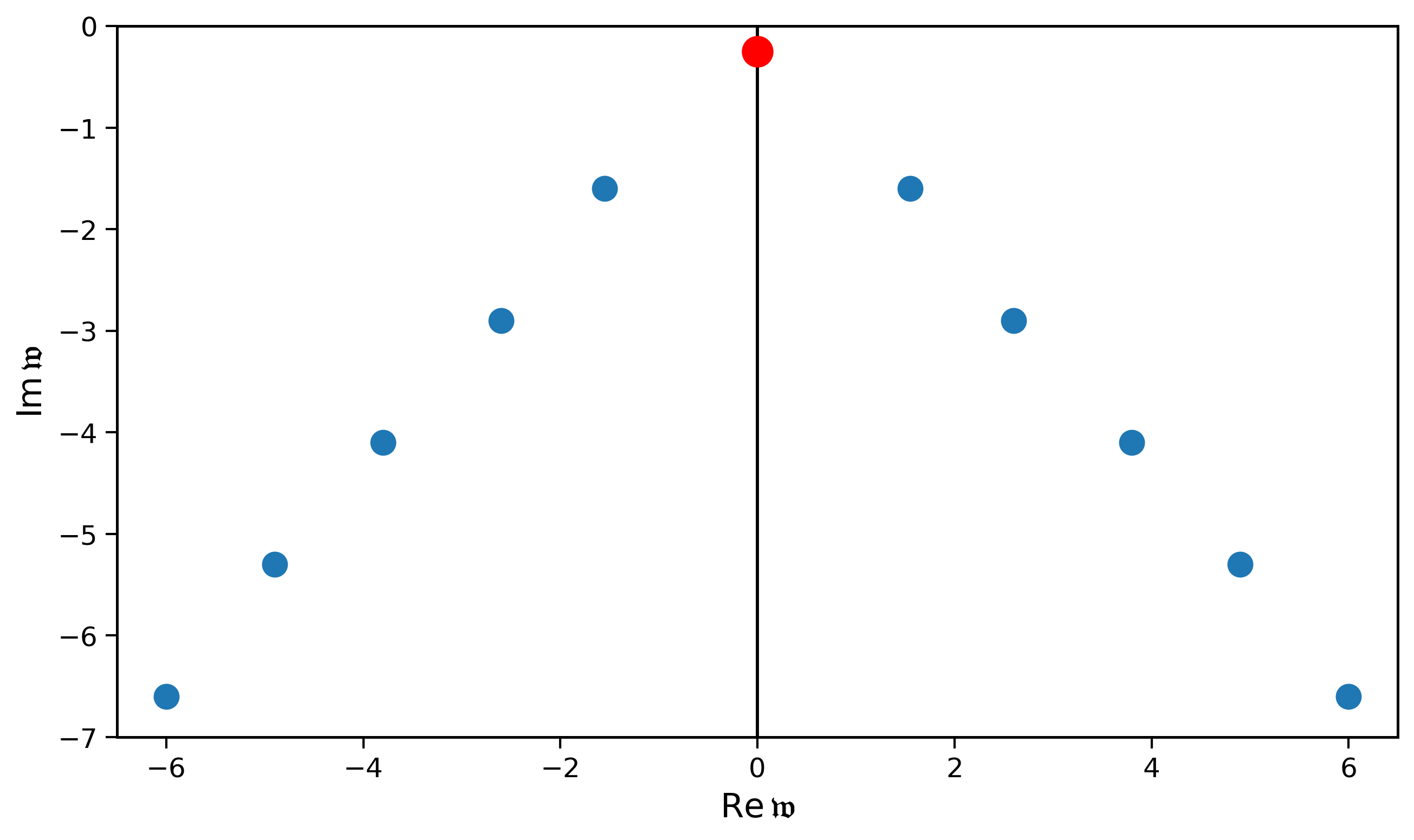}
\caption{{\small
Poles of the retarded two-point correlation function of components
of the energy-momentum tensor,
$G^{R}_{T_{ij}T_{ij}}(\omega,\mathbf{q})$, in the complex plane of
the normalised frequency $\wfr=\omega/(2\pi T)$, at fixed
$\mathbf{q}$, for ${\cal N}=4$ $SU(N_c)$ SYM in the limit of
infinite $N_c$ and infinite 't Hooft coupling, obtained from its
holographic dual \cite{Starinets:2002br,Nunez:2003eq,Kovtun:2005ev}. The retarded function is evaluated in an equilibrium
state at finite temperature $T$ and zero chemical potentials for the $R$-charges.
The left panel shows the poles of the retarded function of transverse
stress components, $G^{R}_{T_{xy}T_{xy}}(\omega,\mathbf{q})$ at $\mathbf{q}=0$.
The right panel shows the corresponding poles for the mixed
transverse-longitudinal components,
$G^{R}_{T_{xz}T_{xz}}(\omega,\mathbf{q})$ at non-vanishing spatial momentum $|\mathbf{q}|\ll 2\pi T$. The uppermost red
point is the hydrodynamic shear momentum-diffusion pole approaching the origin in the limit $|\mathbf{q}|\to 0$.
}}
\label{scalar-qnm-spectrum-example-basic}
\end{figure}
Here $w_k\geq0$ is the shear-stress spectral weight of the
discrete mode with rate $\lambda_k$. The measure
$d\mu_{xy}^{\mathrm{cont}}$ gives the shear-stress spectral
weight in the band. To our knowledge, this measure is not
known in closed analytic form.

For the LJ interaction, we are not aware of a complete
characterisation of the relaxation spectrum of the
linearised Boltzmann collision operator. For the full, untruncated potential, a discrete spectrum
is plausible by analogy with the non-cutoff inverse-power
models above, although this expectation requires a separate
mathematical justification.
This analogy, however, does not establish discreteness for the
finite-range LJTS potential used in our MD simulations.

The analytic structure of the shear stress response function has also been investigated
in finite-temperature quantum field theory using kinetic theory.
For a massless
scalar quantum field theory with a $\lambda\phi^4$
interaction, the leading-order kinetic-theory
analysis at weak but non-zero coupling provided numerical evidence
for a branch cut in the retarded stress-stress function
$G^R_{T_{xy}T_{xy}}(\omega,\mathbf{0})$ along the negative
imaginary frequency axis \cite{Moore:2018mma}. The analysis suggests
that the cut extends to the origin with an exponentially small
discontinuity near $\omega=0$, reflecting the increasingly slow
relaxation of rare, high-energy particles. A relaxation parameter
chosen to reproduce the low-frequency response therefore need not
correspond to the lifetime $\tau_R$ of an isolated microscopic
excitation: instead, the response may reflect a continuum of
stress-relaxation processes. Nevertheless, the spectral weight
relevant for shear viscosity is concentrated over a relatively
narrow range of decay rates. 
\begin{figure}[ht]
\centering
\includegraphics[width=0.45\textwidth]{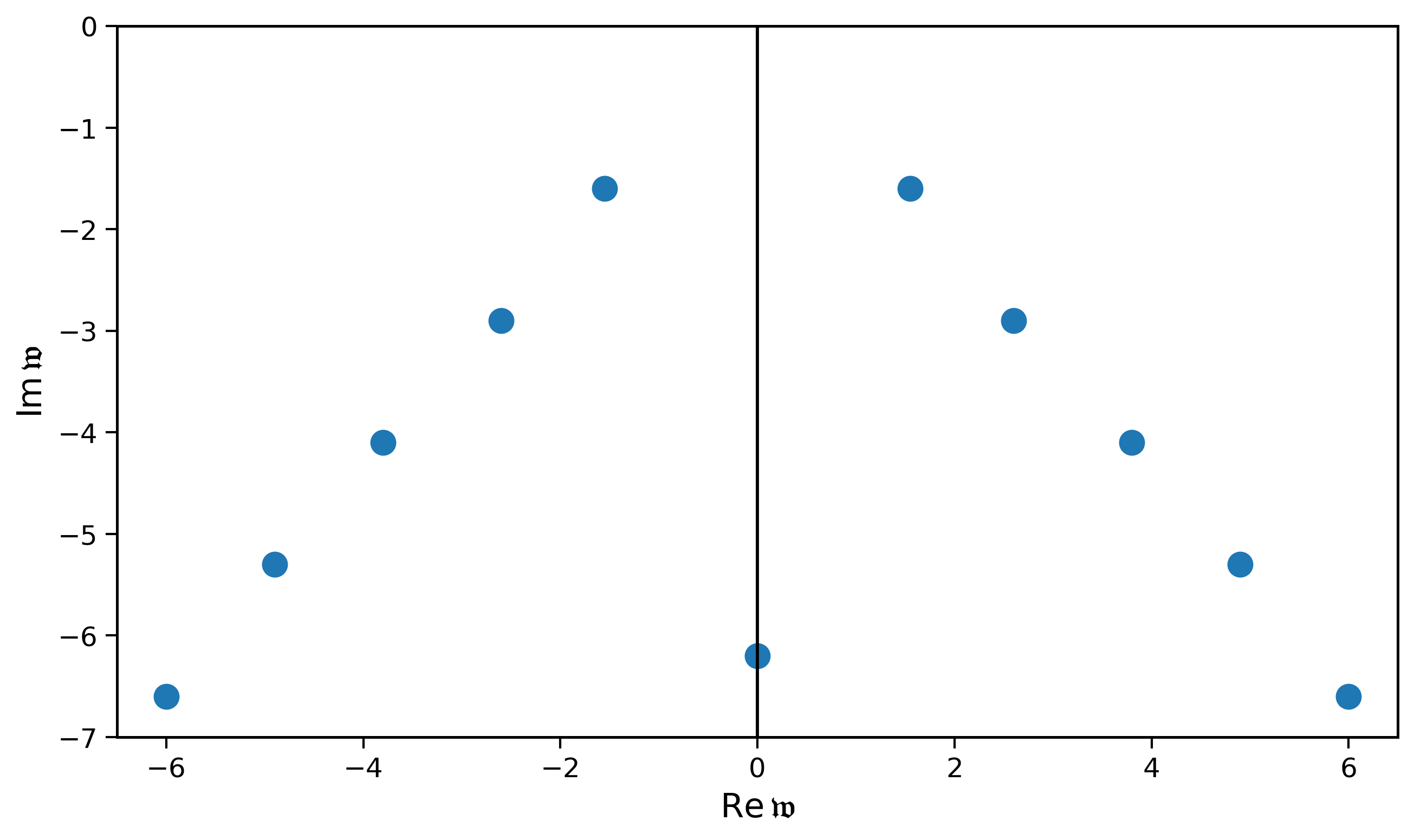}
\hspace{0.05\textwidth}
\includegraphics[width=0.45\textwidth]{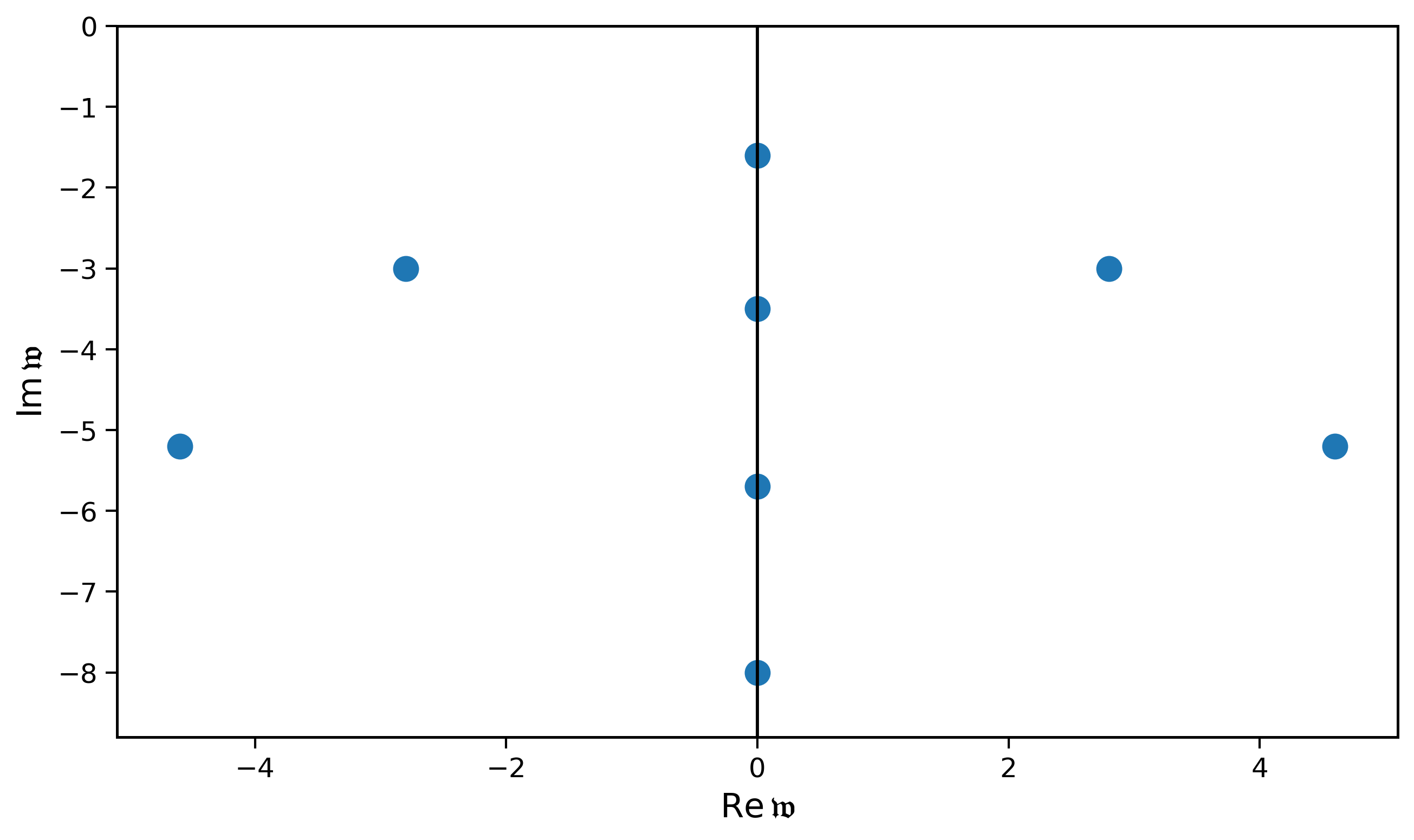}
\caption{{\small
Poles of the retarded two-point correlation function of transverse
stress components, $G^{R}_{T_{xy}T_{xy}}(\omega,\mathbf{q})$, in
the complex frequency plane at $\mathbf{q}=0$, for
${\cal N}=4$ $SU(N_c)$ SYM in the limit of infinite $N_c$ and
infinite 't Hooft coupling, obtained from its holographic dual.
The retarded function is evaluated in an equilibrium state at finite
temperature $T$ and three equal chemical potentials $\mu_1=\mu_2=\mu_3 \equiv \mu$ conjugate to
the three globally conserved Cartan $R$-charges \cite{IvoKovtunStarinets:toappear}. The left and right panels
correspond to $\mu/T \approx 1.86$ and $\mu/T \approx 6.16$, respectively,  in the thermodynamically stable phase $\mu/T < 
2\pi \sqrt{2}\approx 8.89$.
}}
\label{scalar-qnm-spectrum-example-1}
\end{figure}
Such a concentration may provide a
pole-like effective relaxation scale without implying the existence
of an isolated relaxation pole. Complementing the analysis in ref.~\cite{Moore:2018mma}, the authors 
of ref.~\cite{Rocha:2024cge} studied the spatially homogeneous
shear-stress response of massless scalar particles with classical
Boltzmann statistics and the tree-level $\lambda\phi^4$
scattering cross-section.  Using the analytically known eigensystem of the covariant
collision term, they obtained numerical and analytical
evidence for a branch cut extending to the origin along
the imaginary frequency axis.
The underlying
mechanism is the decreasing scattering cross-section at high
energies, which permits arbitrarily slow relaxation of high-energy
excitations. Their result therefore demonstrates that this
non-analytic structure can arise already in classical kinetic
theory and does not require quantum statistics. 
Ref.~\cite{Gavassino:2024rck} explored the mechanism underlying
these long-lived excitations more generally, establishing   
criteria for the absence of a non-hydrodynamic spectral gap in
relativistic kinetic theory. For a
broad class of scattering cross-sections that decrease at high
energies, including that of the classical massless $\lambda\phi^4$
gas, it shows that non-hydrodynamic relaxation rates accumulate at
zero. Physically, this reflects the increasingly slow equilibration
of high-energy particles.

\subsection*{Holography}

In recent years, an approach known as gauge-string duality, or
holography
\cite{Aharony:1999ti,Ammon:2015wua,CasalderreySolana:2014,Son:2002sd,Zaanen:2015oix,Hartnoll:2018xx},
has been used to compute transport coefficients and correlation
functions for a class of strongly interacting fluids. These systems
are described by quantum field theory (QFT) and can be viewed as
relatives of quantum chromodynamics (QCD), the theory of the strong
interaction. Among them is ${\cal N}=4$ $SU(N_c)$ supersymmetric
Yang-Mills (SYM) theory in $3+1$ spacetime dimensions, whose
perturbative field content comprises gauge fields, scalars and
fermions, with equal numbers of bosonic and fermionic degrees of
freedom. The theory is supersymmetric and conformally invariant.
Consequently, its gauge coupling $g_{\mathrm{YM}}$
is independent of the energy scale, unlike the coupling in QCD, and
can be chosen as a constant parameter. In the limit of large $N_c$
considered in holography, the relevant parameter is the 't Hooft coupling,
$\lambda=g_{\mathrm{YM}}^2N_c$.

For the ratio of the shear
viscosity to the entropy density in this theory at finite temperature
and zero chemical potential, holography gives the following
strong-coupling expansion in the limit $N_c\to\infty$, for
$\lambda\gg1$ \cite{Policastro:2001yc,Kovtun:2003wp,Buchel:2004di,Buchel:2008sh}:
\begin{equation}
\frac{\eta}{s}
=
\frac{\eta T}{\epsilon+P}
=
\frac{\hbar}{4\pi k_B}
\left[
1+\frac{15\,\zeta(3)}{\lambda^{3/2}}
+\cdots
\right],
\label{visc-s-ratio}
\end{equation}
where $\zeta(3)\approx1.202\ldots$ is Ap\'{e}ry's constant,
$\epsilon$ is the energy density and $P$ is the pressure, with
$\epsilon+P=sT$ at zero chemical potential. Similar results are known
for other transport coefficients, including second-order
coefficients, in ${\cal N}=4$ SYM and other theories \cite{Baier:2007ix, Bhattacharyya:2007vjd, Buchel:2008bz, Grozdanov:2014kva, Grozdanov:2016fkt}.
At finite density\footnote{By ``finite density'' we mean the density $n=n_1=n_2=n_3$ of the three
	equal conserved $R$-charges in ${\cal N}=4$ $SU(N_c)$ SYM theory.}
 $n$, the ratio $\eta/s$ remains equal to
$\hbar/(4\pi k_B)$ at leading order in the strong-coupling expansion.
For the dimensionless (in natural units) combination $\eta T/(\epsilon+P)$,
whose ratio to $T$ enters the shear-mode dispersion relation,
we instead find
\begin{equation}
\frac{\eta T}{\epsilon+P}
=
\frac{\hbar}{4\pi k_B}
F\!\left(\frac{n}{T^3}\right),
\end{equation}
where $F$ is a known function \cite{Son:2006em, IvoKovtunStarinets:toappear}. Its dependence on the single ratio
$n/T^3$ reflects the conformal invariance of ${\cal N}=4$ SYM.  In
non-conformal holographic theories other scales enter.

Holographic duality
allows us to investigate the analytic structure of correlation
functions through the dual gravitational description. At large
\hbox{'t Hooft} coupling, their singularities form a distinct pattern
of poles  \cite{Starinets:2002br}, with the gapless hydrodynamic poles readily identifiable
(see Fig.~\ref{scalar-qnm-spectrum-example-basic}) \cite{Nunez:2003eq, Kovtun:2005ev}. At zero density,\footnote{
In a relativistic theory, this means that positive and negative
contributions to the globally conserved charge balance, for example,
through equal populations of particles and antiparticles.
}
the distribution of poles of the stress-stress retarded function 
$G^{R}_{T_{xy}T_{xy}}(\omega,\mathbf{q})$ entering the
Green-Kubo formula is particularly simple \cite{Starinets:2002br} (see the left panel of
Fig.~\ref{scalar-qnm-spectrum-example-basic}).
At non-zero density,
this distribution is supplemented by poles on the imaginary axis,
which move upwards as the density increases \cite{IvoKovtunStarinets:toappear} (see
Fig.~\ref{scalar-qnm-spectrum-example-1}). 
In principle, all the
poles of this stress-stress retarded function contribute to
$\operatorname{Im}G^{R}_{T_{xy}T_{xy}}(\omega,\mathbf{0})$ and
hence to the viscosity. Poles close to the real axis can give large contributions to viscosity,
provided that their residues are not suppressed. 

Holography also provides several analytic examples of the two-point correlation functions at infinite coupling. 
Although an exact analytic expression for the stress-stress retarded function $G^R_{T_{xy}T_{xy}}(\omega,\mathbf0)$ in
${\cal N}=4$ SYM is not known, the retarded function
of transverse components of the conserved $R$-current
at zero chemical potential, in the limits of infinite
$N_c$ and infinite 't Hooft coupling, is \cite{Myers:2007we}
\begin{equation}
G^R_{J_xJ_x}(\omega,\mathbf{0})
=
\frac{N_c^2T^2}{8}
\left\{
i\wfr+\wfr^2
\left[
\psi\!\left(\frac{(1-i)\wfr}{2}\right)
+
\psi\!\left(-\frac{(1+i)\wfr}{2}\right)
\right]
\right\},
\label{analytic-corr}
\end{equation}
where $\psi$ is the digamma function and $\wfr = \hbar \omega/2\pi k_B T$. The retarded function \eqref{analytic-corr} has poles at $\wfr_n=n(\pm1-i)$, where
$n=1,2,\ldots$. The analytic structure of
$G^R_{T_{xy}T_{xy}}(\omega,\mathbf{0})$, determined numerically,
is very similar. We discuss this result and another analytic
example in $2+1$ dimensions in greater detail in
Section~\ref{holography_results}, to establish a connection with
the MD results. These correlation functions have isolated poles rather than
branch cuts, even at finite wave vector. For comparison, at zero chemical potential and zero 't Hooft
coupling, the retarded $R$-current correlator at non-zero frequency follows from the free scalar and fermion spectral
functions  \cite{Teaney:2006nc,Caron-Huot:2006pee}. We find,
for arbitrary $N_c$:
\begin{equation}
G^{R}_{J_xJ_x}(\omega,\mathbf{0})
=
\frac{(N_c^2-1)T^2}{12}
\Bigl\{
\wfr^2\Bigl[
\psi\bigl(1-\frac{i\wfr}{2}\bigr)
+2\psi\bigl(\frac{1-i\wfr}{2}\bigr)
\Bigr]-i\wfr
\Bigr\},
\label{eq:free-n4-current-retarded}
\end{equation}
where $\wfr=\omega/(2\pi T)\neq 0$ and a real contact term
proportional to $\omega^2$ has been omitted.
This function has simple poles at $\wfr_n=-in$,
$n=1,2,\ldots$, with even and odd $n$ arising from the
scalar and fermion sectors, respectively.
The ballistic contribution at zero frequency, which gives
a delta function in the conductivity, must be treated
separately.
\begin{figure}[t]
\centering
\includegraphics[width=0.65\textwidth]{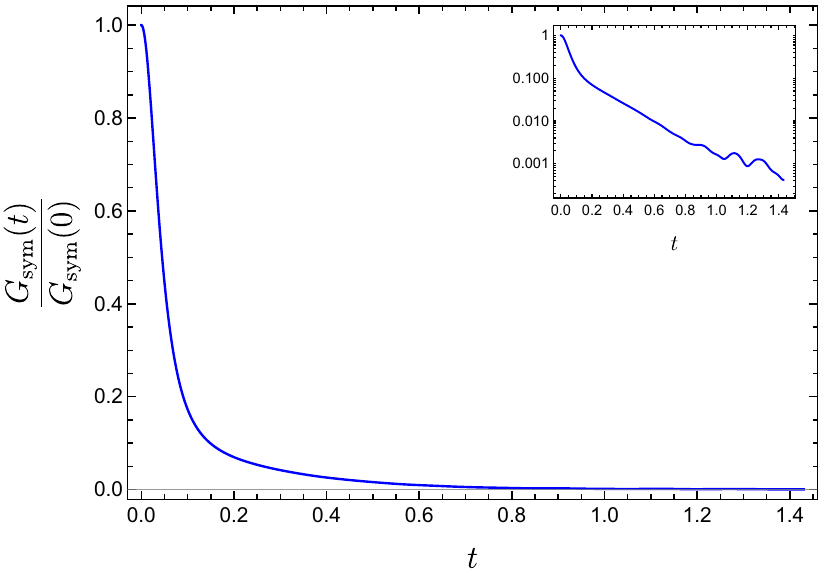}
\caption{Normalised shear-stress autocorrelation function $G_{\rm sym}(t)/G_{\rm sym}(0)$ measured in molecular dynamics simulations of the Lennard-Jones fluid at the phase diagram point with the density and temperature given by $n^*=0.45$, $T^*=2.30$. The curve is the average over the three off-diagonal stress components and $24$ independent trajectories, shown up to the time at which the statistical error becomes comparable to the signal. The inset shows the same function on a logarithmic scale, where a fast initial decay is followed by an approximately exponential tail. Time is in Lennard-Jones units, defined in Section~\ref{subsec:LJTSmodel}. The function is even in time, $G_{\rm sym}(-t)=G_{\rm sym}(t)$.
}
\label{md-corr}
\end{figure}

\subsection*{Molecular dynamics}

Classical molecular dynamics (MD)
determines real-time particle trajectories by numerically
integrating Newton's equations for a specified interaction
potential, such as the Lennard-Jones potential
\cite{AllenTildesley2017,HansenMcDonald2013}.
\begin{figure}[ht]
\centering
\includegraphics[width=0.45\textwidth]{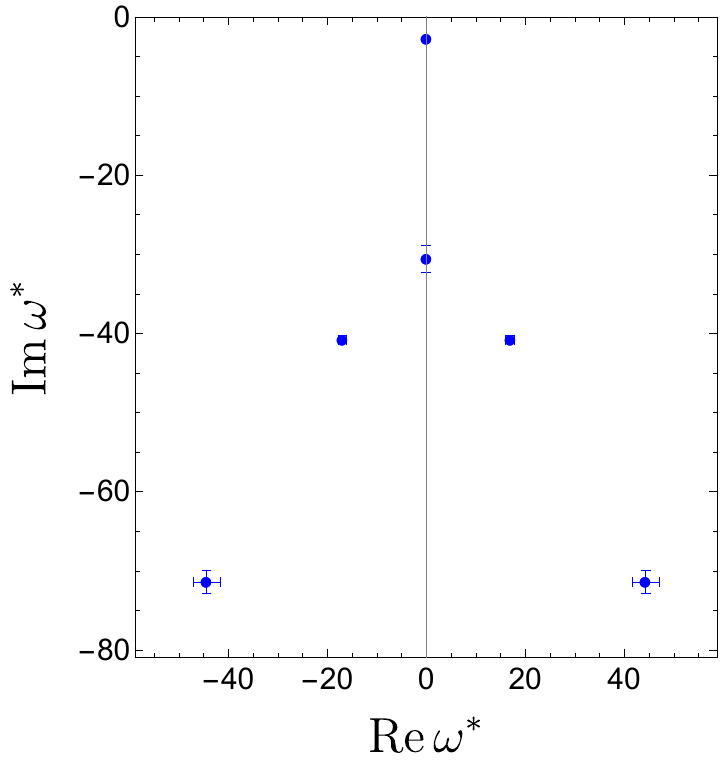}
\hspace{0.05\textwidth}
\includegraphics[width=0.45\textwidth]{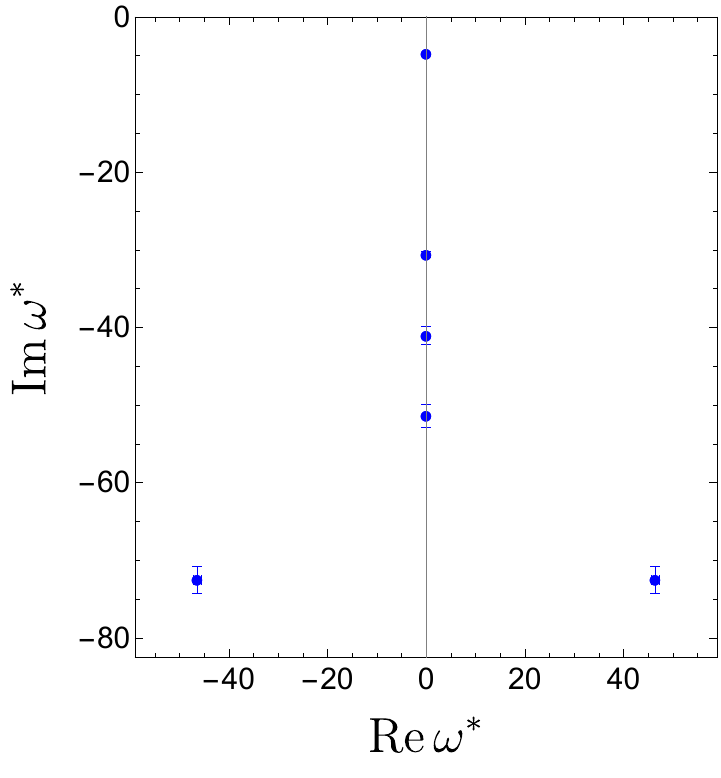}
\caption{{\small
Inferred relaxation poles of the retarded shear-stress
function $G^R_{T_{xy}T_{xy}}(\omega,\mathbf0)$
for the Lennard-Jones fluid at temperature $T^*\simeq2.3$. The left and right panels correspond to densities
$n^*=0.28$ and $n^*=0.45$, respectively.  The latter is the state
shown in Fig.~\ref{md-corr}. The starred units for density and temperature used in the plots are defined in Sec.~\ref{subsec:LJTSmodel}.
}}
\label{scalar-qnm-spectrum-example-md}
\end{figure}
The resulting trajectories provide access to equilibrium
structure, time-dependent correlations and transport
coefficients in both dilute and dense systems.
Its predictive accuracy for real materials depends on the
adequacy of the classical interaction model.
MD has a long record of successful transport calculations.
Early simulations of liquid argon reproduced its structure
and self-diffusion with reasonable accuracy \cite{Rahman1964}.
Subsequent studies determined the viscosity of the
Lennard-Jones fluid over broad ranges of temperature and
density \cite{MeierLaeseckeKabelac:2004}. Lennard-Jones models with parameters fitted to
vapour-liquid equilibrium data alone have also yielded
shear viscosities and thermal conductivities in good
agreement with experiment for noble gases, methane and
selected binary mixtures \cite{FernandezVrabecHasse2004}. Transport coefficients can be obtained from equilibrium
fluctuations through Green-Kubo relations
\cite{BoonYip1991}, or from the response to weak imposed
flows or gradients in non-equilibrium simulations
\cite{AllenTildesley2017}.
Here we use the equilibrium approach.
In a periodic box of volume $V$, the natural observable
is the volume-averaged stress
$\Pi_{xy}(t)\equiv V^{-1}\int_V d^3x\,T_{xy}(t,\mathbf x)$,
whose microscopic expression is given in Eq.~\eqref{def:Pi}.
We consider its symmetrised autocorrelation function,%
\footnote{
The corresponding quantum fluctuation-dissipation relation is
\[
G_{\rm sym}(\omega)
=
-\frac{1}{V}
\coth\!\left(\frac{\omega}{2T}\right)
\operatorname{Im}G^R_{T_{xy}T_{xy}}(\omega,\mathbf 0).
\]
Replacing the quantum thermal factor by its classical limit,
$\coth(\omega/2T)\to 2T/\omega$, gives
Eq.~\eqref{Cxy-FDT}.
See Appendix~\ref{app-kubo-collection} for a summary of
the relevant formulae.
}
\begin{equation}
G_{\rm sym}(t)
=
\frac{1}{2}
\left\langle
\left\{
\delta\Pi_{xy}(t),\delta\Pi_{xy}(0)
\right\}
\right\rangle
=
\frac{1}{V}\,C_{xy}(t),
\label{eq:CTT-time-0}
\end{equation}
where $\delta\Pi_{xy}=\Pi_{xy}-\langle\Pi_{xy}\rangle$ and
$\{A,B\}=AB+BA$ is the anticommutator.
In classical dynamics, the observables commute and
$C_{xy}(t)=V\langle\delta\Pi_{xy}(t)\delta\Pi_{xy}(0)\rangle$.
The shear viscosity then follows from
Eq.~\eqref{shear-visc-classical-GK}.
A typical autocorrelation function obtained in MD is shown
in Fig.~\ref{md-corr}, and examples of the inferred
relaxation poles are shown in
Fig.~\ref{scalar-qnm-spectrum-example-md}.

MD has also been used to investigate the velocity
autocorrelation function (VAF) \cite{AlderWainwright:1970, Dorfman1973, PhysRevE.95.012108}.
Changes in the VAF have been proposed as indicators of
dynamical crossovers in supercritical fluids.
In particular, the disappearance of oscillatory behaviour
provides one proposed criterion for the Frenkel line
\cite{PhysRevLett.111.145901}.%
\footnote{
A related crossover has been proposed for charged AdS
black holes in extended black-hole thermodynamics, based
on a transition between purely decaying and oscillatory
behaviour of the dominant quasinormal modes
\cite{Zhao:2025Frenkel}.
}
The complex-frequency structure of the VAF has  been
investigated directly by analytic continuation of MD data
\cite{ChtchelkatchevRyltsev:2015}.
The VAF probes the motion of a tagged particle and
determines the self-diffusion coefficient. Related MD studies have examined analytic descriptions
of shear-stress relaxation \cite{Heyes:2019}
and transitions between purely decaying and oscillatory
modes in correlations of the transverse momentum density
\cite{Guarini2023Transverse,BrykMryglod1999}.
To our knowledge, however, no systematic MD study has
yet followed the complex-frequency singularities of the
shear-stress correlator at zero wave vector across the
phase diagram and related their evolution to the
behaviour of the shear viscosity.
The present paper addresses this question.

In this paper, we use MD methods to study the analytic
structure of symmetrised autocorrelation functions and
the associated retarded response functions. 
These methods allow us to follow changes in the relaxation spectrum as
the fluid is compressed.
We extract information about the
singularities of stress-stress autocorrelation functions from numerical
simulations of a classical many-body system with the
LJ interaction potential. Schematically, the results are shown in Fig.~\ref{scalar-qnm-spectrum-example-md} (for full details, see Section~\ref{sim_results}). The pole which corresponds to the slowest relaxation rate lies on the imaginary axis, with a damping rate of the order of the inverse mean free time. A distinctive feature is
the presence of poles with both non-zero real and imaginary parts, in addition to the poles on the imaginary axis.
This is qualitatively similar to the holographic result in
Fig.~\ref{scalar-qnm-spectrum-example-1}.
Moreover, we observe non-trivial changes in the locations of
the singularities in the complex frequency plane as we vary the
system's parameters, such as density, across its phase diagram.
We compare these changes with the density dependence
of the shear-viscosity-to-density ratio, and our
lowest-density results with the expectations of kinetic theory.

The paper is organised as follows. In Section~\ref{sim_results},
we use molecular dynamics to compute the shear-stress
autocorrelation function and shear viscosity of the LJ system
at various points in its phase diagram. After describing the
simulation protocol and the extraction of relaxation modes,
we follow the evolution of the resolved spectrum along
isotherms.
We then compare the results at the lowest sampled densities with kinetic theory,
analyse the contributions of the resolved modes to transport,
and discuss the similarities with holographic spectra.
In Section~\ref{holography_results}, we study analytic
current correlation functions in holographic theories.
Starting with the strongly coupled ${\cal N}=4$ SYM example,
we compare the zero- and infinite-coupling limits and discuss
an illustrative interpolation between their pole spectra,
before turning to the M2-brane example in $2+1$ dimensions.
We obtain the corresponding time-domain expressions with
the appropriate ultraviolet prescriptions, verify the
agreement between the time- and frequency-domain
Green-Kubo results for the conductivity in the holographic
examples, and discuss the differences from the MD
autocorrelation functions. In Section~\ref{long-time-tails}, we discuss  the hydrodynamic
long-time tail of the shear-stress autocorrelation function,
compare the non-relativistic result with its relativistic
counterpart, and explain the implications of the tail's existence  for the 
finite-time spectral description used here.
Our conclusions, the limitations of the analysis and
possible extensions are discussed in
Section~\ref{discussion}.
Appendix~\ref{app-kubo-collection} collects the relations
between autocorrelation functions, spectral densities and
transport coefficients, including the time- and
frequency-domain Green-Kubo formulae.
Appendix~\ref{app:mode_extraction} describes the
matrix-pencil method, bootstrap resampling and the
criteria used to assess the stability of the extracted modes.

\section{Autocorrelation functions from molecular dynamics}
\label{sim_results}
Time-domain autocorrelation functions are natural quantities to compute
in molecular dynamics (MD) simulations, where time-dependent observables
are readily obtained from particle trajectories. Correlations of currents
associated with conserved quantities provide direct access to transport
properties. Our main aim is to extract information about the
complex-frequency singularities of the shear-stress autocorrelation
function from real-time MD data. We also compute the shear viscosity
and examine how the resolved modes and transport properties change
as the density increases.

\subsection{The expected spectral structure}
The holographic examples discussed above motivate the question of whether there are both
purely decaying and damped oscillatory contributions, with a spectral
pattern resembling Fig.~\ref{scalar-qnm-spectrum-example-1}.
As discussed in the Introduction, kinetic theory also provides examples of continuous relaxation spectra,
so a representation containing only isolated poles need not be complete
\cite{Moore:2018mma}.

A further source of non-analyticity is hydrodynamic mode coupling,
which generates algebraic long-time tails in the thermodynamic limit
\cite{Forster1975,Kovtun:2012rj}.%
\footnote{
Long-time tails were identified in the MD studies of the velocity
autocorrelation function by Alder and Wainwright, beginning in 1967
\cite{AlderWainwright:1967,AlderWainwright:1970}.
}
In holographic gauge theories, these fluctuation contributions are
suppressed relative to the leading large-$N_c$ retarded function  by
$1/N_c^2$ and arise from bulk loop corrections
\cite{Kovtun:2003vj,Caron-Huot:2009kyg}. No analogous large-$N_c$ suppression
is available in the classical fluid considered here. The expected long-time tail and its implications for the
finite-time spectral description are discussed in
Section~\ref{long-time-tails}. The finite-mode representations below
are therefore used to describe the finite measured time window, rather than assuming
 a purely exponential asymptotic late-time decay.

\subsection{The expected density dependence of the kinematic viscosity}
In the dilute-gas regime, momentum is transported predominantly by
particles moving between collisions. At fixed temperature, the shear
viscosity is proportional to the product of the mass density and the
mean free path. Compression increases the number of momentum carriers
per unit volume while shortening their mean free path. These effects approximately compensate, leaving the shear viscosity
nearly independent of density and pressure, as predicted by
Maxwell~\cite{Maxwell:1860gases} and confirmed by his subsequent
experiments~\cite{Maxwell:1866viscosity}, carried out with the
assistance of his wife, Katherine Mary Clerk
Maxwell~\cite[p.~318]{CampbellGarnett:1882Maxwell}.\footnote{An early observation consistent with this behaviour was
reported by Boyle in 1660: reducing the air pressure did not
appreciably prolong the oscillations of a pendulum in an apparatus
using Hooke's air pump~\cite{Boyle:1660air,West:2005Boyle}.
See also Chapman and Cowling~\cite[Sec.~12.11, p.~227]{ChapmanCowling1970}.}
The kinematic viscosity, defined as the ratio of shear viscosity to
mass density, therefore decreases as the gas is compressed at constant temperature.

At higher densities, direct momentum transfer between neighbouring
particles during collisions becomes increasingly important. Consider
two neighbouring fluid layers moving at different mean velocities.
Particles on opposite sides of the interface can exchange momentum
during a collision without either particle centre crossing the
interface. This collisional contribution to the shear viscosity
eventually grows more rapidly than the density, causing the kinematic
viscosity to increase as density increases at constant temperature. The competition between these two transport
mechanisms therefore leads to a minimum of kinematic viscosity along an isotherm.

By accounting for both the finite distance over which collisions
transfer momentum and the enhanced probability of contact in a dense
gas, Enskog obtained quantitative predictions for the minima of the
kinematic viscosity and of the ratio of thermal conductivity to mass
density in a hard-sphere gas~\cite{ChapmanCowling1970}.
Minima of the kinematic viscosity are also observed in the LJ
fluid~\cite{Bell:2021crossover}. Here, we locate these minima using
molecular dynamics -- their locus in the phase diagram is shown by
the red curve in Fig.~\ref{phase-diag-kin-visc}. We examine how their
locations relate to the pole rearrangement in the shear-stress autocorrelation function  and to the accompanying change in the modes that dominate
the shear viscosity.

\subsection{The LJTS model and simulation protocol}
\label{subsec:LJTSmodel}
We consider a one-component classical fluid with the Lennard-Jones
truncated and shifted (LJTS) pair potential,
\begin{equation}
U(r)=
\begin{cases}
U_{\rm LJ}(r)-U_{\rm LJ}(r_c),&r<r_c,\\[3pt]
0,&r\geq r_c,
\end{cases}
\qquad
U_{\rm LJ}(r)=4\epsilon
\left[\left(\frac{\sigma}{r}\right)^{12}
-\left(\frac{\sigma}{r}\right)^6\right],
\label{eq:ljts-potential}
\end{equation}
with $r_c=2.5\sigma$. The shift makes the potential continuous
at $r_c$, but the force remains discontinuous there. 
Simulations are performed using LAMMPS \cite{LAMMPS}, in a cubic
box of side $L$ and volume $V=L^3$ with periodic boundary conditions.

We use reduced Lennard-Jones units based on the energy scale
$\epsilon$, length scale $\sigma$, and particle mass $m$.
Writing $n=N/V$ for the number density and $\rho=mn$ for
the mass density, the reduced quantities are
\begin{equation}
\begin{aligned}
n^*&=n\sigma^3,
& T^*&=\frac{k_BT}{\epsilon},
& t^*&=t\sqrt{\frac{\epsilon}{m\sigma^2}},\\
\omega^*&=\omega\sqrt{\frac{m\sigma^2}{\epsilon}},
& \eta^*&=\frac{\eta\sigma^2}{\sqrt{m\epsilon}}.
\end{aligned}
\end{equation}
Setting $\epsilon=\sigma=m=1$ implements these units.
The kinematic viscosity is $\nu=\eta/\rho=\eta/(mn)$, 
its reduced value is $\nu^*=\eta^*/n^*$.
An asterisk denotes reduced units throughout. 

All simulations use $N=5000$ particles. Each state point is
represented by $N_{\rm traj}=24$ independent trajectories. A
trajectory is one simulation run of the $N$-particle system, started
from its own random initial positions and velocities. Each trajectory
is produced in three stages, and only the last stage is used to
compute correlation functions.

In the first stage, the initial particle positions are generated by
Metropolis Monte Carlo sampling at the target temperature and
density. This stage involves no time evolution. The sampling starts
from a simple-cubic lattice with small random displacements and runs
for $1.2\times10^4$ sweeps. One sweep visits all $N$ particles in
random order, proposing a displacement of up to $0.15\sigma$ in each
coordinate and accepting or rejecting it according to the Metropolis
rule. Initial velocities are drawn from the Maxwell-Boltzmann
distribution at the target temperature, and the centre-of-mass
velocity is removed.

In the second stage, the equations of motion are integrated from
these initial conditions with a time step $\Delta t^*=0.002$, and
each trajectory is equilibrated for $10^5$ steps ($t^*=200$) using a
Nos\'e-Hoover thermostat with relaxation time $100\,\Delta t$.

In the third stage, the thermostat is removed and the trajectory is
continued with energy-conserving ($NVE$) dynamics for
$2.5\times10^6$ steps ($t^*=5000$), extended to $3.5\times10^6$
steps at low densities and high temperatures, where the correlation
functions converge more slowly. All correlation functions and
transport coefficients reported below are computed from these
production runs. The first two stages are carried out at fixed temperature, so the
$24$ trajectories of a state point start the production run with
slightly different total energies, and each trajectory keeps its
energy during the production run. Averaging over the $24$ trajectories is therefore
an average over initial conditions at fixed temperature, each
evolved with energy-conserving dynamics. This is the correlation
function that enters the Green-Kubo formula~\eqref{shear-visc-classical-GK}.

The volume-averaged microscopic stress tensor is
\begin{equation}
\Pi_{IJ}=
\frac{1}{V}\left[
\sum_{i=1}^{N}m v_{i,I}v_{i,J}
+\sum_{i<j}r_{ij,I}F_{ij,J}
\right],
\label{def:Pi}
\end{equation}
where $\mathbf v_i$ is the velocity of particle $i$ and
$\mathbf F_{ij}=-\nabla_iU(r_{ij})$ is the force exerted on it
by particle $j$. The separation vector $\mathbf r_{ij}$ includes
the periodic image of $j$ closest to $i$. Since $r_c<L/2$
at every state point, at most one image of each particle lies
within the interaction range. Capital indices denote Cartesian
components. In practice, $\Pi_{IJ}$ is obtained from the LAMMPS
command \texttt{compute pressure}, with the sign and normalisation
of Eq.~\eqref{def:Pi} \cite{LAMMPS}.

We average the autocorrelation over the three independent
off-diagonal components:
\begin{equation}
\begin{aligned}
G_{\rm sym}(t)=\frac{1}{3}\Bigl[
\langle\delta\Pi_{xy}(t)\delta\Pi_{xy}(0)\rangle
+\langle\delta\Pi_{xz}(t)\delta\Pi_{xz}(0)\rangle
+\langle\delta\Pi_{yz}(t)\delta\Pi_{yz}(0)\rangle
\Bigr],
\end{aligned}
\label{eq:Gshear}
\end{equation}
where $\delta\Pi_{IJ}=\Pi_{IJ}-\langle\Pi_{IJ}\rangle$.
The off-diagonal means vanish in the isotropic equilibrium state.
This is $G_{\rm sym}$ of Eq.~\eqref{eq:CTT-time-0}, averaged over
the three off-diagonal components, which are equivalent by
isotropy.  For classical observables, symmetrisation does not
change the correlation function. The Green-Kubo formula~\eqref{shear-visc-classical-GK}
then reads
\begin{equation}
\eta=\frac{V}{k_BT}\int_0^\infty dt\,G_{\rm sym}(t).
\label{eq:GK}
\end{equation}
In practice, the viscosity is evaluated separately for each of the
$24$ independent trajectories. For each trajectory, the average of the
three off-diagonal correlation functions, sampled at intervals
$\Delta t^*=0.002$, is interpolated by a cubic interpolant and
integrated from $t=0$ to a cutoff time $t^*_{\max}\simeq20$, with the
prefactor $V/(k_BT)$ evaluated at the mean temperature of that
trajectory. The quoted viscosity is the mean of the $24$ values, and
its uncertainty is their standard error. The correlation function
drops below its statistical error at times of order unity. Its
integral over later times need not be negligible, so we do
not stop the integration there and choose a much larger cutoff time $t^*_{\max}$.
The additional noise is already included in the quoted uncertainty,
because each trajectory is integrated separately. The cutoff time
therefore differs from the end of the fitted record defined in
Appendix~\ref{app:mode_extraction}, which is where the signal falls
below the noise. No extrapolation beyond $t^*_{\max}$ and no tail
correction is applied.

\begin{figure}[t]
\centering
\includegraphics[width=0.65\textwidth]{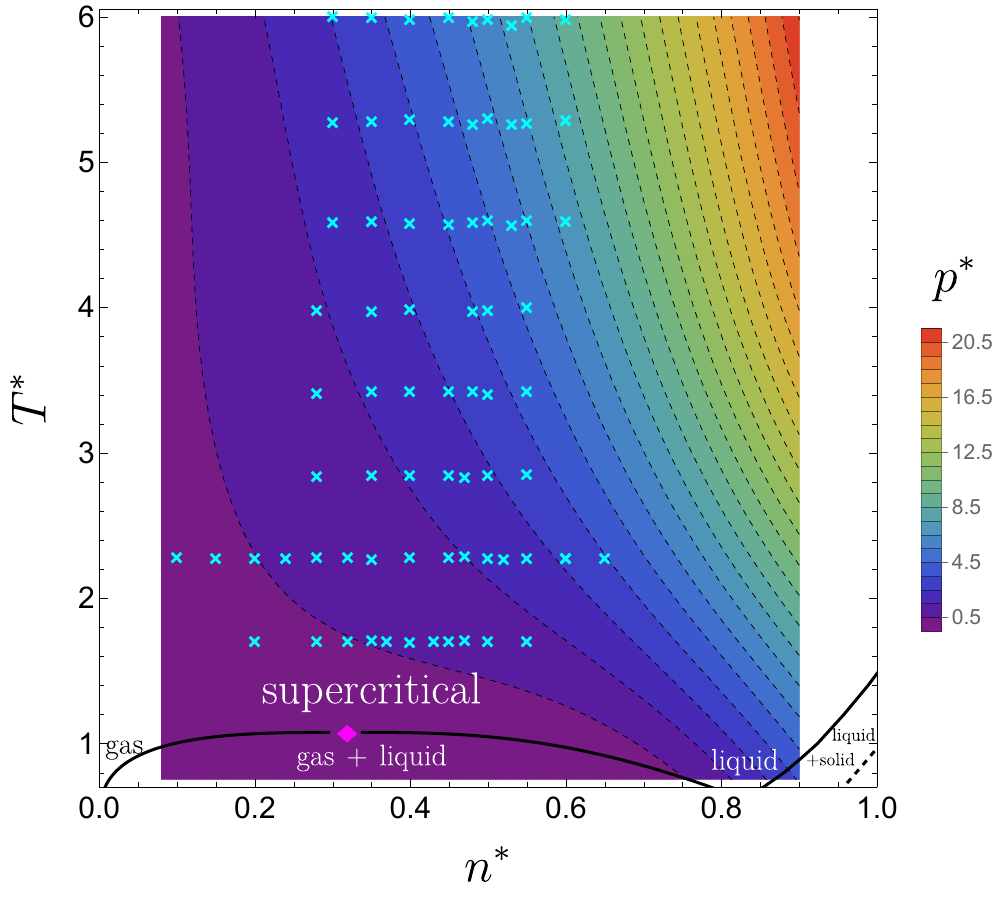}
\caption{
Phase diagram of the LJTS fluid~\cite{Vrabec10052006, Pedersen2013}. The magenta diamond marks the
critical point at
$(T^*_{\rm crit},n^*_{\rm crit})\simeq(1.08,0.32)$. The cyan crosses denote the phase space points where we run the simulations. Different colour regions on the diagram correspond to different values of pressure $p^*= p \sigma^3/\epsilon$.
}
\label{phase-diag}
\end{figure}

\begin{figure}[t]
\centering
\includegraphics[width=0.65\textwidth]{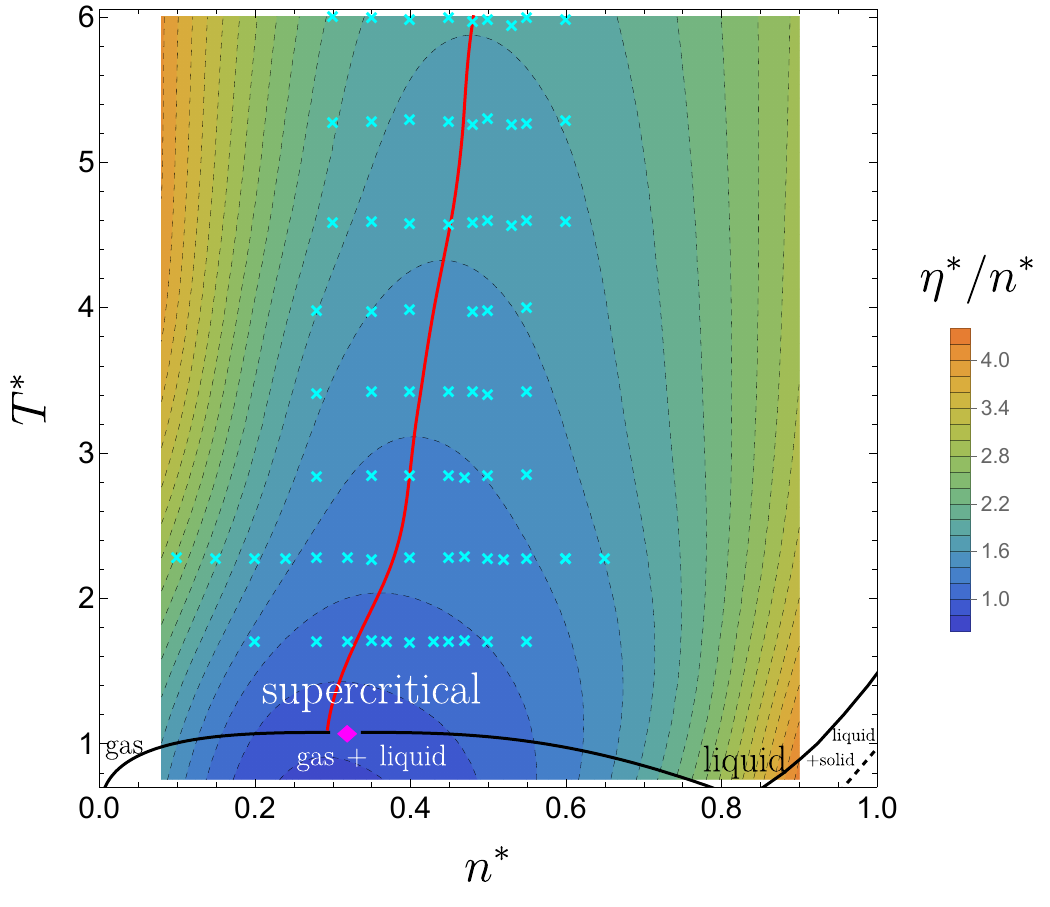}
\caption{Kinematic viscosity in the $(n^*,T^*)$ plane of the LJTS fluid phase diagram. Cyan crosses: the simulated state points on the eight isotherms. Colour map and dashed contours: $\eta^*/n^*$ interpolated from molecular dynamics simulations at a denser set of state points than those analysed in this paper. Red curve shows the location of the minimum $n^*_{min}$ of the 
ratio $\eta^*/ n^*$ along each isotherm.   
}
\label{phase-diag-kin-visc}
\end{figure}

For this LJTS model, the liquid-vapour critical point is located
at $(T^*_{\rm crit},n^*_{\rm crit})\simeq(1.08,0.32)$
\cite{Vrabec10052006}. We sample densities
$0.10\leq n^*\leq0.65$ along eight isotherms,
$T^*\simeq1.72$, $2.30$, $2.86$, $3.43$, $4.00$, $4.60$,
$5.30$, and $6.00$, covering approximately
$1.6\,T^*_{\rm crit}$ to $5.6\,T^*_{\rm crit}$.
This range spans moderately dense and dense states outside the
immediate neighbourhood of the critical point, while extending
towards the high-temperature, low-density regime where a kinetic
description is expected to become more appropriate. The
$T^*\simeq2.30$ isotherm is sampled most densely.
Figure~\ref{phase-diag} provides the phase-diagram context.
Figure~\ref{phase-diag-kin-visc} shows the kinematic viscosity $\eta^*/n^*$ over the same region of the phase diagram. The red
curve marks, for each temperature, the density at which $\eta^*/n^*$ is minimal.

It is useful to compare the time step and the cutoff time
$t^*_{\max}$ with the effective mean free time $\tau_{\rm mft}$, the
average time between collisions of a particle, defined in
Section~\ref{sec:kinetic}. Along the $T^*\simeq2.3$ isotherm,
$\tau^*_{\rm mft}$ decreases from $0.99$ at $n^*=0.10$ to $0.17$ at
$n^*=0.45$ and $0.09$ at $n^*=0.65$. The time step is therefore
between $1/500$ and $1/45$ of the mean free time. At $n^*=0.45$, the
correlation function in Fig.~\ref{md-corr} falls below its
statistical error after about eight mean free times, and
$t^*_{\max}$ corresponds to more than a hundred.

Isotherms are labelled by their nominal temperature. The temperature
assigned to each state point in the figures is the mean kinetic
temperature during production, averaged over time and over the $24$
trajectories. It differs from the nominal value by about $0.02$ at
most in reduced units.

\subsection{Quasinormal mode representation and spectral extraction}
\label{sec:extraction}
Motivated by exponential representations of fluid autocorrelation
functions
\cite{PhysRevE.85.022102,PhysRevE.92.042166,PhysRevE.95.012108}
and by the holographic examples discussed above, we fit the
positive-time data with
\begin{equation}
\frac{G_{\rm sym}(t)}{G_{\rm sym}(0)}
\simeq F(t)\equiv\sum_k a_k e^{-i\omega_k t},
\qquad t\geq0,
\qquad \operatorname{Im}\omega_k<0.
\label{eq:mode_expansion}
\end{equation}
The left-hand side is estimated as the mean of the trajectory autocorrelations, each normalised by its own equal-time value (Appendix~\ref{app:mode_extraction}). Normalising the ensemble average instead changes the estimate by less than a tenth of its statistical error at every lag.
Purely imaginary frequencies describe non-oscillatory decay.
Reality requires the off-axis frequencies and amplitudes to occur
in pairs,
\begin{equation}
\omega_{k'}=-\overline{\omega_k},
\qquad
a_{k'}=\overline{a_k},
\end{equation}
where the overline denotes complex conjugation. Each pair combines
into a damped oscillation. Amplitudes
of purely imaginary modes are real, but need not be positive
in a general finite-mode fit.

The equilibrium autocorrelation is real and even. Where its analytic
continuation exists, it therefore obeys
\begin{equation}
G_{\rm sym}(-\omega)=G_{\rm sym}(\omega),
\qquad
G_{\rm sym}(\overline{\omega})=
\overline{G_{\rm sym}(\omega)}.
\end{equation}
Its poles are symmetric about both frequency axes, as in
Fig.~\ref{fig:Gsym-poles}. If the continuation is meromorphic
with simple poles and the large-contour contribution vanishes,
the inverse transform gives
\begin{equation}
G_{\rm sym}(t)=-i\sum_{\operatorname{Im}\omega_k<0}
\left[\operatorname*{Res}_{\omega=\omega_k}
G_{\rm sym}(\omega)\right]e^{-i\omega_k t},
\qquad t>0,
\label{eq:residue-sum}
\end{equation}
with any necessary contact-term subtractions understood.
The upper-half-plane poles reproduce the result for $t<0$,
see Eq.~\eqref{eq:Gth_sym}. Branch cuts give additional contour
integrals, while higher-order poles give polynomial factors in
$t$ multiplying the exponentials. We display only the
lower-half-plane poles of the fitted representation.

For classical equilibrium dynamics, these non-zero poles coincide
with those of the retarded response, provided the relevant analytic
continuations exist. The fluctuation-dissipation relation is
\cite{Forster1975,Kovtun:2012rj}
\begin{equation}
G_{\rm sym}(\omega)
=-\frac{2k_BT}{V\omega}\operatorname{Im}G^R_{T_{xy}T_{xy}}(\omega)
=\frac{ik_BT}{V\omega}\left[G^R_{T_{xy}T_{xy}}(\omega)-G^A_{T_{xy}T_{xy}}(\omega)\right].
\label{eq:classical-fdt-md}
\end{equation}
The first equality holds on the real frequency axis. The second
specifies the continuation used to compare singularities.
Here $G^A$ is the advanced function, given by Eq.~\eqref{GK} with
$\theta(t)$ replaced by $-\theta(-t)$, so that
$G^A(\omega)=\overline{G^R(\overline{\omega})}$.
Since the advanced response $G^A$ is analytic in the lower
half-plane, multiplication by $1/\omega$ preserves all non-zero
poles there, including their orders. Zero-frequency singularities
or separate delta-function contributions require their own treatment.%
\footnote{
In a quantum system, the factor $2k_BT/\omega$ in
Eq.~\eqref{eq:classical-fdt-md} is replaced by
$\hbar\coth[\hbar\omega/(2k_BT)]$. This is Eq.~\eqref{fluc-diss}
with $\hbar$ and $k_B$ restored. This thermal factor
has poles at $\omega=2\pi i n k_BT/\hbar$,
which may be cancelled by zeros of the continued spectral density;
its own zeros can also cancel spectral poles. Thus the quantum
symmetrised and retarded functions need not have the same
lower-half-plane poles. In the $3+1$-dimensional holographic
example at zero wave vector, the non-zero Matsubara poles
are cancelled by zeros of Eq.~\eqref{analytic-rho-1}, leaving
the pole structure of Eq.~\eqref{eq:Gsym-analytic} unchanged.
In the $2+1$-dimensional zero-momentum example, the thermal
factor instead supplies all non-zero poles of $G_{\rm sym}$.
}
For Hamiltonian dynamics with smooth forces, the autocorrelation
function of a phase-space function such as the shear stress is even
in $t$ and smooth at $t=0$, so its odd derivatives vanish there. A
sum of exponentials in $|t|$ does not have this property
automatically. We therefore
impose
\begin{equation}
F(0)=1,
\qquad F'(0^+)=0,
\qquad F'''(0^+)=0,
\label{eq:constraints}
\end{equation}
or, equivalently,
\begin{equation}
\sum_k a_k=1,
\qquad \sum_k a_k\omega_k=0,
\qquad \sum_k a_k\omega_k^3=0.
\end{equation}
At fixed frequencies these are linear constraints on the amplitudes.
They remove the $|t|$ and $|t|^3$ terms from the fit. The
constraints stabilise its fast components: without them the
frequencies are unchanged within their uncertainties, but the most
strongly damped modes are recovered less often
(Appendix~\ref{app:robustness}).\footnote{
For the LJTS potential the smoothness is approximate. The force is
discontinuous at the cutoff, so the stress jumps by a small amount
whenever the separation of a pair crosses $r_c$, and a quantity
with random jumps has an autocorrelation with a term linear in
$|t|$. With $|F(r_c)|\simeq0.04$, we estimate that at
$T^*\simeq2.3$, $n^*=0.4$ this term lowers the normalised
correlation function by about $2\times10^{-6}$ at the first sampled
time, $t^*=0.002$, well below the statistical uncertainty.
}
Higher odd derivatives are left unconstrained. The first remaining
odd term in the positive-time Taylor expansion can be of order $t^5$.
Its size depends on both the frequencies and amplitudes.

The kinetic-theory form~\eqref{eq:boltzmann-modes} does not satisfy
these constraints: with all weights positive, it has a cusp at $t=0$.
The cusp is an artefact of treating collisions as instantaneous. In
the actual dynamics a collision takes a finite time, and the
correlation function is smooth on that timescale. The constraints
therefore affect only the description at the shortest times. A direct
test of the smoothness at $t=0$ on the MD data, which involves no
fit, is described in Section~\ref{sec:kinetic}.

The candidate frequencies are obtained from the data by the
matrix-pencil procedure \cite{56027} described in
Appendix~\ref{app:mode_extraction}, which does not use
Eq.~\eqref{eq:constraints}. The constraints enter afterwards, when
the amplitudes are fitted at fixed frequencies and the number of
modes is selected. They therefore do not produce the off-axis
modes, and the frequencies did not change when the two derivative
constraints were removed (Appendix~\ref{app:robustness}). The extraction is
repeated for bootstrap resamplings of the independent trajectories.
We report as recurrent modes the frequencies recovered in at least half of the resamples, quoting the mean and standard deviation of their positions over the resamples in which they appear.

With a small number of modes, the fit agrees with the measured
correlation function within the error bars over the whole fitted time
window. Since a finite sum of exponentials can also mimic a branch
cut \cite{Moore:2018mma}, we regard the fitted modes as an effective
description of the data. Their stability with respect to the fitting
window, the number of modes and the constraints at $t=0$ is
discussed in Appendix~\ref{app:robustness}.

\subsection{Stress-stress spectrum at fixed temperature}
\label{sec:shear-isotherm}
\begin{figure}[t]
\centering
\includegraphics[width=0.31\textwidth]{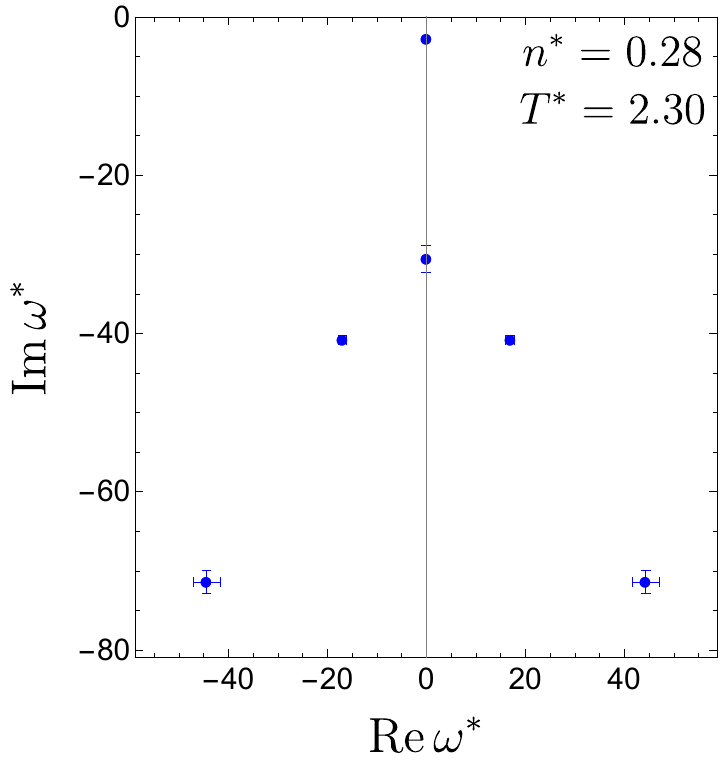}
\hspace{0.01\textwidth}
\includegraphics[width=0.31\textwidth]{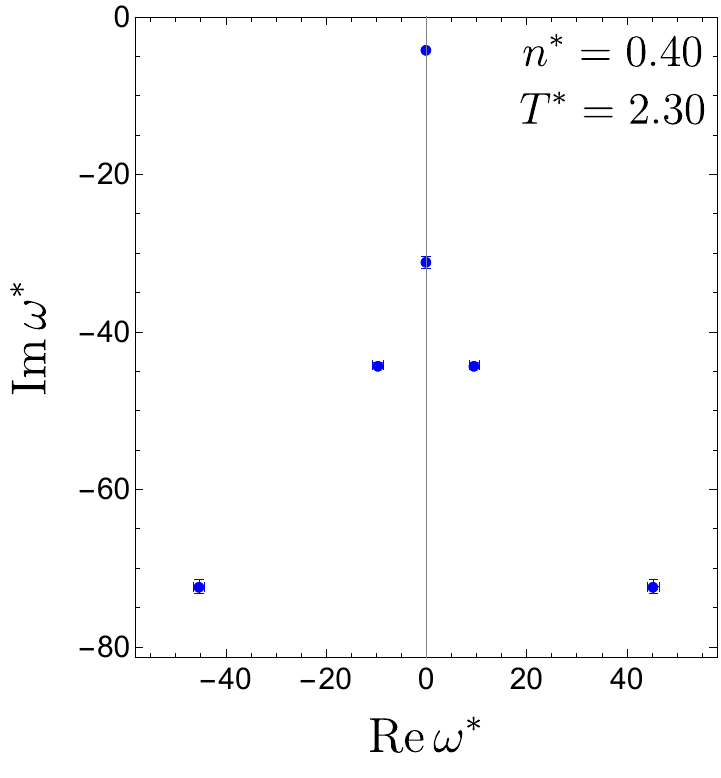}
\hspace{0.01\textwidth}
\includegraphics[width=0.31\textwidth]{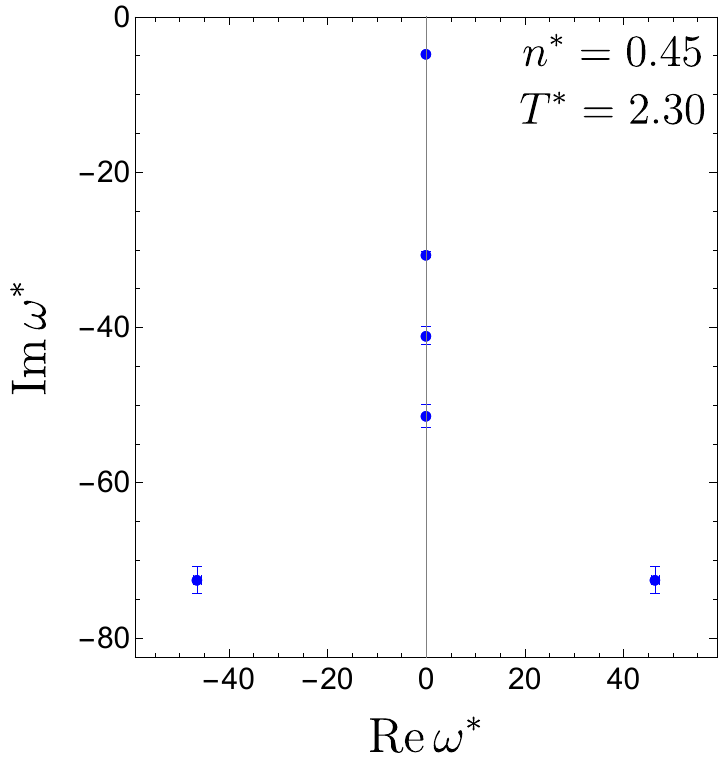}
\caption{
Resolved stress-stress mode spectra at $T^*\simeq2.3$, for
$n^*=0.28$ (left), $0.40$ (middle), and $0.45$ (right).
Only the lower-half-plane poles of the fitted representations
are shown.
}
\label{fig:shear_crossover}
\end{figure}

We first examine the resolved spectrum along the most densely
sampled isotherm, $T^*\simeq2.3$. At low density, it contains
two purely decaying modes and two oscillatory pairs.
The main rearrangement involves the lower-frequency pair, shown
in Fig.~\ref{fig:shear_crossover}. As density increases, its
oscillation frequency decreases while its damping increases only
modestly. Between $n^*=0.40$ and $0.45$, it ceases to
satisfy the recurrence criterion. At $n^*=0.45$, two
additional purely decaying modes appear, with damping rates
on either side of the pair's last observed damping rate.
The number of recurrent purely decaying modes thus increases
from two to four. The higher-frequency oscillatory pair persists
throughout $0.10\leq n^*\leq0.65$, with gradually
increasing frequency and nearly constant damping. The origin of the oscillatory pairs is discussed in
Section~\ref{sec:kinetic}.

\begin{figure}[t]
\centering
\includegraphics[width=0.8\textwidth]{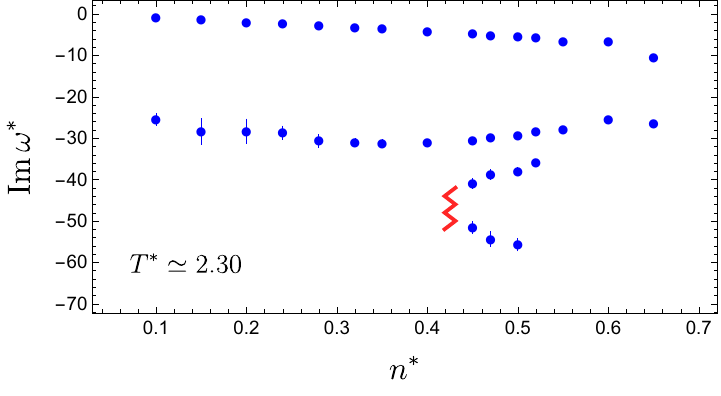}
\caption{
Density dependence of the purely decaying shear-stress modes along
$T^*\simeq2.3$. The red marker indicates the interval
$0.40<n^*<0.45$, drawn at its midpoint, within which the
lower-frequency oscillatory pair ceases to be resolved.
}
\label{fig:shear_axes_flow}
\end{figure}

Figure~\ref{fig:shear_axes_flow} follows the purely decaying
modes as a function of density. Two branches recur robustly
throughout the sampled range and vary smoothly. The least damped
one moves down the imaginary axis, while the other is nearly
stationary. Their regular evolution supports the reproducibility
of these features, without establishing the analytic structure
independently of the fitting procedure.

The two additional branches can be followed only over
$0.45\leq n^*\leq0.50$. They separate along the imaginary
axis: one moves towards stronger damping, and the other towards
the persistent mode near $\operatorname{Im}\omega^*\simeq-30$.
Their mean positions, conditional on recovery, change by less
than one unit of $\omega^*$ over the tested model-size limits.
Their recurrence is more sensitive: for the smallest model
space tested, the less damped branch recurs in $57$--$69\%$
of the resamples, while the more damped branch reaches the
reporting threshold only for this choice
(Appendix~\ref{app:robustness}, Table~\ref{tab:app-mmax}).
Neither is resolved separately at $n^*=0.55$. At our noise level the
more damped branch decays too quickly to be followed. The less damped
branch moves close to the persistent mode and can no longer be
separated from it (Fig.~\ref{fig:app-axis}).
Their loss of recurrence does not establish that the underlying
singularities disappear.

\begin{figure}[t]
\centering
\includegraphics[width=0.55\textwidth]{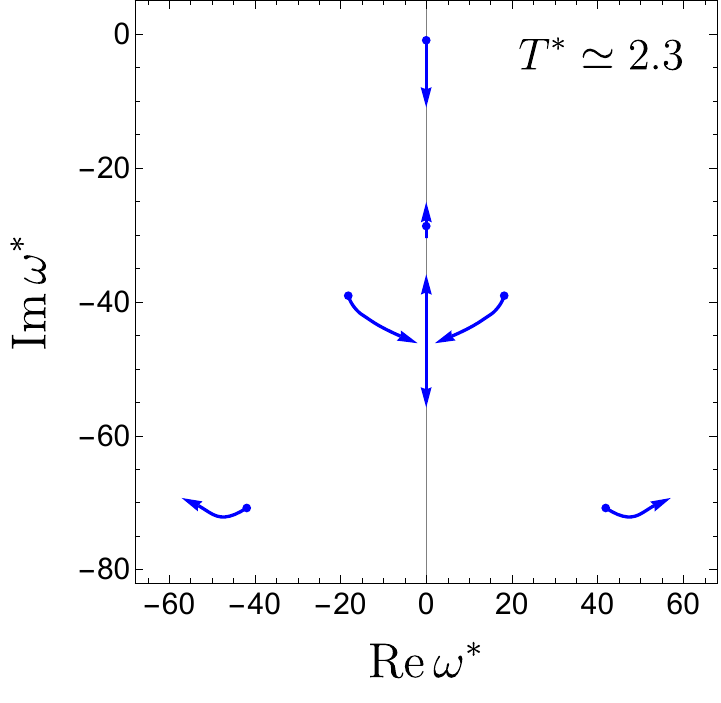}
\caption{
Schematic evolution of the recurrent shear-stress modes along
$T^*\simeq2.3$. Dots mark their positions at $n^*=0.10$,
arrows indicate increasing density. The connection through the
imaginary axis illustrates the proposed pole-collision interpretation.
}
\label{fig:shear_flow_sketch}
\end{figure}

Figure~\ref{fig:shear_flow_sketch} summarises the trajectories.
It represents the approach of the lower-frequency pair and the
appearance of two purely decaying branches as a pole collision
followed by separation along the imaginary axis. This interpretation
is examined below. The other resolved modes retain their character
as density increases.

\subsection{Pole collision and the minimum of the shear viscosity-density ratio}
\label{sec:pole-collision}

The rearrangement described above is consistent with two off-axis poles colliding on the imaginary 
axis and subsequently separating along it, as in the transition from
underdamped to overdamped motion of a harmonic oscillator. Analogous rearrangements have been observed 
in holographic quasinormal spectra   
\cite{Miranda:2008,Baggioli:2018,Grozdanov:2018}, typically
upon varying the wave vector rather than the density.
The sampled state points bracket this rearrangement rather than
resolve the coalescence itself. We refer to the bracket as the
collision interval.

\begin{figure}[t]
\centering
\includegraphics[width=0.78\textwidth]{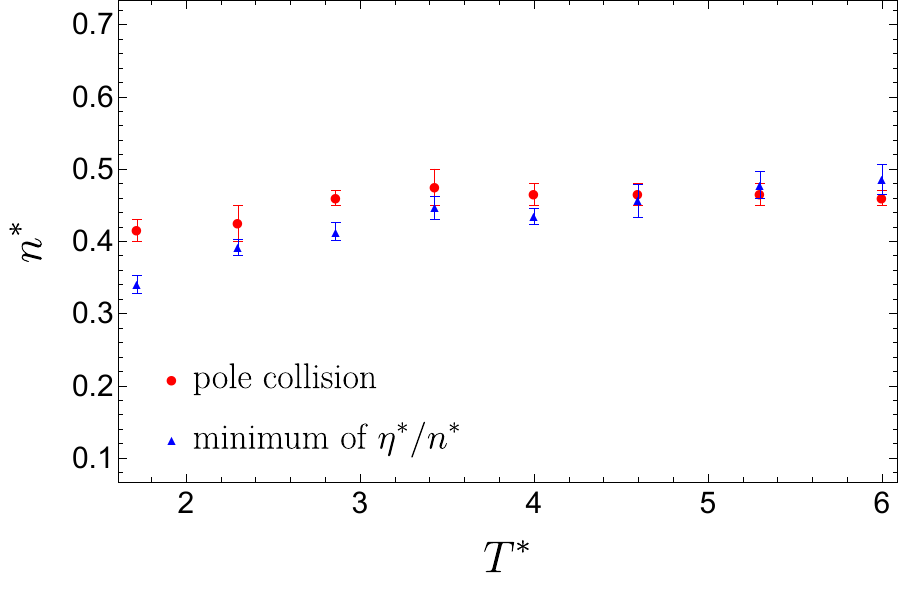}
\caption{
Inferred shear-stress pole-collision intervals in the supercritical
LJTS fluid. Red circles mark the midpoints of the density intervals
in which the lower-frequency oscillatory pair is replaced by two
purely decaying modes. The bars span these intervals and reflect
the spacing of sampled states, not statistical confidence intervals.
Blue triangles show the densities at which the kinematic viscosity
$\eta^*/n^*$ is minimal, with their uncertainties.
}
\label{fig:phase-diagram}
\end{figure}

The same pattern is observed on seven further isotherms spanning
$T^*\simeq1.7$ to $6.0$, with every state point analysed
independently. Figure~\ref{fig:phase-diagram} shows the inferred
collision intervals. The collision density depends only weakly
on temperature: all intervals lie within
$0.40<n^*<0.50$, and for $T^*\gtrsim2.9$ they are
consistent with a common density of $n^*\simeq0.46$.

\begin{figure}[t]
\centering
\includegraphics[width=0.325\textwidth]{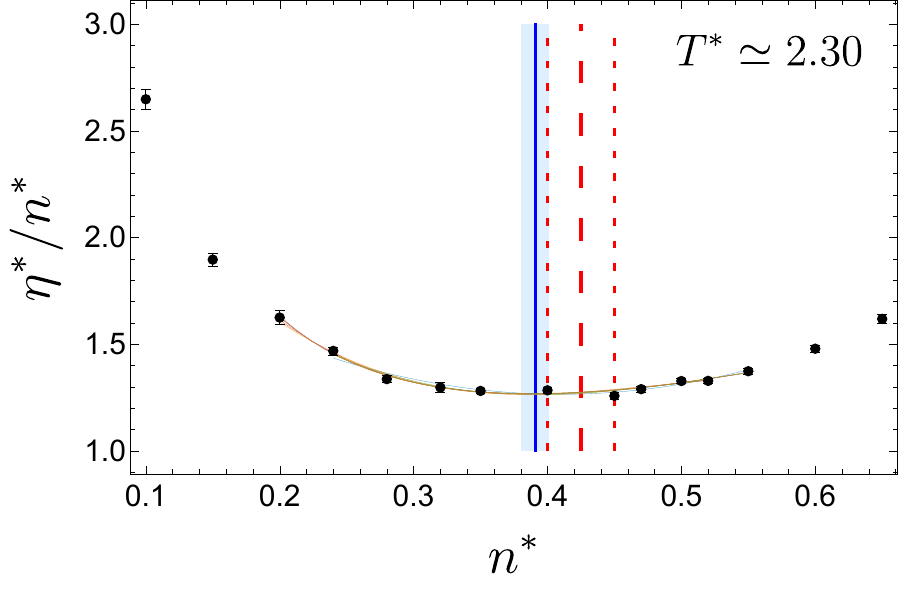}\hfill
\includegraphics[width=0.325\textwidth]{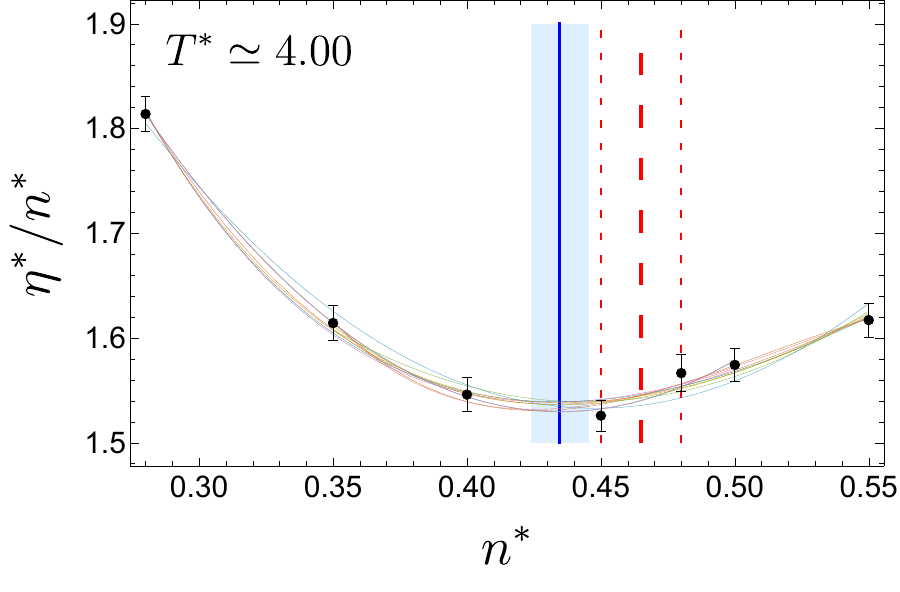}\hfill
\includegraphics[width=0.325\textwidth]{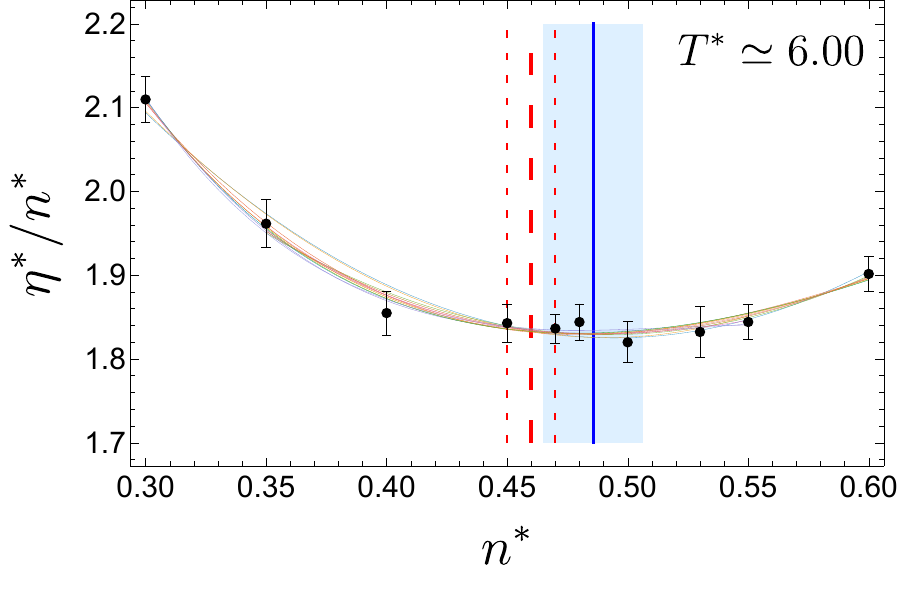}
\caption{
Kinematic viscosity $\eta^*/n^*$ along
$T^*\simeq2.30$, $4.00$, and $6.00$.
Points show MD results with statistical errors. Thin curves are
the fits used to locate the minima. The blue line and band mark
each minimum and its uncertainty. The red long-dashed line marks
the midpoint of the collision interval, and the red short-dashed
lines its boundaries.
}
\label{fig:nu-isotherms}
\end{figure}

The same figure compares these intervals with the minima of the
kinematic viscosity. Figure~\ref{fig:nu-isotherms} illustrates
the density dependence of $\eta^*/n^*$ along three isotherms.
The minima are shallow, limiting the precision with which their
locations can be determined.
Each minimum is located by weighted least-squares fits of $\eta^*/n^*$ to three- and four-parameter polynomials in $n^*$ and in $1/n^*$, over three density windows within $0.30\le n^*\le0.60$, retaining the fits with acceptable $\chi^2$. The quoted position is the mean over the retained fits, and its uncertainty combines in quadrature the statistical error, obtained by refitting data perturbed within their errors, and the spread of the minima across fitting forms and windows--the latter is the smaller of the two.
The collision and minimum densities
lie in the same region and both tend to increase with temperature.
At most temperatures their locations are compatible within the
density resolution and uncertainties in the minima, although the
minima occur at somewhat lower densities at the lowest temperatures.
This proximity suggests a possible connection, but does not establish
that the collision causes the kinematic viscosity minimum. The Green-Kubo
integral depends on amplitudes as well as pole positions. Note that, unlike the kinematic viscosity, 
the shear viscosity itself increases monotonically with density along all measured isotherms, within error bars.

\subsection{Comparison with kinetic theory at low density}
\label{sec:kinetic}

Even at the lowest density studied in this paper, the LJ system is moderately dense rather than dilute, and we do not expect the Boltzmann approximation to be fully adequate.\footnote{Our method is harder to apply at lower densities, for two
reasons. The correlation function decays more slowly, on a time
proportional to $1/n$, so longer runs are needed for the same
statistical accuracy. The fast modes also carry less weight and are
recovered less often.} It is nevertheless tempting to compare the relaxation spectrum extracted from MD with the
homogeneous kinetic description discussed in the Introduction. We focus
on the relation of the slowest resolved quasinormal mode to the mean free time and
to the shear viscosity. 

In the dilute-gas Boltzmann approximation, the stress is given by the kinetic term in
Eq.~\eqref{def:Pi},
\begin{equation}
\Pi^{\rm kin}_{xy}
=\frac{1}{V}\sum_{i=1}^{N}m\,v_{i,x}v_{i,y},
\qquad
G_{\rm sym}^{\rm kin}(t)
=\langle\Pi^{\rm kin}_{xy}(t)\,\Pi^{\rm kin}_{xy}(0)\rangle,
\end{equation}
and its time dependence is governed by the linearised Boltzmann
equation. The collision operator $\mathcal C$ is self-adjoint and
non-negative, so the normalised correlation function is a superposition
of purely decaying exponentials,
\begin{equation}
\frac{G_{\rm sym}^{\rm kin}(t)}{G_{\rm sym}^{\rm kin}(0)}
=\sum_k w_k e^{-\lambda_k t},
\qquad t\geq0.
\end{equation}
The rates and weights satisfy $\lambda_k>0$, $w_k\geq0$ and
$\sum_k w_k=1$. 
Here and below, sums assume integration over any continuous part
of the spectrum. This spectral representation shows that the
homogeneous Boltzmann description contains no oscillatory
relaxation modes.

To leading order in $1/N$, the equilibrium variance of the kinetic
stress is $G_{\rm sym}^{\rm kin}(0)=n(k_BT)^2/V$. The Green-Kubo
formula~\eqref{eq:GK} then gives
\begin{equation}
\eta_{\rm kin}=n k_BT\,\tau_{\rm int}^{\rm kin},
\qquad
\tau_{\rm int}^{\rm kin}
=\int_0^\infty dt\,
\frac{G_{\rm sym}^{\rm kin}(t)}{G_{\rm sym}^{\rm kin}(0)}
=\sum_k\frac{w_k}{\lambda_k}.
\label{eq:eta-kinetic}
\end{equation}
The viscosity thus depends on both the relaxation rates and their
spectral weights. At fixed temperature, the eigenvalues $\lambda_k\propto n$, the weights $w_k$ are
independent of density, and thus
$\tau_{\rm int}^{\rm kin}\propto n^{-1}$. 
For a specified finite collision cross-section, the mean free
time has the same $n^{-1}$ dependence. At fixed temperature,
its ratio to the kinetic stress-relaxation time therefore
depends on the interaction potential and on the definition
of a collision \cite{ChapmanCowling1970}.

If one slow mode carries nearly all the spectral weight,
$\tau_{\rm int}^{\rm kin}$ is approximately its lifetime, and this lifetime essentially 
determines transport. 
Replacing the kinetic relaxation rate and viscosity by
their measured MD values motivates the low-density estimate
\begin{equation}
\eta\simeq\frac{n k_BT}{\Gamma_{\rm slow}},
\qquad
\Gamma_{\rm slow}
=|\operatorname{Im}\omega^{\rm slow}|.
\label{eq:eta-single-mode}
\end{equation}
We compare the slowest resolved rate with the effective
collision frequency through $\Gamma_{\rm slow}\tau_{\rm mft}$,
where $\tau_{\rm mft}$ is defined below. We test the viscosity
estimate~\eqref{eq:eta-single-mode} using
$\eta\Gamma_{\rm slow}/(n k_BT)$, with $\eta$ obtained
from the MD Green-Kubo integral. In the dilute regime, we expect both quantities to be of order $1$.

An effective mean free time can be introduced 
by mapping the LJ fluid onto hard spheres of diameter $d$ and using
the Enskog collision rate,
\begin{equation}
\tau_{\rm mft}^{-1}
=4n d^2\chi\sqrt{\frac{\pi k_BT}{m}}.
\end{equation}
The diameter is determined by the Barker-Henderson-type prescription
\cite{10.1063/1.1701689},
\begin{equation}
d(T)=\int_0^\sigma dr\,
\left[1-e^{-U(r)/k_BT}\right],
\label{eq:effective-diameter}
\end{equation}
which gives $d\simeq0.95\,\sigma$ at $T^*\simeq2.3$.
The factor $\chi$ describes the enhancement of the collision rate
by spatial correlations at finite density. 
For hard spheres, $\chi$ is the value of $g(r)$ at contact, $r\to d$
from above, where $g(r)$ is the pair distribution function: the
particle density at distance $r$ from a given particle, divided by $n$.
For the LJTS fluid, we use instead $\chi=y(d)$, where
\begin{equation}
y(r)=g(r)e^{U(r)/k_BT}
\end{equation}
is the cavity function and $g(r)$ is measured in the simulations.
Multiplication by $e^{U(r)/k_BT}$ removes the direct Boltzmann factor
for the interaction between the pair, leaving the effect of the
surrounding fluid. This avoids counting the direct repulsion both in
$d$ and in $\chi$. The resulting $\tau_{\rm mft}$ is averaged over the
$24$ trajectories. Along the $T^*\simeq2.3$ isotherm it decreases from
$\tau^*_{\rm mft}\simeq0.99$ at $n^*=0.10$ to $0.09$ at $n^*=0.65$.
For the state shown in Fig.~\ref{md-corr}, $n^*=0.45$, it is
$\tau^*_{\rm mft}\simeq0.17$.

The corresponding effective mean free path,
\begin{equation}
\ell_{\rm mfp}=\tau_{\rm mft}\sqrt{\frac{8k_BT}{\pi m}},
\end{equation}
also indicates how close the simulated thermal states are to the dilute regime.
The Boltzmann approximation requires $\ell_{\rm mfp} \gg d$, so that binary
encounters are well separated. At $n^*=0.10$ and $T^*\simeq2.3$, we
find $nd^3\simeq0.09$ and $\ell_{\rm mfp} \simeq2.4\,\sigma$, only about $2.5$
times the effective diameter. The mean free path falls below $d$ at
$n^*\simeq0.23$ and is approximately half of $d$ in the pole-collision
interval $0.40<n^*<0.45$. Thus, even the lowest sampled density does
not provide a large separation between the particle diameter and the
mean free path. This justifies the ``moderately dense'' characterisation of the LJ system 
at the beginning of this subsection.

\begin{figure}[t]
\centering
\includegraphics[width=0.79\textwidth]{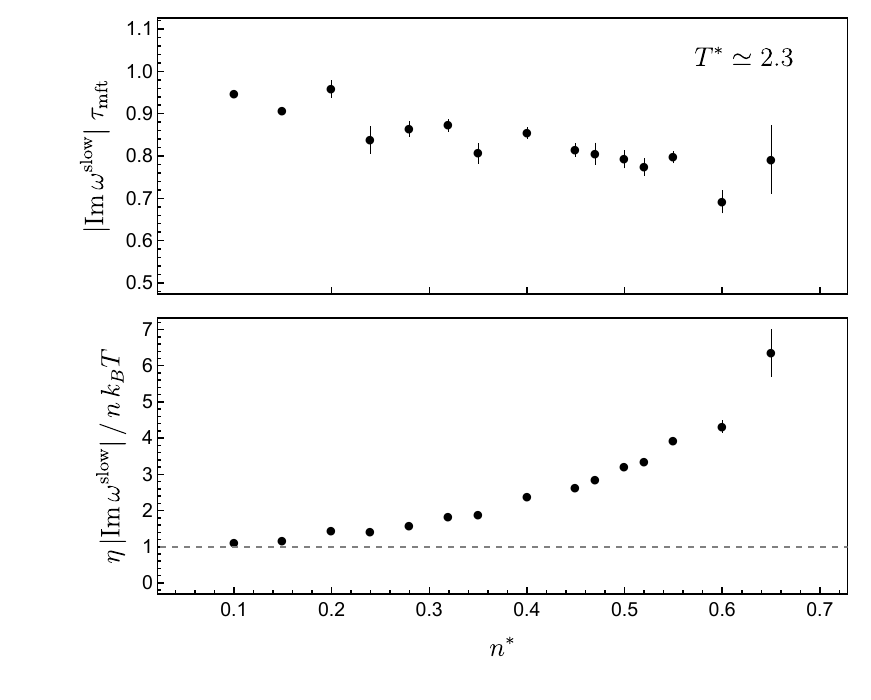}
\caption{
Comparison with kinetic theory along the isotherm $T^*\simeq2.3$.
Upper panel: $\Gamma_{\rm slow}\tau_{\rm mft}$, comparing the
slowest resolved decay rate with the effective collision frequency.
Lower panel: $\eta\Gamma_{\rm slow}/(n k_BT)$. The dashed line at
unity corresponds to a single relaxation mode carrying the
dilute-gas stress variance.
Error bars combine in quadrature the propagated bootstrap uncertainty
in $\Gamma_{\rm slow}$, which dominates, with the standard error of
$\tau_{\rm mft}$ across the $24$ trajectories (upper panel) or the
statistical uncertainty of the Green-Kubo viscosity (lower panel).
}
\label{fig:kinetic}
\end{figure}

The product $\tau_{\rm mft}  \Gamma_{\rm slow}$   as a function of density at fixed temperature $T^*\simeq2.3$ is shown in the 
upper panel of Fig.~\ref{fig:kinetic}.
The quantity remains of order unity,
decreasing from approximately $0.95$ at the lowest densities to about
$0.8$ for $n^*\geq0.45$, with no discernible feature near the
pole collision. The lifetime of the slowest mode therefore remains
comparable to the effective mean free time throughout this range.
This supports a kinetic interpretation of its timescale, including at
densities where the dilute Boltzmann approximation is not justified.

The lower panel tests the viscosity estimate~\eqref{eq:eta-single-mode}.
The ratio $\eta\Gamma_{\rm slow}/(n k_BT)$ increases from about $1.1$
at $n^*=0.10$ to approximately $6$ at $n^*=0.65$. The estimate therefore
agrees with the MD-measured viscosity to within about ten per cent at
the lowest density, but increasingly underestimates it as the density
increases.

To understand this density dependence, we use the Green-Kubo formula
to express the ratio in terms of the full MD correlation function:
\begin{equation}
\frac{\eta\Gamma_{\rm slow}}{n k_BT}
=\left(\frac{VG_{\rm sym}(0)}{n(k_BT)^2}\right)
\Gamma_{\rm slow}\tau_{\rm int},
\qquad
\tau_{\rm int}=\int_0^\infty dt\,
\frac{G_{\rm sym}(t)}{G_{\rm sym}(0)}.
\label{eq:md-viscosity-decomposition}
\end{equation}
The first factor is the equal-time stress variance in units of its
ideal-gas value. It approaches unity in the Boltzmann limit, where
the stress is purely kinetic. At $n^*=0.10$, however, this factor
is already about $2.1$. The kinetic and interaction terms in
Eq.~\eqref{def:Pi} are uncorrelated at equal time, so the interaction
term contributes slightly more to the variance than the kinetic term.
The variance factor grows to approximately $12$ at $n^*=0.65$, whereas
$\Gamma_{\rm slow}\tau_{\rm int}$ remains roughly between $0.35$ and
$0.5$. The growth of $\eta\Gamma_{\rm slow}/(n k_BT)$ is therefore
mainly due to the increasing magnitude of the stress fluctuations.
At the lowest density, its near-unity value results from the
combination of an enhanced variance and an integrated relaxation
time of about half the slowest-mode lifetime.

The quasinormal mode with smallest $|{\rm Im}\, \omega|$ nevertheless accounts for almost all the viscosity
at $n^*=0.10$. This is possible because modes that decay rapidly can
contribute substantially to the equal-time variance while contributing
little to the time integral. The contribution of the slowest mode
to the fitted viscosity is
\begin{equation}
\eta_{\rm slow}^{\rm fit}
=\frac{VG_{\rm sym}(0)}{k_BT}\,
\frac{a_{\rm slow}}{\Gamma_{\rm slow}},
\end{equation}
where $a_{\rm slow}$ is its amplitude in the normalised
fit~\eqref{eq:mode_expansion}. Its share of the viscosity, together
with those of the other resolved modes, is examined in
Section~\ref{contrib-transport}.

At non-zero time separation, the kinetic and interaction terms of
the stress are also correlated with each other
\cite{MeierLaeseckeKabelac:2004}. The full correlation function thus
contains the autocorrelation of each term and their combined cross
correlation. Separating the kinetic, interaction and cross contributions
to the viscosity requires computing these three functions. The excess
over Eq.~\eqref{eq:eta-single-mode} cannot therefore be assigned to
the interaction term alone.

We finally consider the two oscillatory pairs of quasinormal modes
along the $T^*\simeq2.3$ isotherm. Both are present already at the
lowest sampled density and have no counterpart in the homogeneous
Boltzmann description. Their positions change by only a few per cent
between $n^*=0.10$ and $0.28$, despite the $2.8$-fold increase in
density. Over the same interval, the damping rate of the slowest
purely decaying mode follows the increasing collision frequency. The
weak density dependence of the oscillatory modes suggests a
microscopic timescale that does not depend on density, such as the
duration of a collision between two particles. A rough estimate
supports this for the lower-frequency pair, which lies near
$\omega^*\simeq\pm18-40i$. In a head-on collision of two isolated
particles with relative kinetic energy $k_BT$ at $T^*\simeq2.3$, the
repulsive force acts for a time of about $0.05$. This time does not
depend on density and is comparable with
$1/|{\rm Re}\,\omega^*|\simeq0.06$ and
$1/|{\rm Im}\,\omega^*|\simeq0.025$ for this pair.

The smoothness at the origin and the departure from
Eq.~\eqref{eq:boltzmann-modes} can be seen directly in the MD
data, without any fitting. A sum of decaying exponentials
with positive weights has derivatives of alternating sign
at all $t>0$: the first derivative is negative, the second
positive, the third negative, and so on. The same sign pattern holds for its finite differences, provided all time arguments entering the finite differences are nonnegative. For a function
$f(t)$ and a step $h$, we define
\begin{equation}
\Delta_1 f(t)=f(t+h)-f(t-h),
\qquad
\Delta_2 f(t)=f(t+h)-2f(t)+f(t-h),
\end{equation}
and use $\Delta_1$, $\Delta_2$, $\Delta_1\Delta_2$ and
$\Delta_2\Delta_2$ as the differences of orders one to four.
For small $h$, the difference of order $n$ is proportional
to $h^n$ times the $n$-th derivative. For a function of the
form given in Eq.~\eqref{eq:boltzmann-modes}, the difference
of order $n$ has the sign $(-1)^n$ for any step. A difference
with the opposite sign therefore directly contradicts
Eq.~\eqref{eq:boltzmann-modes}, regardless of the accuracy
of the derivative approximation. We computed these
differences for the normalised correlation function using
the sampling step, $h=\Delta t^*=0.002$, separately for each
of the $24$ trajectories. We take the mean of the $24$ values
as the estimate and their standard deviation divided by
$\sqrt{24}$ as its standard error. At short times, the errors
are small compared with the differences themselves, because
the correlation curves from the individual trajectories
differ mainly by overall shifts. At later times, the
differences decay and their signs become less well
determined. The conclusions are unchanged when the step
is increased to $h=0.01$ or $h=0.02$.

As an illustration, consider the state $T^*\simeq2.3$,
$n^*=0.10$. The first and third differences extrapolate to
zero at $t=0$, so the data show no evidence of a cusp or
a $|t|^3$ term, in agreement with Eq.~\eqref{eq:constraints}.
At $t=0$ the second difference is negative and the fourth is
positive. Both signs are required for any autocorrelation
function, since its second derivative at $t=0$ is minus the
mean square of the time derivative of the observable, and its
fourth derivative is the mean square of the second time
derivative. Equation~\eqref{eq:boltzmann-modes} requires
instead a positive second difference, a negative third
difference and a positive fourth difference at all times. In
the data, the second difference is negative for
$t^*\lesssim0.03$, the third is positive for
$t^*\lesssim0.05$, and the fourth is negative for
$0.02\lesssim t^*\lesssim0.07$. Within each of these intervals the difference reaches several
hundred standard errors. These times are comparable with the duration of a
two-particle collision estimated above and are nearly the
same at the other densities on this isotherm. The interval
in which the sign differs from that of
Eq.~\eqref{eq:boltzmann-modes} extends to later times as the
order of the difference increases. This behaviour is
consistent with the mode representation in
Eq.~\eqref{eq:mode_expansion}. For sufficiently small steps,
each additional order gives greater relative weight to modes
with larger frequency magnitudes. Higher-order differences
are therefore dominated by the fastest modes, including the
oscillatory pairs, for longer times.

Above $n^*\simeq0.3$, the lower-frequency pair moves towards the
imaginary axis, with most of the motion occurring within
$\Delta n^*\simeq0.1$ of the inferred collision. The rearrangement
thus takes place in the oscillatory sector, which is absent from
the homogeneous Boltzmann model, while the slowest purely decaying
mode evolves smoothly through the same density interval. These
observations concern the relaxation structure resolved over the
measured time intervals only. The asymptotic long-time tails are discussed
separately in Section~\ref{long-time-tails}.

\subsection{Quasinormal mode contributions to transport}
\label{contrib-transport}

\begin{figure}[t]
\centering
\includegraphics[width=0.79\textwidth]{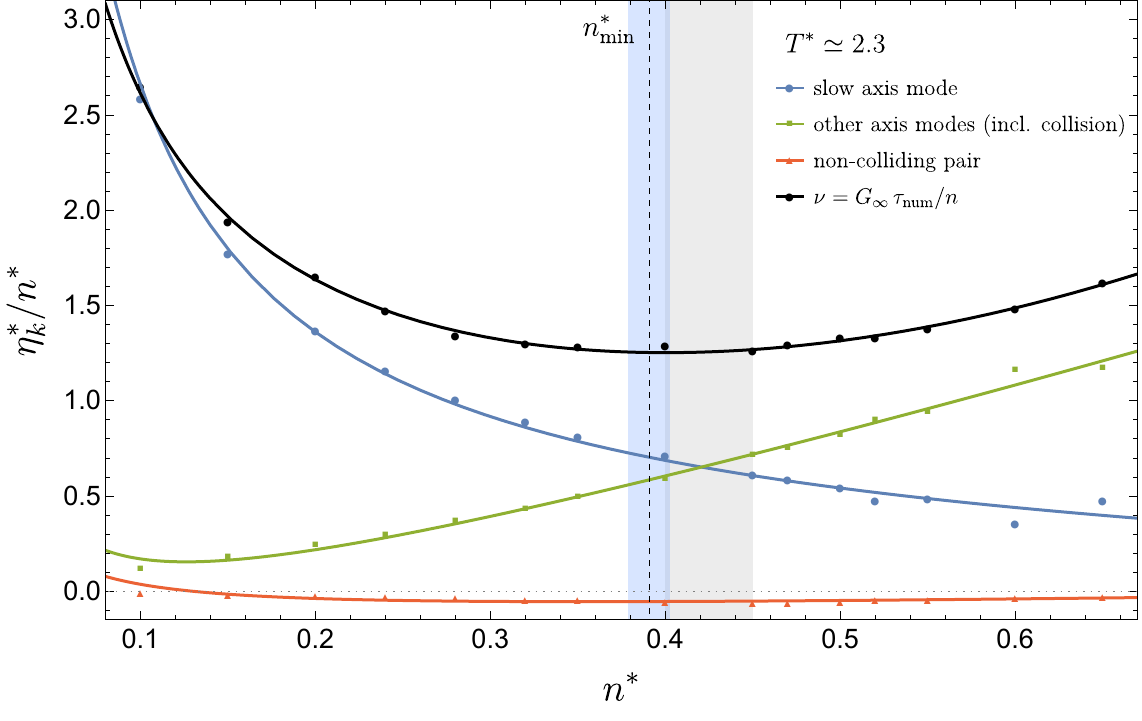}
\caption{The contribution of individual modes to the kinematic viscosity $\eta^*/n^*$ along the $T^*=2.3$ isotherm. Blue: the slowest purely decaying mode. 
Red: the faster oscillatory pair, which does not take part in the collision. 
Green: the sum over all other recurrent modes. Below the collision these are the lower-frequency oscillatory pair and the second purely decaying mode. Above it, the recurrent purely decaying modes other than the slowest, three for $0.45\leq n^*\leq0.50$, two at $n^*=0.52$ and a single one for $n^*\geq0.55$.
Black: the total kinematic viscosity, obtained by numerical integration of the Green-Kubo formula~\eqref{eq:GK} over the measured correlation function. 
In the legend,
$G_\infty=VG_{\rm sym}(0)/(k_BT)$ and $\tau_{\rm num}$ is the
numerically integrated relaxation time $\tau_{\rm int}$ of
Eq.~\eqref{eq:md-viscosity-decomposition}, so that
$\eta=G_\infty\tau_{\rm num}$ and $\nu=\eta/\rho$; $\eta_k^*$ denotes
the contribution of mode group $k$.
Solid curves are low-order polynomial fits, shown only as a guide to the eye. Dashed line and blue band: position of the minimum of $\eta^*/n^*$ and its uncertainty. Grey band: the interval $0.40<n^*<0.45$ of the conjectured pole collision.
}
\label{fig:abs}
\end{figure}

\begin{figure}[t]
\centering
\includegraphics[width=0.79\textwidth]{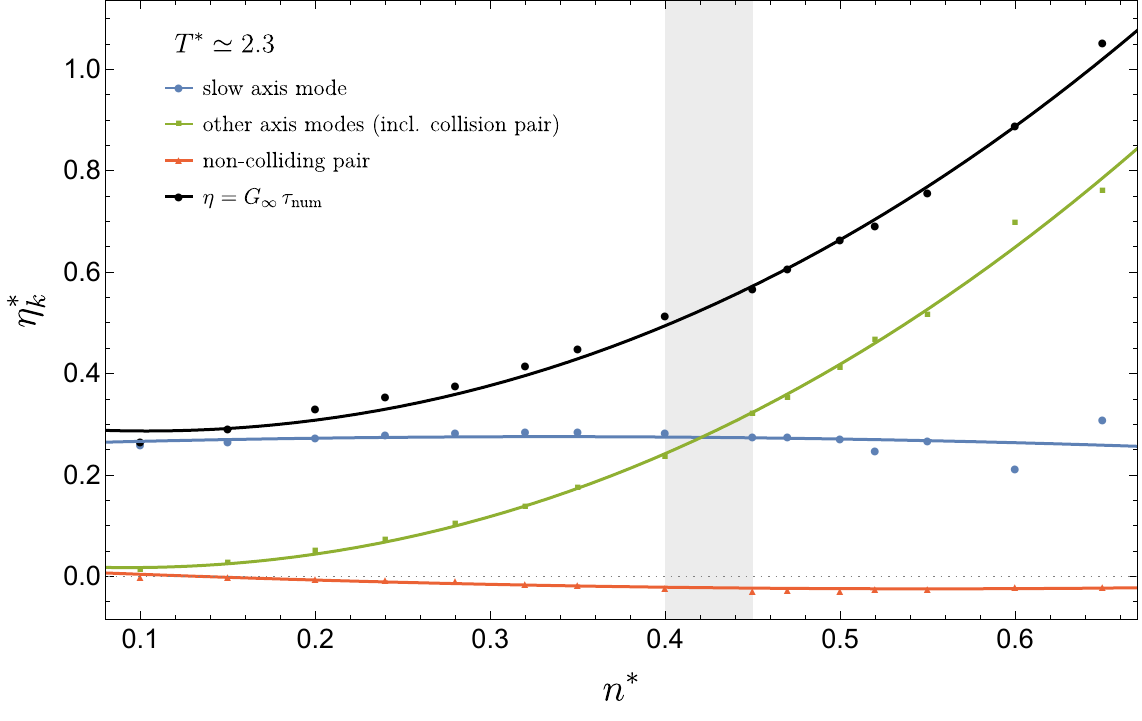}
\caption{The contribution of individual modes to the shear viscosity $\eta^*$ along the $T^*=2.3$ isotherm. Blue: the slowest purely decaying mode. 
Red: the faster oscillatory pair, which does not take part in the collision. 
Green: the sum over all other recurrent modes. Below the collision these are the lower-frequency oscillatory pair and the second purely decaying mode. Above it, the recurrent purely decaying modes other than the slowest, three for $0.45\leq n^*\leq0.50$, two at $n^*=0.52$ and a single one for $n^*\geq0.55$.
Black: the total shear viscosity, obtained by numerical integration of the Green-Kubo formula~\eqref{eq:GK} over the measured correlation function. 
In the legend,
$G_\infty=VG_{\rm sym}(0)/(k_BT)$ and $\tau_{\rm num}$ is the
numerically integrated relaxation time $\tau_{\rm int}$ of
Eq.~\eqref{eq:md-viscosity-decomposition}, so that
$\eta=G_\infty\tau_{\rm num}$; $\eta_k^*$ denotes the contribution of
mode group $k$.
Solid curves are low-order polynomial fits, shown only as a guide to the eye. Grey band: the interval $0.40<n^*<0.45$ of the conjectured pole collision.}
\label{fig:absff}
\end{figure}

The dynamics of the singularities of the symmetrised autocorrelation
function in the complex frequency plane is reflected in their
respective contributions to the relevant transport coefficient.
In Figs.~\ref{fig:abs} and~\ref{fig:absff}, we illustrate this by
singling out the contributions of individual quasinormal modes
to the kinematic and shear viscosities computed via molecular
dynamics. Each contribution is obtained by integrating the
corresponding fitted mode in the Green-Kubo
formula~\eqref{eq:GK} to infinite time, beyond the fitted time
window. The amplitudes are those of the recurrent-mode fit
described in Appendix~\ref{app:mode_extraction}, refitted to the
full data set at each state point. Modes that do not recur are left out of this fit. Since the
remaining amplitudes are refitted to the data, the fitted sum still
reproduces the measured correlation function, and the contribution
of a mode that is no longer resolved is absorbed by the others.

In Fig.~\ref{fig:abs}, the black curve shows the kinematic
viscosity obtained by direct numerical integration of the
correlation function measured in MD. The individual mode
contributions, shown by the blue, green and red curves, sum
to this value to within four per cent. The two estimates use
different time intervals: the modes are fitted to the record
up to $t^*$ of order unity and extrapolated to infinite time,
whereas the direct integral extends to
$t^*_{\max}\simeq20$.

Along the $T^*\simeq2.3$ isotherm, the viscosity at the lowest
densities is due almost entirely to the slowest purely decaying
mode (blue curve), which is compatible with expectations from
kinetic theory (see the Introduction). At higher densities,
however, the contribution of this mode fades away, whereas the
combined contribution of the other recurrent modes, excluding
the faster oscillatory pair, becomes more prominent and
eventually dominates (green curve). Below the mode collision
point, this group consists of the lower-frequency oscillatory
pair and the second purely decaying mode. Above it, the group
contains only purely decaying modes. The change in dominance
occurs across the collision interval. The contribution of the
faster oscillatory pair (red curve) remains negligible
irrespective of density.
The green curve does not require the modes of its group to be
resolved individually. Since the sum of all contributions agrees
with the Green-Kubo value and the blue and red contributions are
well determined, the data fix the combined contribution of the
green group, even where its individual modes are poorly resolved.

In Fig.~\ref{fig:absff}, we show the contributions of the
individual quasinormal modes to the shear viscosity itself,
rather than to the viscosity-density ratio. As the density
increases, the dominant contribution again shifts from the
blue curve to the green curve.

\subsection{Comparison with holography}
\label{sec:holo-comparison}
The spectra inferred from MD exhibit qualitative similarities to
the holographic stress-stress spectra at finite chemical potential: compare Figs.~\ref{scalar-qnm-spectrum-example-1}
and~\ref{fig:shear_crossover}. Both contain purely decaying modes
and pairs of damped oscillatory modes, whose frequencies move
through the complex plane as the thermodynamic parameters are
varied. In particular, the change in the location of complex frequencies of the resolved MD modes as 
one moves through the phase diagram
is consistent with a collision of two poles on the imaginary axis,
followed by their separation into purely decaying branches. However, as emphasised above, the MD results describe the poles of a
finite-mode representation of the correlation function measured over a finite time domain, and do
not establish its complete analytic structure.

The comparison is qualitative rather than a quantitative
identification of the two systems. The holographic examples
considered here describe strongly coupled quantum plasmas in
conformal theories, in the large-$N_c$, large 't Hooft coupling  limit.
Since these theories are conformal, at zero wave vector  the temperature and chemical potentials are
the only energy scales. The quasinormal frequencies can therefore be written as
\begin{equation}
\omega_n
=
\frac{2\pi k_BT}{\hbar}\,
\Omega_n\!\left(\left\{\frac{\mu_a}{k_BT}\right\}\right),
\end{equation}
where $\Omega_n$ are dimensionless functions and $\mu_a$ are
the chemical potentials. The thermal time
$\tau_T=\hbar/k_BT$ is thus a natural reference scale, but
individual relaxation times also depend on the mode and on
$\mu_a/k_BT$, they need not all be of order $\tau_T$.
For the isotropic plasmas with holographic dual description, the classical
two-derivative gravity approximation gives
$\eta/s=\hbar/4\pi k_B$ \cite{Kovtun:2004de}, including at finite chemical
potential \cite{Son:2006em,Mas:2006dy}.

By contrast, the classical LJTS fluid has the microscopic time
unit $\tau_{\rm LJ}=\sigma\sqrt{m/\epsilon}$, with relaxation
times depending on the reduced temperature and density.
We therefore compare the spectra in their respective
dimensionless frequency units, without identifying their absolute
scales or assuming a one-to-one correspondence between modes.
The comparison concerns the coexistence of purely decaying and
oscillatory contributions, their relative positions, and their
reorganisation as the state is varied, rather than an equality
of relaxation times or transport coefficients.

\section{Autocorrelation  functions from holography}
\label{holography_results}
Holographic duality relates thermal correlation functions of conserved
currents and the energy-momentum tensor to fluctuations of black
branes in a higher-dimensional asymptotically anti-de Sitter
spacetime. Transport coefficients follow from the Green-Kubo
formulae or from the hydrodynamic dispersion relations.%
\footnote{
See Appendix~\ref{app-kubo-collection} for the relevant formulae.
}
In the classical-gravity approximation, the poles of a retarded
function $G^R(\omega,\mathbf{q}^2)$ are quasinormal frequencies of
the corresponding bulk fluctuation \cite{Son:2002sd}. For a linearly stable thermal state and real wave vector,
no such pole lies in the upper half of the complex
frequency plane. The hydrodynamic poles describe sound and
diffusion in the appropriate channels and satisfy
$\omega(q)\to0$ as $q\to0$. An example is shown in the right panel
of Fig.~\ref{scalar-qnm-spectrum-example-basic}.

The transverse-stress retarded function in
Fig.~\ref{scalar-qnm-spectrum-example-1} provides a different
example. It is computed in ${\cal N}=4$ $SU(N_c)$ SYM at finite
temperature and chemical potential, in the limits of infinite
$N_c$ and infinite 't Hooft coupling. This channel has no
hydrodynamic pole, although its low-frequency response determines
the shear viscosity through the Green-Kubo formula
\eqref{shear-visc-kubo-xy}. Off-axis poles occur in pairs related
by reflection about the imaginary axis. In the charged example
shown, there are also gapped poles which lie on the imaginary axis.%
\footnote{
Gapped poles on the imaginary axis also appear in holographic 
models at large but finite coupling
\cite{Grozdanov:2016vgg,Casalderrey-Solana:2018rle,
Grozdanov:2018gfx,Grozdanov:2021jfw}. Unlike the
shear-viscosity result in Eq.~\eqref{visc-s-ratio},
these modes are non-perturbative in the expansion about
infinite coupling. Their interpretation as predictions
for the finite-coupling theory is not supported by a
controlled approximation. In particular, treating the truncated higher-derivative
equations non-perturbatively can produce unphysical
instabilities of the thermal equilibrium state
\cite{Buchel:2026rep,Buchel:2026ajv}.
Whether their appearance nevertheless offers qualitative
clues to the analytic structure at finite coupling
remains an open question.
}

In holography, the retarded correlation functions and spectral functions are obtained
by solving the bulk fluctuation equations in Fourier space
\cite{Son:2002sd,Kovtun:2006pf,Teaney:2006nc}. 
This is usually done
numerically: analytic expressions are available in the hydrodynamic regime
of small frequency and wave vector, and in suitable
large-frequency or large-wave-vector limits.\footnote{
In $1+1$ dimensions, several holographic retarded correlation functions
can be computed analytically \cite{Son:2002sd,Grozdanov:2019uhi}.
We concentrate here on higher-dimensional examples, which admit
transverse currents and shear transport.
}
To compare holographic results with those obtained in molecular
dynamics, one must convert $G^R(\omega,\mathbf{q}^2)$ to the
time-dependent symmetrised autocorrelation function. Here we
discuss two holographic examples for which the complete
frequency dependence at zero wave vector is known
analytically, one in $3+1$ and the other in $2+1$ dimensions.
In this section, $G_{\rm sym}$ denotes the symmetrised correlation function 
of the current $J_x$ at zero wave vector,
$G_{{\rm sym},JJ}$ of Eq.~\eqref{eq:CJJ-time}, without the
factor $1/V$ of Eq.~\eqref{eq:CTT-time-0}.

\subsection{An analytic current autocorrelation function in $3+1$ dimensions}
Our first example is the two-point function of a global-symmetry
current at zero wave vector in ${\cal N}=4$ SYM, for which
analytic expressions are known at zero and infinite 't Hooft
coupling $\lambda$. The global $R$-symmetry of ${\cal N}=4$ SYM
is $SU(4)_R$. We choose an Abelian $U(1)_R$ subgroup and
consider the spectral density%
\footnote{
Relevant definitions and Fourier conventions are collected
in Appendix~\ref{app-kubo-collection}.
}
and correlation functions of its conserved current $J_\mu^R$.

\begin{figure}[h]
\centering
\includegraphics[width=0.35\textwidth]{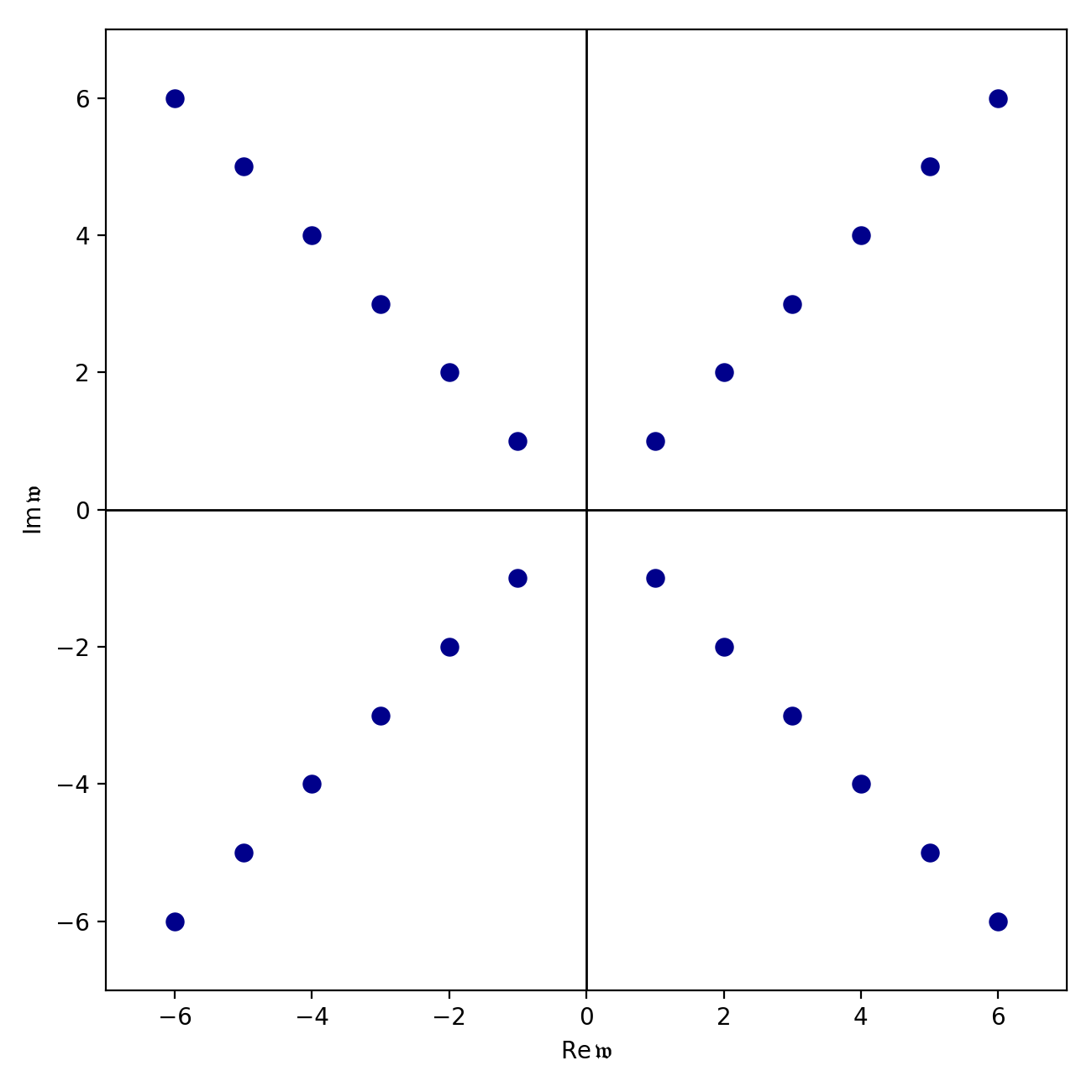}
\hspace{0.05\textwidth}
\includegraphics[width=0.55\textwidth]{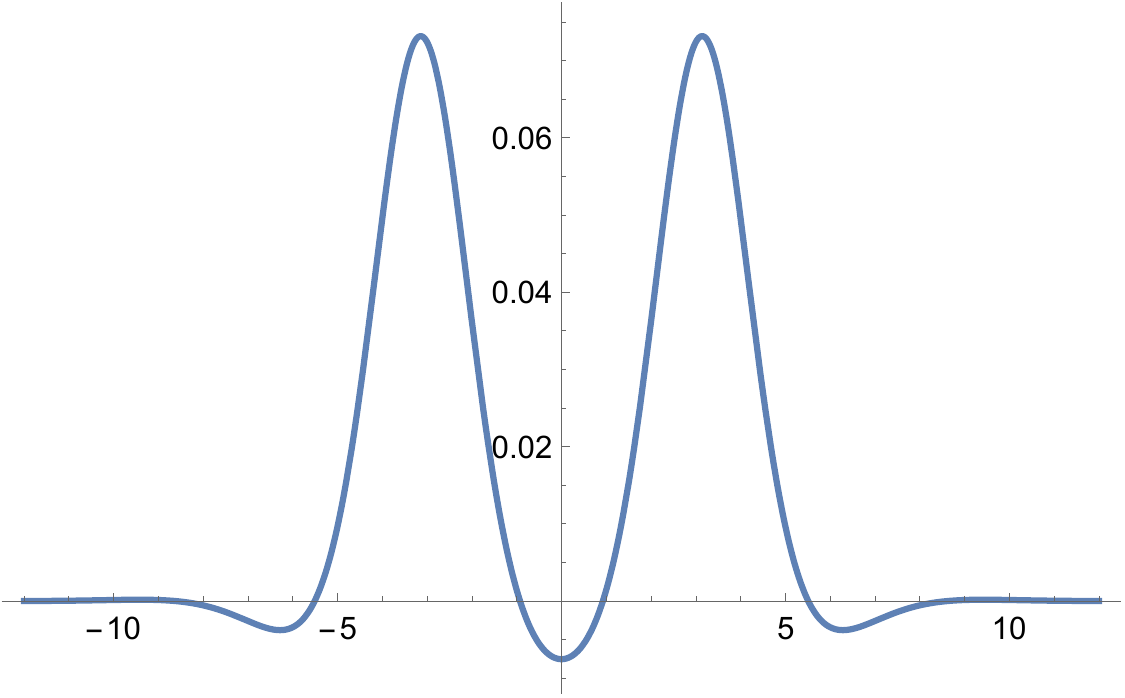}
\caption{{\small
The poles of the current-current autocorrelation function
$G_{\rm sym}$ of the ${\cal N}=4$ SYM theory in $3+1$
dimensions in the complex frequency plane at infinite
't Hooft coupling (left panel). The thermal part of the
autocorrelation function, $G_{\rm sym}^{\rm th}(t)$, Eq.~\eqref{eq:Gth_sym}, in
the time domain (right panel). Time is measured in units of inverse Matsubara frequency, $1/2\pi T$.
}}
\label{fig:Gsym-poles}
\end{figure}

At zero chemical potential, the spectral density of $J_x$
at zero wave vector can be obtained exactly in the limits
of infinite $N_c$ and infinite 't Hooft coupling
\cite{Nunez:2003eq,Myers:2007we}. The result is
\cite{Myers:2007we}
\begin{equation}
\rho(\omega)
=
\frac{N_c^2T^2}{4}\,
\frac{\pi\mathfrak{w}^2\sinh(\pi\mathfrak{w})}
{\cosh(\pi\mathfrak{w})-\cos(\pi\mathfrak{w})},
\label{analytic-rho-1}
\end{equation}
where\footnote{Here we set $\hbar=1$ and $k_B=1$.}
$\mathfrak{w}=\omega/(2\pi T)$.
Expanding around $\mathfrak{w}=0$ gives
\begin{equation}
\rho(\omega)
=
\frac{N_c^2T^2}{4}\,
\mathfrak{w}
\left(
1+\frac{\pi^2}{6}\mathfrak{w}^2
+{\cal O}(\mathfrak{w}^4)
\right).
\end{equation}
Using $\rho=-2\operatorname{Im}G^R$ in the Green-Kubo
formula gives the $U(1)_R$ DC conductivity
\begin{equation}
\sigma_{\rm DC}
=
\frac{N_c^2T}{16\pi}.
\label{conductivity-sym}
\end{equation}
The autocorrelation  function $G_{\rm sym}(\omega)$
is computed from Eq.~\eqref{analytic-rho-1} using the
fluctuation-dissipation theorem \eqref{fluc-diss}:
\begin{align}
G_{\rm sym}(\omega)
=
\frac{N_c^2T^2}{8}\,
\frac{\pi\mathfrak{w}^2\cosh(\pi\mathfrak{w})}
{\cosh(\pi\mathfrak{w})-\cos(\pi\mathfrak{w})}.
\label{eq:Gsym-analytic}
\end{align}
The poles of $G_{\rm sym}$ (shown in the left panel of
Fig.~\ref{fig:Gsym-poles}) are located at
\begin{equation}
\mathfrak{w}_n=\pm n(1\pm i),
\qquad n=1,2,\ldots,
\end{equation}
and the residue at any such pole is
\begin{equation}
\operatorname*{Res}_{\mathfrak{w}=\mathfrak{w}_n}
G_{\rm sym}(\mathfrak{w})
=
\frac{N_c^2T^2}{8}\,
n\,\mathfrak{w}_n\,\coth(\pi n).
\end{equation}
For comparison with MD, we compute the time-domain
autocorrelation function,
\begin{equation}
G_{\rm sym}(t)
=
\int_{-\infty}^{\infty}
\frac{d\omega}{2\pi}\,
e^{-i\omega t}\,
G_{\rm sym}(\omega).
\label{fourier-t}
\end{equation}
To evaluate Eq.~\eqref{fourier-t}, we separate the leading
large-frequency term in $G_{\rm sym}(\omega)$:
\begin{equation}
G_{\rm sym}(\omega)
=
\frac{N_c^2\omega^2}{32\pi}
+
\frac{N_c^2\omega^2}{32\pi}\,
\frac{\cos\!\left(\frac{\omega}{2T}\right)}
{\cosh\!\left(\frac{\omega}{2T}\right)
-\cos\!\left(\frac{\omega}{2T}\right)}.
\end{equation}
We then obtain
\begin{equation}
G_{\rm sym}(t)
=
-\frac{N_c^2}{32\pi}\,\delta''(t)
+
G_{\rm sym}^{\rm th}(t),
\end{equation}
where the thermal part is, for $t\neq0$,
\begin{equation}
G_{\rm sym}^{\rm th}(t)
=
-\frac{N_c^2\pi T^3}{2}
\sum_{n=1}^{\infty}
n^2\coth(\pi n)\,
e^{-2\pi nT|t|}
\left[
\cos\!\bigl(2\pi nT|t|\bigr)
+
\sin\!\bigl(2\pi nT|t|\bigr)
\right],
\label{eq:Gth_sym}
\end{equation}
and the contact term proportional to $\delta''(t)$ originates
from the large-frequency behaviour. The thermal part is shown
in the right panel of Fig.~\ref{fig:Gsym-poles}, with
$2\pi T=1$ and the overall normalisation $N_c^2/(32\pi)$ set
to one.

The time-domain Green-Kubo formula~\eqref{eq:kubo-sigma-time}
provides a check of the result. The vacuum contribution
vanishes at zero frequency and therefore does not affect
the DC conductivity. Its subtraction leaves a smooth thermal
correlator with a convergent time integral. The mode
expansion~\eqref{eq:Gth_sym}, however, is not uniformly
convergent as $t\to0$, so the sum must be evaluated before
the lower integration limit is taken to zero. Introducing a dimensionless cutoff $\epsilon>0$ gives
\begin{align}
\sigma_{\rm DC}
=\lim_{\epsilon\to0^+}\frac{1}{T}
\int_{\epsilon/(2\pi T)}^\infty dt\,
G_{\rm sym}^{\rm th}(t)
=-\frac{N_c^2T}{4}\lim_{\epsilon\to0^+}
\sum_{n=1}^{\infty}
n\coth(\pi n)e^{-n\epsilon}\cos(n\epsilon).
\end{align}
Using $\coth(\pi n)=1+2/(e^{2\pi n}-1)$, we evaluate the
first part of the sum as
\begin{equation}
\sum_{n=1}^{\infty}n e^{-n\epsilon}\cos(n\epsilon)
=
\operatorname{Re}
\frac{e^{-(1-i)\epsilon}}
{\left[1-e^{-(1-i)\epsilon}\right]^2}
\longrightarrow-\frac{1}{12}.
\end{equation}
The remaining sum is absolutely convergent and satisfies
\begin{equation}
\sum_{n=1}^{\infty}\frac{2n}{e^{2\pi n}-1}
=\frac{1}{12}-\frac{1}{4\pi}.
\end{equation}
Consequently,
\begin{equation}
\sigma_{\rm DC}
=-\frac{N_c^2T}{4}
\left[-\frac{1}{12}+\frac{1}{12}-\frac{1}{4\pi}\right]
=\frac{N_c^2T}{16\pi},
\end{equation}
in agreement with Eq.~\eqref{conductivity-sym}.

\begin{figure}[h]
\centering
\includegraphics[width=0.35\textwidth]{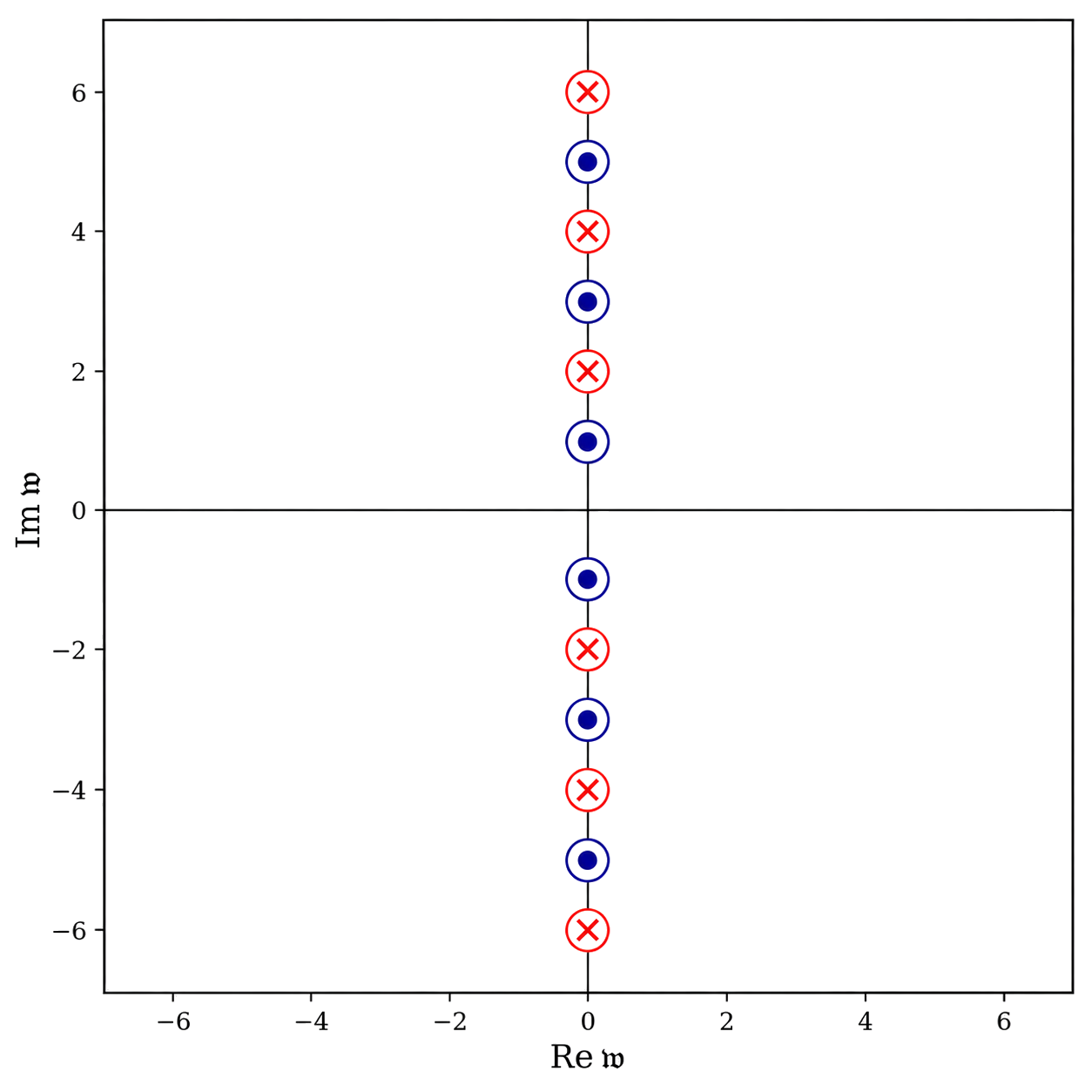}
\hspace{0.05\textwidth}
\includegraphics[width=0.55\textwidth]{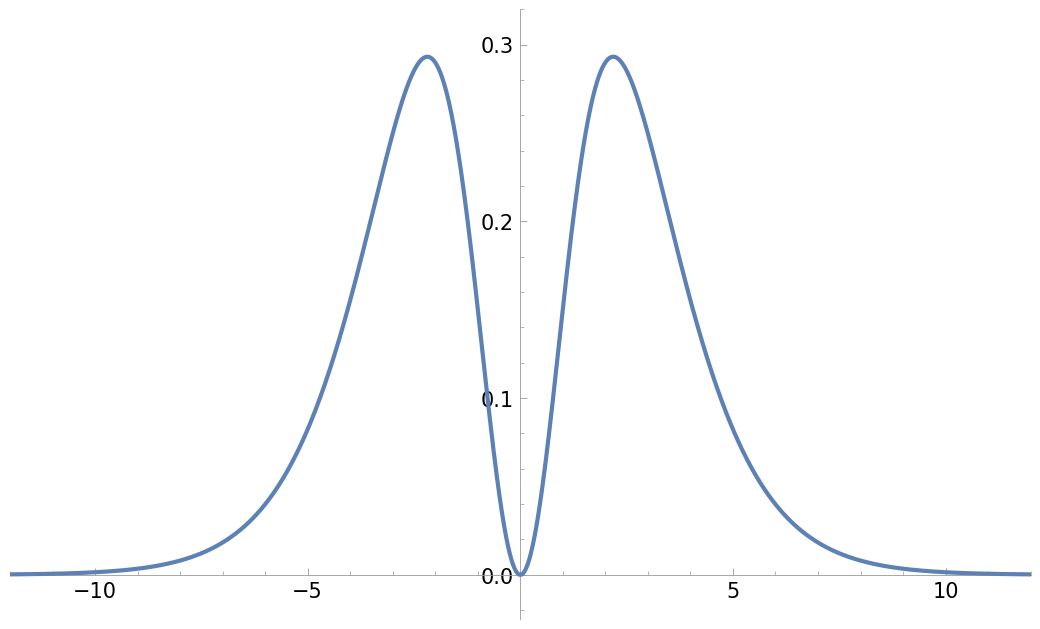}
\caption{{\small
The double poles of the current-current autocorrelation
function $G_{\rm sym}$ of the ${\cal N}=4$ SYM theory in
$3+1$ dimensions in the complex frequency plane at zero
't Hooft coupling (left panel). The bosonic contributions
are shown by red crosses and the fermionic ones by blue
dots. The right panel shows the thermal part of the
autocorrelation function, $G_{\rm sym}^{\rm th}(t)$, Eq.~\eqref{eq:free-n4-current-wightman-modes}, in
the time domain, with the constant term removed. Time is measured in units of inverse Matsubara frequency, $1/2\pi T$.
}}
\label{fig:Gsym-poles-free}
\end{figure}

\subsection{Interpolating between zero and infinite coupling}
We now compare the analytic expressions for the same 
$R$-current retarded function, $G^R_{J_xJ_x}(\omega,\mathbf{0})$,
in ${\cal N}=4$ $SU(N_c)$ SYM at zero and infinite
't Hooft coupling, $\lambda=g_{\mathrm{YM}}^2N_c$, and zero chemical potentials.
We compare the non-zero-frequency retarded commutator
correlators modulo contact terms that are real at real
frequency. The Drude contribution to the free conductivity
depends on the full response kernel and must be treated
separately (see Appendix~\ref{app-kubo-collection}).

The zero-coupling expression is given in
Eq.~\eqref{eq:free-n4-current-retarded}. Using the recurrence
relation $\psi(1+z)=\psi(z)+1/z$, we can write it as%
\footnote{
The free result is valid for arbitrary $N_c$. At leading
planar order, the colour factor $N_c^2-1$ is replaced by
$N_c^2$.
}
\begin{equation}
G^{R,\lambda=0}_{J_xJ_x}(\omega,\mathbf{0})
=
\frac{(N_c^2-1)T^2}{12}
\Bigl\{
i\wfr+\wfr^2
\Bigl[
\psi\Bigl(-\frac{i\wfr}{2}\Bigr)
+2\psi\Bigl(\frac{1-i\wfr}{2}\Bigr)
\Bigr]
\Bigr\}.
\label{eq:free-n4-current-retarded-x}
\end{equation}
This retarded function has simple poles on the negative imaginary
axis at $\wfr_n=-in$, $n=1,2,\ldots$.
At infinite 't Hooft coupling and to leading order in the
large-$N_c$ expansion, holography instead gives
\begin{equation}
G^{R,\lambda\to\infty}_{J_xJ_x}(\omega,\mathbf{0})
=
\frac{N_c^2T^2}{8}
\Bigl\{
i\wfr+\wfr^2
\Bigl[
\psi\Bigl(\frac{(1-i)\wfr}{2}\Bigr)
+\psi\Bigl(-\frac{(1+i)\wfr}{2}\Bigr)
\Bigr]
\Bigr\},
\label{current-holographic}
\end{equation}
whose simple poles form two off-axis sequences,
$\wfr_n=n(\pm1-i)$, $n=1,2,\ldots$.

These two limiting expressions do not determine a unique
evolution of the poles with coupling, even if meromorphy is
assumed throughout. Three possible scenarios illustrate the
ambiguity. Distinct poles on the imaginary axis may approach
one another, collide, and move off the axis as
reflection-related pairs. For example, the poles in the non-interacting field theory located at 
$\{-i(2n-1),-2in\}$ could evolve into the holographic pair
$\{n-in,-n-in\}$. Alternatively, each  pole in the non-interacting theory  could be the
coincident limit of two simple-pole contributions that separate
at non-zero coupling. Their coincidence need not produce a
double pole: if the residues have finite limits with a
non-zero sum, the two contributions combine into a single
simple pole. This second scenario therefore requires a special
coincidence at zero coupling, rather than the ordinary motion
of a single non-degenerate pole. There is a third scenario: as the coupling increases from zero, the poles on the imaginary axis move down to $-i \infty$, and the two side branches arrive from $\pm \infty$.

As a simple, purely hypothetical illustration of the second
scenario, an explicit interpolation can be constructed at
leading planar order. Writing
$G_h^R=N_c^2T^2\mathcal F_h(\wfr)$, consider
\begin{equation}
\begin{aligned}
\mathcal F_h(\wfr)
=2ia(h)\wfr+\frac{h^2\log2}{4}\wfr^2
+\wfr^2\sum_{\sigma=\pm1}
\left[
a(h)\psi(z_\sigma)
+b(h)\psi\!\left(z_\sigma+\frac12\right)
\right],
\end{aligned}
\label{eq:current-interpolation}
\end{equation}
where the parameters are given by
\begin{equation}
a(h)=\frac{2+h^2}{48},
\qquad
b(h)=\frac{4-h^2}{48},
\qquad
z_\sigma=-\frac{i\wfr}{2(1+\sigma ih)},
\qquad 0\leq h\leq1.
\end{equation}
The recurrence and duplication identities for the digamma
function show that $h=0$ reproduces the free retarded function 
\eqref{eq:free-n4-current-retarded-x}, with $N_c^2-1$
replaced by $N_c^2$, whereas $h=1$ reproduces the holographic retarded function  \eqref{current-holographic}, including its residues.
The explicit term proportional to $\wfr^2\log2$ is a real
contact term chosen to match the displayed endpoint expressions
exactly. The non-zero poles follow the trajectories
\begin{equation}
\wfr_{n,\pm}(h)=\pm nh-in,
\qquad n=1,2,\ldots.
\label{eq:current-pole-splitting}
\end{equation}
At $h=0$, each coincident pair gives one simple pole. For $h>0$, the poles separate into two off-axis sequences.
The interpolating family is analytic in the upper half-plane,
satisfies the retarded reality condition, has positive spectral
density at positive real frequency, and preserves the coefficient
of the leading ultraviolet logarithm.

More generally, meromorphy of the endpoint expressions does
not imply meromorphy at intermediate coupling. Thermal masses
and scattering can generate branch cuts, as illustrated by
weak-coupling analyses of other thermal correlation functions 
\cite{Hartnoll:2005ju,Moore:2018mma}. 
The broadening of the collisionless zero-frequency transport
contribution is not included in this illustrative interpolation
and must also be determined separately.
Finite-coupling information about both pole positions and
residues is therefore needed to distinguish these scenarios
from more general reorganisations involving poles and cuts.

The corresponding symmetrised autocorrelation function at zero
't Hooft coupling is
\begin{equation}
\begin{aligned}
G_{{\rm sym},JJ}^{\lambda=0}(\omega,\mathbf0)
={}&
\frac{(N_c^2-1)\pi T^2}{24}\,
\wfr^2\coth(\pi\wfr)
\left[
\coth\!\left(\frac{\pi\wfr}{2}\right)
+2\tanh\!\left(\frac{\pi\wfr}{2}\right)
\right]
\\
&+
\frac{(N_c^2-1)\pi T^3}{6}\,\delta(\omega).
\end{aligned}
\label{eq:free-n4-current-wightman}
\end{equation}
The first line follows from the fluctuation-dissipation
relation. The separate zero-frequency term describes the
non-decaying occupation-number contribution in the strictly
free theory and is not determined by the regular retarded function.\footnote{
For the current normalisation used here, the free
susceptibility is
$\chi_{\rm free}=(N_c^2-1)T^2/4$
\cite{Teaney:2006nc}.
The time-independent contribution to the spatially integrated
autocorrelation of one current component is
$C_0=T\chi_{\rm free}/3$.
With our Fourier convention, it contributes
$2\pi C_0\delta(\omega)$ to
Eq.~\eqref{eq:free-n4-current-wightman}.
}
The regular part can equivalently be written as
\begin{equation}
G_{{\rm sym},JJ}^{ {\rm reg}, \lambda=0}(\omega,\mathbf0)
=
\frac{(N_c^2-1)\pi T^2}{48}\,\wfr^2
\left[
6+\frac{1}{\sinh^2(\pi\wfr/2)}
-\frac{2}{\cosh^2(\pi\wfr/2)}
\right].
\label{eq:free-n4-current-wightman-regular}
\end{equation}
Its analytic continuation has double poles at
\begin{equation}
\wfr_n^\pm=\pm in,
\qquad
\omega_n^\pm=\pm2\pi iTn,
\qquad n=1,2,\ldots,
\end{equation}
with even and odd $n$ arising from the scalar and fermion
sectors, respectively. The apparent singularity at the origin
is removable, with
$G_{{\rm sym},JJ}^{\rm reg}(0,\mathbf0)
=(N_c^2-1)T^2/(12\pi)$.
The inverse Fourier transform,
\begin{equation}
G_{{\rm sym},JJ}(t)
=
\int_{-\infty}^{\infty}\frac{d\omega}{2\pi}\,
e^{-i\omega t}
G_{{\rm sym},JJ}(\omega,\mathbf0),
\end{equation}
can be evaluated explicitly. Writing $x=\pi Tt$, we obtain
\begin{equation}
\begin{aligned}
G_{{\rm sym},JJ}^{\lambda=0}(t)
={}&
-\frac{N_c^2-1}{32\pi}\,\delta''(t)
+\frac{(N_c^2-1)T^3}{12}
\\
&+
\frac{(N_c^2-1)T^3}{6}
\left[
\frac{x\coth x-1}{\sinh^2x}
-
\frac{2x\coth(2x)-1}{\sinh^2(2x)}
\right],
\end{aligned}
\label{eq:free-n4-current-wightman-time}
\end{equation}
where the delta-function contribution from Eq.~\eqref{eq:free-n4-current-wightman} has been re-instated. The first term is the vacuum contribution, whose
frequency-space expression is
$(N_c^2-1)\omega^2/(32\pi)$.
The constant term is the transform of the collisionless
zero-frequency delta function. The remaining contribution
is a smooth, even function that decays exponentially at
large $|t|$. Its apparent singularity at $t=0$ is removable:
the expression in square brackets vanishes there.
Consequently, after subtracting the vacuum contribution
proportional to $\delta''(t)$, we find
\begin{equation}
G_{{\rm sym},JJ}^{{\rm th}, \lambda=0}(0)
=
\frac{(N_c^2-1)T^3}{12}.
\end{equation}
For $t\neq0$, Eq.~\eqref{eq:free-n4-current-wightman-time}
can then be written as a sum over Matsubara frequencies:
\begin{equation}
\begin{aligned}
G_{{\rm sym},JJ}^{\lambda=0}(t)
={}&
\frac{(N_c^2-1)T^3}{12}
\\
&+
\frac{(N_c^2-1)T^3}{12}
\sum_{n=1}^{\infty}
\bigl[3-(-1)^n\bigr]
n(2\pi Tn|t|-2)e^{-n2\pi T|t|}.
\end{aligned}
\label{eq:free-n4-current-wightman-modes}
\end{equation}
The even-$n$ terms arise from the scalar sector and the
odd-$n$ terms from the fermion sector. The factors linear
in $|t|$ reflect the double poles of the frequency-space
symmetrised function. At late times, the full symmetrised current autocorrelation
function approaches the non-zero constant
$(N_c^2-1)T^3/12$, reflecting the non-decaying occupation-number
contribution in the collisionless theory.

The distribution of poles in the complex frequency plane and
the time-dependent autocorrelation function are shown in
Fig.~\ref{fig:Gsym-poles-free}.

\subsection{An analytic current autocorrelation function in $2+1$ dimensions}
Our second analytic example of an autocorrelation function
concerns the retarded function of a conserved \(R\)-symmetry current
in the \(2+1\)-dimensional conformal field theory describing
the low-energy dynamics of a stack of \(N\) coincident
M2-branes. A concrete realisation of this CFT is provided by
the ABJM theory \cite{Aharony:2008ug}, a three-dimensional
superconformal Chern-Simons-matter theory with gauge group
\(U(N)_k\times U(N)_{-k}\). Its matter sector contains four
complex scalar fields and their fermionic superpartners,
transforming in bifundamental representations of the two
gauge groups. Unlike an ordinary Yang-Mills theory, the
gauge fields have Chern-Simons kinetic terms, with opposite
integer levels \(k\) and \(-k\) for the two gauge-group factors.
The theory has \(\mathcal N=6\) supersymmetry and an
\(SU(4)_R\) global \(R\)-symmetry, but for \(k=1,2\) the
supersymmetry is enhanced to \(\mathcal N=8\). Here \(N\)
is the rank of each gauge-group factor and, in the M-theory
interpretation, the number of coincident M2-branes.
The holographic description applies in the large-\(N\),
strongly coupled regime of the field theory. In ABJM theory,
the natural 't Hooft coupling is \(\lambda=N/k\), so that
for fixed \(k\) the large-\(N\) limit is also a strong-coupling
limit, \(\lambda\gg1\).%
\footnote{
In the explicit formulae below, we specialise to \(k=1\),
corresponding to the unorbifolded M2-brane theory with internal
space \(S^7\), and work at leading order in the large-\(N\)
expansion. We use the \(R\)-current normalisation of
ref.~\cite{Herzog:2007ij}, for which the dual four-dimensional
Maxwell coupling satisfies
\(g_{\mathrm{4D}}^{-2}=\sqrt{2}N^{3/2}/(6\pi)\).
The numerical coefficients below refer to this choice.
}

\begin{figure}[h]
\centering
\includegraphics[width=0.45\textwidth]{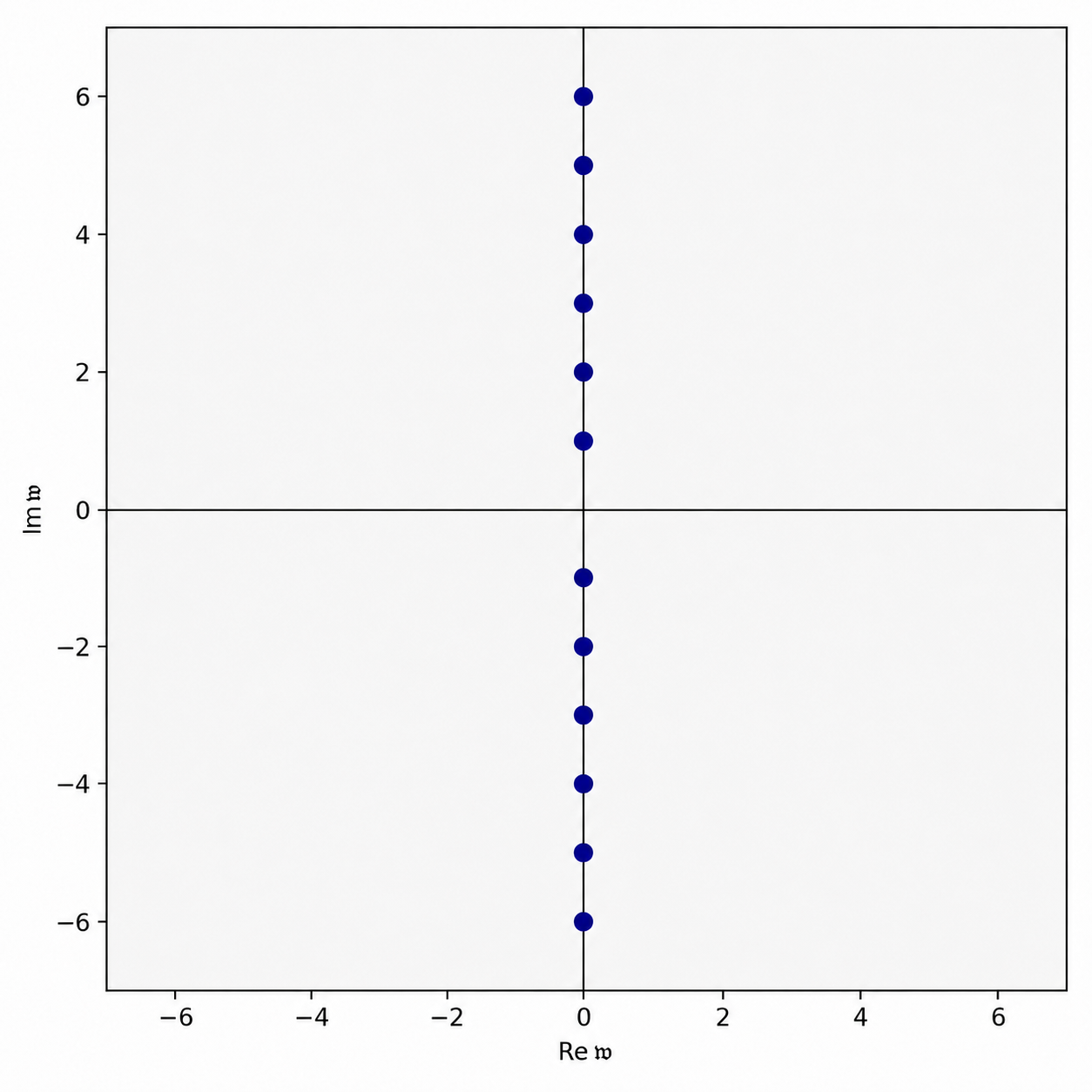}
\hspace{0.05\textwidth}
\includegraphics[width=0.45\textwidth]{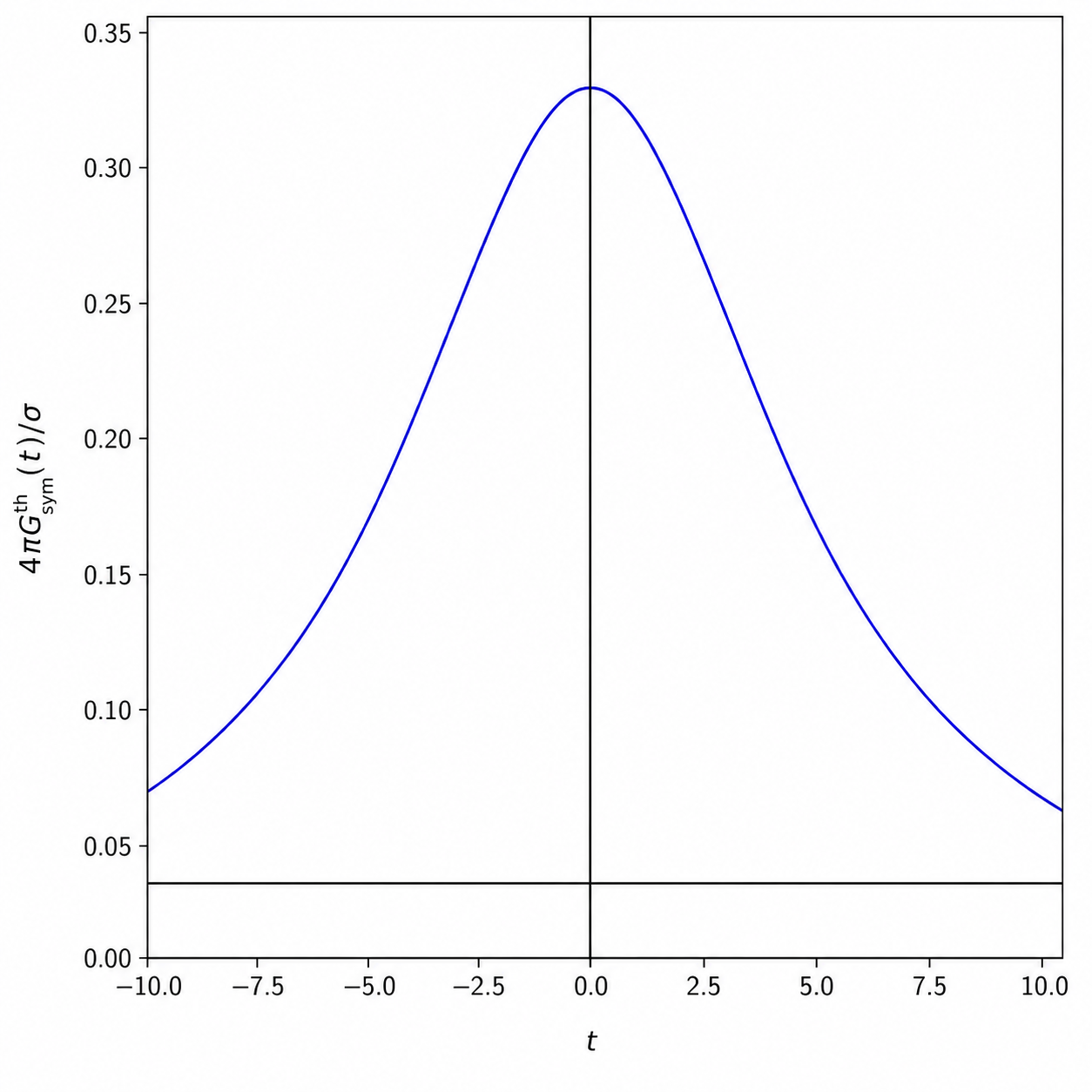}
\caption{{\small
The poles of the current-current autocorrelation function
$G_{\rm sym}(\omega)$ \eqref{eq:M2-Gsym-frequency-x} in
$2+1$ dimensions in the complex frequency plane (left panel).
The normalised thermal part of the autocorrelation function,
$G_{\rm sym}^{\rm th}(t)$, in the time domain (right panel).
}}
\label{fig:ABJM-poles}
\end{figure}

At finite temperature and vanishing background charge density,
the theory is holographically described by a planar
AdS\(_4\)-Schwarzschild black brane. A conserved current
associated with the \(R\)-symmetry is dual to a Maxwell gauge
field propagating in this four-dimensional gravitational
background, and the relevant equations of motion were written
in ref.~\cite{Herzog:2002fn}. At zero wave vector, the
fluctuation equations can be solved exactly. Applying the
prescription of ref.~\cite{Son:2002sd} gives the retarded function 
\begin{equation}
G^R(\omega,0)
=
-i\frac{\sqrt{2}}{6\pi}N^{3/2}\omega,
\label{corr-2d}
\end{equation}
modulo real contact terms, which do not affect the regular
dissipative conductivity at non-zero frequency. The retarded function
is an entire function of complex frequency. The Green-Kubo
formula gives%
\footnote{
The same result can be obtained by noting that, at zero spatial
momentum, electromagnetic self-duality of the four-dimensional
Maxwell theory implies that the corresponding optical
conductivity is independent of frequency \cite{Herzog:2007ij}.
}
\begin{equation}
\sigma
=
-\lim_{\omega\to0}
\frac{\operatorname{Im}G^R(\omega,0)}{\omega}
=
\frac{\sqrt{2}}{6\pi}N^{3/2},
\end{equation}
and the spectral function
\begin{equation}
\rho(\omega,0)
=
-2\,\operatorname{Im}G^R(\omega,0)
=
2\sigma\omega.
\end{equation}
The autocorrelation function is
\begin{equation}
G_{\rm sym}(\omega,0)
=
\frac12
\coth\!\left(\frac{\omega}{2T}\right)
\rho(\omega,0)
=
\frac{\sqrt{2}}{6\pi}N^{3/2}
\omega\coth\!\left(\frac{\omega}{2T}\right).
\label{eq:M2-Gsym-frequency-x}
\end{equation}
The poles of $G_{\rm sym}(\omega,0)$, which arise entirely
from the standard $\coth(\omega/2T)$ prefactor in
Eq.~\eqref{eq:M2-Gsym-frequency-x}, are shown in the left
panel of Fig.~\ref{fig:ABJM-poles}. The Green-Kubo relation
expressed in terms of this function gives
\begin{equation}
\sigma_{\rm DC}
=
\frac{1}{2T}G_{\rm sym}(0,0)
=
\sigma
=
\frac{\sqrt{2}}{6\pi}N^{3/2},
\end{equation}
as expected. Unlike in \(3+1\) dimensions, the conductivity
in a \(2+1\)-dimensional conformal field theory is dimensionless (or, rather, inversely proportional to $\hbar$, if we reinstate the units).

The inverse Fourier transform~\eqref{fourier-t} gives the
time-domain correlation function. We first separate the vacuum
contribution from the thermal correction:
\begin{equation}
G_{\rm sym}(\omega,0)
=
\sigma|\omega|
+
\frac{2\sigma|\omega|}{e^{|\omega|/T}-1}.
\label{eq:M2-Gsym-vac-thermal}
\end{equation}
In contrast with the \(3+1\)-dimensional case, the
zero-temperature contribution does not give a local contact
term. Instead, it gives the zero-temperature power-law
singularity
\begin{equation}
G_{\rm sym}^{\rm vac}(t)
=
-\frac{\sigma}{\pi t^2},
\qquad t\neq0,
\end{equation}
understood distributionally. For $t\neq0$, the complete
result is
\begin{equation}
G_{\rm sym}(t)
=
-\pi\sigma T^2\operatorname{csch}^2(\pi Tt)
=
-4\pi\sigma T^2
\sum_{n=1}^{\infty}n\,e^{-2\pi nT|t|}.
\label{eq:M2-Gsym-time-x}
\end{equation}
The finite-temperature part obtained by subtracting the
vacuum expectation value is a nonsingular function,%
\footnote{
Vacuum subtraction changes the large-time behaviour. At fixed
$T$, the full correlator in
Eq.~\eqref{eq:M2-Gsym-time-x} decays exponentially, whereas
$G_{\rm sym}^{\rm th}(t)\sim\sigma/(\pi t^2)$ as
$|t|\to\infty$. This algebraic term arises solely from
subtracting the vacuum contribution--it is not a hydrodynamic
long-time tail generated by mode coupling. Equivalently, in
frequency space, subtracting $\sigma|\omega|$ introduces a
cusp at $\omega=0$ into $G_{\rm sym}^{\rm th}(\omega,0)$,
although the full finite-temperature function
$G_{\rm sym}(\omega,0)$ is analytic there. The pole plot
in Fig.~\ref{fig:ABJM-poles} refers to the full correlator, rather than 
 to the complete singularity structure of its
vacuum-subtracted part. These statements concern the
leading large-$N$ expressions used in this subsection.
}
\begin{align}
G_{\rm sym}^{\rm th}(t)
\equiv
G_{\rm sym}(t;T)-G_{\rm sym}(t;T=0)
=
\sigma
\left[
\frac{1}{\pi t^2}
-\pi T^2\operatorname{csch}^2(\pi Tt)
\right],
\label{eq:M2-Gsym-thermal-time-x}
\end{align}
whose limit as $t\to0$ is finite:
\begin{equation}
G_{\rm sym}^{\rm th}(0)
=
\frac{\pi}{3}\sigma T^2.
\end{equation}

The time-domain Green-Kubo formula is most conveniently
implemented using the vacuum-subtracted correlator
\eqref{eq:M2-Gsym-thermal-time-x}. This subtraction does not
change the zero-frequency value because
$G_{\rm sym}^{\rm vac}(\omega=0,0)=0$. Thus,
\begin{align}
\sigma_{\rm DC}
=
\frac{1}{T}
\int_0^\infty dt\,G_{\rm sym}^{\rm th}(t)
=
\frac{\sigma}{T}
\int_0^\infty dt\,
\left[
\frac{1}{\pi t^2}
-\pi T^2\operatorname{csch}^2(\pi Tt)
\right]
=
\sigma,
\end{align}
as expected. The vacuum-subtracted time-domain integral
therefore agrees with the frequency-space Green-Kubo
result. The right panel of Fig.~\ref{fig:ABJM-poles} shows
$4\pi G_{\rm sym}^{\rm th}(t)/\sigma$ in units $2\pi T=1$.

The analytic examples illustrate how the time dependence of
a symmetrised autocorrelation function depends on the
singularity structure and the associated spectral weights,
as well as on the thermal factor and vacuum subtraction.
Although holographic current and stress correlators have
similar pole distributions, their time-domain profiles also
depend on the residues. The M2 example in
Fig.~\ref{fig:ABJM-poles} illustrates a further distinction:
the retarded function
$G^R_{J_xJ_x}(\omega,\mathbf0)=-i\sigma\omega$
has no relaxation poles, whereas the imaginary-axis poles
of its symmetrised counterpart arise from the thermal factor
$\coth(\omega/2T)$. Moreover, the $t^{-2}$ term in the
vacuum-subtracted autocorrelation function is introduced
by the subtraction. A resemblance between this function
and the MD result therefore does not imply a common
relaxation spectrum. In the classical MD representation,
the inferred non-zero lower-half-plane poles are related
to the retarded response through the classical
fluctuation-dissipation relation. Their contributions to
relaxation and transport are examined in
Section~\ref{sim_results}.

\section{Long-time tails of the autocorrelation functions}
\label{long-time-tails}
Hydrodynamic fluctuations produce contributions to equilibrium
correlation functions that cannot be represented by a finite sum of
exponentially damped modes. Although the off-diagonal stress has no
hydrodynamic pole at zero wave vector in linearised
hydrodynamics, its nonlinear coupling to pairs of hydrodynamic
modes generates an algebraic long-time tail. This is a standard
result of mode-coupling theory
\cite{ErnstDorfman:1975,ErnstHaugeVanLeeuwen:1976II,Forster1975}.
Here we quote the result in three spatial dimensions and compare
it with its relativistic counterpart.

For the classical fluid, the spatially integrated stress
autocorrelation of Eq.~\eqref{Cxy-definition} is
\begin{equation}
C_{xy}(t)
=V\langle\delta\Pi_{xy}(t)\delta\Pi_{xy}(0)\rangle
=V G_{\rm sym}(t),
\label{eq:md-tail-correlator}
\end{equation}
where $\Pi_{xy}$ is the volume-averaged microscopic stress,
$\delta\Pi_{xy}=\Pi_{xy}-\langle\Pi_{xy}\rangle$, and the last
equality holds in isotropic equilibrium with the definition
\eqref{eq:Gshear}. 
Its Green-Kubo integral~\eqref{shear-visc-classical-GK} gives the
physical shear viscosity, denoted by $\eta_R$ in this section and by
$\eta$ in the MD results.
For a one-component Galilean fluid, the leading long-time
contribution is
\begin{equation}
C_{xy}(t)\sim\frac{A_3}{|t|^{3/2}},
\qquad
A_3=\frac{(k_BT)^2}{15}
\left[
\frac{7}{(8\pi\nu)^{3/2}}
+\frac{1}{(4\pi\Gamma_s)^{3/2}}
\right],
\label{eq:md-stress-tail}
\end{equation}
with the thermodynamic limit taken before the long-time limit.
This is the $d=3$ specialisation of Eqs.~(32d) and (33b) of
ref.~\cite{ErnstHaugeVanLeeuwen:1976II}, whose shear-current
correlator has the same normalisation as $C_{xy}$.
The first term comes from pairs of transverse shear modes and
the second from pairs of oppositely propagating sound modes.
Here $\nu=\eta_R/\rho$, where $\rho=mn$ is the mass density
and $n=N/V$ is the particle number density. The sound attenuation
coefficient is defined by
$\omega_\pm(q)=\pm v_s q-i\Gamma_s q^2/2+\cdots$ and is given by
\begin{equation}
\Gamma_s
=\frac{\zeta_R+\frac43\eta_R}{\rho}
+\left(\frac{c_p}{c_v}-1\right)D_T,
\qquad
D_T=\frac{\kappa_R}{\rho c_p},
\label{Gamma-s-d3}
\end{equation}
where $v_s$ is the adiabatic sound speed, $\zeta_R$ and
$\kappa_R$ are the bulk viscosity and thermal conductivity,
and $c_p$ and $c_v$ are the specific heats per unit mass.
All transport coefficients in these expressions are their
physical long-wavelength values. The heat mode does not
contribute to the leading tail because its weight in the
momentum-density autocorrelation vanishes as $q^2$ at small
wave number. The tail determines a non-analytic term in the two-sided Fourier
transform, $C_{xy}(\omega)=\int_{-\infty}^{\infty}dt\,
e^{i\omega t}C_{xy}(t)$. For real $\omega\to0$,
\begin{equation}
C_{xy}(\omega)
=2k_BT\eta_R-\sqrt{8\pi}A_3|\omega|^{1/2}+\cdots.
\label{eq:md-symmetric-tail}
\end{equation}
The constant term is fixed by the Green-Kubo relation. The
square-root cusp is the frequency-space manifestation of the
$|t|^{-3/2}$ tail. Similarly, the classical
fluctuation-dissipation relation~\eqref{Cxy-FDT} gives the retarded stress
response
\begin{equation}
\begin{aligned}
G^R_{T_{xy}T_{xy}}(\omega,\mathbf0)
={}&P_R-i\eta_R\omega
+\frac{k_BT}{240\pi}
\left[
\frac{7}{\nu^{3/2}}
+\left(\frac{2}{\Gamma_s}\right)^{3/2}
\right]
(|\omega|+i\omega)\sqrt{|\omega|}+\cdots,
\end{aligned}
\label{eq:md-retarded-tail}
\end{equation}
for real frequency near the origin. We use the stress-response
convention in which the local contact terms give the physical
pressure $P_R$ as the static term. The tail is integrable in three dimensions,
so it is compatible with a finite shear viscosity. Nevertheless,
the retarded correlator has a branch point at $\omega=0$:
the $|\omega|^{3/2}$ contribution dominates the analytic
$\omega^2$ term at sufficiently small frequency.

The same mechanism operates in relativistic fluids. In units
$c=1$, the momentum susceptibility is the enthalpy density
$\epsilon_R+P_R$, rather than the mass density. The corresponding
shear diffusion constant is therefore
\begin{equation}
D_\eta=\frac{\eta_R}{\epsilon_R+P_R}.
\end{equation}
For a conformal relativistic fluid in $3+1$ dimensions at zero
chemical potential, $\Gamma_s=4D_\eta/3$.
Replacing $\nu$ by $D_\eta$ and making this substitution in
Eq.~\eqref{eq:md-stress-tail} gives
\begin{equation}
C_{xy}(t)
\sim
\frac{(k_BT)^2}{15(8\pi D_\eta|t|)^{3/2}}
\left[
7+\left(\frac32\right)^{3/2}
\right],
\qquad |t|\to\infty,
\label{eq:relativistic-stress-tail}
\end{equation}
where $C_{xy}$ is now the same spatially integrated correlator of
$T_{xy}$ for the relativistic fluid. This is the
shear-stress long-time tail obtained by Kovtun and Yaffe
\cite{Kovtun:2003vj}. The same substitutions in
Eq.~\eqref{eq:md-retarded-tail} reproduce the corresponding
non-analytic retarded contribution
\cite{Kovtun:2011np},
\begin{equation}
\delta G^R_{T_{xy}T_{xy}}(\omega,\mathbf0)\big|_{\rm nonanalytic}
=
\frac{k_BT}{240\pi D_\eta^{3/2}}
\left[7+\left(\frac32\right)^{3/2}\right]
(|\omega|+i\omega)\sqrt{|\omega|}.
\label{eq:stress-correlator-tail}
\end{equation}
In $SU(N_c)$ ${\cal N}=4$ SYM, the enthalpy density and
shear viscosity are $O(N_c^2)$, while $D_\eta$ is $O(N_c^0)$.
The tail is consequently $O(N_c^0)$ and is suppressed by
$1/N_c^2$ relative to the leading correlator
\cite{Kovtun:2003vj}. At strong coupling it is therefore
absent from the leading classical-supergravity result (Caron-Huot and Saremi reproduced it through a one-loop bulk
calculation \cite{Caron-Huot:2009kyg}). The classical LJTS fluid has no analogous large-$N_c$ suppression
of hydrodynamic fluctuations. In our simulations, however, the
measured stress autocorrelation functions are well described within the fitting
windows by the finite sums of damped modes presented in
section~\ref{sim_results}, and no distinct interval of
$|t|^{-3/2}$ decay is resolved. The present data do not determine whether the asymptotic tail
is already present but obscured by other contributions and
statistical uncertainty, or whether its asymptotic regime lies
beyond the fitted windows. The finite-mode spectra therefore characterise
the relaxation accessible in our simulations, without determining
the asymptotic decay or the associated nonanalytic structure near
$\omega=0$ in the thermodynamic limit. Moreover, an unresolved tail
may be partly absorbed into the fitted mode amplitudes and
frequencies. Agreement with the measured autocorrelation functions alone thus
neither excludes such a tail nor establishes that the extracted
pole positions are insensitive to it.

\section{Discussion}
\label{discussion}

A noteworthy feature of our results is that the nature of the
relaxation processes determining the shear viscosity can change
qualitatively with density, even though the viscosity itself
is a smooth function of density. In the Lennard-Jones fluid, the lifetime of the slowest
resolved shear-stress quasinormal mode remains comparable to the effective
mean free time along the entire $T^*\simeq2.3$ isotherm. While the contribution
of this mode to the shear viscosity changes relatively little
with density, at sufficiently large densities the dominant
contribution comes from modes with shorter relaxation times
(see Fig.~\ref{fig:absff}). It would be interesting to understand
the relation between the decomposition of the shear viscosity
in terms of quasinormal modes and the conventional decomposition
into kinetic, interaction and cross contributions.

The approximate agreement with the dilute-gas estimate
$\eta\simeq n k_BT/\Gamma_{\rm slow}$ at the lowest density
is partly fortuitous. The equal-time stress variance is already
about twice its ideal-gas value, while the integrated relaxation
time $\tau_{\rm int}$ is about half the lifetime of the slowest
resolved mode. These two effects largely compensate each other.
As the fluid is compressed, the stress variance in units of its
ideal-gas value increases substantially, whereas the ratio
$\Gamma_{\rm slow}\tau_{\rm int}$ of the integrated relaxation
time to the lifetime of the slowest mode changes relatively
little. The growing discrepancy with the dilute-gas estimate
is therefore due mainly to the enhancement of stress
fluctuations.

A striking feature of the faster relaxation modes is the
apparent collision of a pair of oscillatory poles on the
imaginary axis. On all eight isotherms, the inferred collision
intervals lie within $0.40<n^*<0.50$, close to the minima of
the kinematic viscosity (Fig.~\ref{fig:phase-diagram}).
Along the $T^*\simeq2.3$ isotherm, the dominant contribution
to the shear viscosity shifts from the slowest mode to the
faster group across the inferred collision interval. Of course, {\it a priori}, 
a pole collision at non-zero complex frequency need not
 produce an extremum of a transport coefficient
determined by the zero-frequency response. Moreover, the
faster group includes a purely decaying mode which does not
participate in the collision. Whether the spectral
rearrangement and the viscosity minimum have a common
microscopic origin therefore remains an open question.
Varying the interaction potential would help establish
whether this behaviour is common to a wider class of fluids
or is specific to the Lennard-Jones model.

The oscillatory modes are present already at the lowest
densities studied, where their frequencies depend only weakly
on density. Such modes are absent from the spatially
homogeneous Boltzmann description with detailed balance.
They may reflect the dynamics of individual particle
encounters rather than collective motion. A calculation
of the short-time stress correlations from two-particle
dynamics, together with MD simulations at lower densities,
could help test this interpretation. More generally, it would be interesting to understand how
the Boltzmann relaxation spectrum emerges from the microscopic
dynamics in the dilute limit, where the
kinetic and microscopic encounter timescales become well separated.

The presence of both purely decaying and oscillatory modes
in the Lennard-Jones fluid and in holographic plasmas at
finite charge density is noteworthy, given the different
microscopic dynamics of these systems.  Together with recent results for the SYK
model~\cite{Dodelson:2024atp,Dodelson:2026temperature}, this motivates
the search for common features of thermal relaxation spectra beyond
the domain of classical holography. In Section~\ref{holography_results},
we have obtained explicit time-domain expressions for current
autocorrelation functions at zero and infinite coupling in
$\mathcal{N}=4$ SYM and at strong coupling in the M2-brane theory.
These examples show how the poles, their residues and the ultraviolet
structure of the correlators enter the description of relaxation and
transport.
They also illustrate an important distinction: exponential decay of a
quantum symmetrised autocorrelation function need not signify a relaxation pole 
of the retarded response, as the M2-brane
example demonstrates. For the R-current of $\mathcal{N}=4$ SYM, we have
constructed an illustrative interpolation between the free and
strong-coupling retarded correlators. The actual evolution of their
singularities, including how the ballistic contribution broadens
and what relaxation structure replaces it at non-zero coupling,
remains to be understood.

A limitation of our MD analysis is that a finite sum of damped modes can
also approximate continuous spectral weight~\cite{Moore:2018mma}. Thus, neither the stability of
the inferred spectrum under resampling nor the agreement
with the viscosity computed directly from the Green-Kubo
formula establishes that the singularities of the exact
response function are isolated poles. Our numerical analysis
does not resolve the coalescence of the two poles on the
imaginary axis, nor does it resolve the hydrodynamic long-time
tail discussed in Section~\ref{long-time-tails}. It is possible
that the latter affects the spectrum inferred from the MD
data, even though its algebraic decay is eventually cut off
by the finite size of the system. It would be desirable to
extend the present analysis to larger system sizes, improve
the statistics and explore the density dependence of the
spectrum in greater detail in the vicinity of the conjectured
pole collision.

An extension of the present analysis to non-zero wave vector
would allow us to study the relation between the resolved
modes and hydrodynamic excitations. This could also help in
constructing and testing fluid equations which incorporate
transient degrees of freedom.

A more speculative possibility is to apply a similar analysis
to holographic matrix models, where real-time simulations
are possible~\cite{Asplund:2012tg,Dodelson:2026hjm}.
Such simulations could be used to investigate whether, and
in what form, signatures of black-hole curvature singularities
persist in thermal correlators beyond the classical-gravity
limit~\cite{Fidkowski:2003nf,Festuccia:2005pi,Dodelson:2023vrw,
Grozdanov:2026cut,JiaRangamani:2026Spectral,HartnollZhiboedov:2026,
Komargodski:2026oob}. This would, however, require access to
asymptotic spectral information, a substantially more difficult
problem than resolving the few modes considered here.

The main appeal of the spectral approach to transport is that it
reveals changes in relaxation dynamics that are not apparent from
the transport coefficients alone. Molecular dynamics, kinetic theory
and holography offer complementary ways to investigate these changes
across very different microscopic systems.

\begin{acknowledgments}
We would like to thank Sean Hartnoll, Robin Karlsson, Daniel Plummer and Fedor Popov for helpful discussions. P.K. is supported in part by the UKRI4240 grant “University of Southampton Particle Physics Theory Consolidated Grants 2025”. A.O.S.~is partially supported by the UK STFC grant ST/X000761/1 and by the UKRI4236 grant. 
The research leading to these results has been supported by  UK Research and Innovation (UKRI) grant no. UKRI8043 in partnership with the US National Science Foundation (NSF).
Large language models (OpenAI GPT-6 Astra and Anthropic Claude Fable 5.1) were used to assist with editing the text and with writing the analysis code. All results, analyses and conclusions are the authors' own, and the authors take full responsibility for the content.
\end{acknowledgments}

\appendix

\section{Autocorrelation functions and transport coefficients}
\label{app-kubo-collection}
For convenience, we collect here some standard relations between
thermal two-point functions, spectral densities, and first-order
transport coefficients \cite{Forster1975}. We use units in which
$\hbar=1$ and $k_{\rm B}=1$, and work in $d+1$ spacetime
dimensions. Consider a Hermitian
bosonic operator $O(x)$, where $x=(t,\mathbf x)$ and
$O(0)\equiv O(0,\mathbf0)$. For the KMS relation used below,
$O$ is assumed to be neutral under any conserved charges whose
chemical potentials enter the equilibrium density operator.
Correlation functions are understood to be connected whenever
the corresponding one-point functions are non-zero. The two Wightman functions are defined by
\begin{align}
G^{>}(x)
&\equiv
\langle O(x)O(0)\rangle,
\\
G^{<}(x)
&\equiv
\langle O(0)O(x)\rangle.
\end{align}
The spectral density is the expectation value of the commutator,
\begin{equation}
\rho(x)
\equiv
\langle[O(x),O(0)]\rangle
=
G^{>}(x)-G^{<}(x),
\end{equation}
while the retarded function is
\begin{equation}
G^R(x)
\equiv
-i\theta(t)\langle[O(x),O(0)]\rangle
=
-i\theta(t)\rho(x).
\end{equation}
With the Fourier convention
\begin{equation}
G(\omega,\mathbf q)
=
\int_{-\infty}^{\infty}dt
\int d^d x\,
e^{i\omega t-i\mathbf q\cdot\mathbf x}
G(t,\mathbf x),
\end{equation}
one has
\begin{equation}
\rho(\omega,\mathbf q)
=
-2\,\operatorname{Im}G^R(\omega,\mathbf q).
\end{equation}
The symmetrised correlation function is defined by
\begin{equation}
G_{\rm sym}(x)
\equiv
\frac12\langle\{O(x),O(0)\}\rangle
=
\frac12\left[G^{>}(x)+G^{<}(x)\right].
\end{equation}
For comparison with molecular dynamics, one must first
integrate the stress correlation function over space.
The resulting zero-wave-vector correlator is $V$ times
the autocorrelation of the volume-averaged stress.
We return to this normalisation below.
In thermal equilibrium, the KMS relation
\begin{equation}
G^{>}(\omega,\mathbf q)
=
e^{\omega/T}G^{<}(\omega,\mathbf q)
\end{equation}
implies
\begin{equation}
\rho(\omega,\mathbf q)
=
2\tanh\!\left(\frac{\omega}{2T}\right)
G_{\rm sym}(\omega,\mathbf q).
\label{eq:fdt-undivided}
\end{equation}
For non-zero real frequency, this is equivalent to the usual
fluctuation-dissipation relation,
\begin{align}
G_{\rm sym}(\omega,\mathbf q)
=
\frac12
\coth\!\left(\frac{\omega}{2T}\right)
\rho(\omega,\mathbf q)
=
-\coth\!\left(\frac{\omega}{2T}\right)
\operatorname{Im}G^R(\omega,\mathbf q).
\label{fluc-diss}
\end{align}
At zero frequency, a separate contribution must be allowed:
\begin{equation}
G_{\rm sym}(\omega,\mathbf q)
=
2\pi C_0(\mathbf q)\delta(\omega)
+
G_{\rm sym}^{\rm reg}(\omega,\mathbf q).
\label{eq:symmetric-zero-frequency-decomposition}
\end{equation}
Here $C_0(\mathbf q)$ is the weight of a time-independent
contribution to the spatially Fourier-transformed correlator.
The superscript ``reg'' means that the zero-frequency delta
function has been removed. The same delta function appears in $G^{>}$ and
$G^{<}$ and cancels in their difference. Equivalently,
multiplication by $\tanh(\omega/2T)$ in
Eq.~\eqref{eq:fdt-undivided} annihilates it. Its weight is
therefore not determined by the commutator spectral density
or by the regular retarded function.%
\footnote{
A non-decaying contribution can remain in a connected correlator,
for example through fluctuations of conserved occupation numbers
in a free theory. Subtracting the product of one-point functions
does not remove such fluctuations. This contribution is also
distinct from a local contact term: it is constant in time,
rather than supported at $t=0$.
}
Equation~\eqref{fluc-diss} determines the regular part at
non-zero frequency and its limit at the origin when that limit
exists, but does not reconstruct an independent
$\delta(\omega)$ term. The finite DC transport formulae below
assume the absence of the corresponding non-decaying
contributions.

\subsection*{Conserved current and conductivity}

Consider a conserved current $J_\mu$ in an isotropic medium.
Taking the wave vector along the $z$-direction,
$\mathbf q=q\hat{\mathbf z}$, we choose a transverse component
$J_x$ and define
\begin{equation}
\begin{split}
G^R_{JJ}(\omega,q)
\equiv G^R_{J_xJ_x}(\omega,q)
=-i\int_0^\infty dt\int d^d x\,
e^{i\omega t-iqz}
\left\langle
[J_x(t,\mathbf x),J_x(0,\mathbf0)]
\right\rangle.
\end{split}
\end{equation}
The associated spectral density is
\begin{equation}
\rho_{JJ}(\omega,q)
=-2\,\operatorname{Im}G^R_{JJ}(\omega,q).
\end{equation}
To relate this correlator to the conductivity, consider a
spatially uniform external vector potential $A_x(t)$.
With the linear source term
$\delta H=-\int d^d x\,J_x A_x$, the induced current is
\begin{equation}
\delta\langle J_x(\omega)\rangle
=-\mathcal K^R_{JJ}(\omega,\mathbf0)A_x(\omega),
\end{equation}
where the full response kernel is
\begin{equation}
\mathcal K^R_{JJ}(\omega,\mathbf0)
=G^R_{JJ}(\omega,\mathbf0)+C^{\rm ct}_{JJ}.
\end{equation}
The real contact term $C^{\rm ct}_{JJ}$ accounts for any
explicit dependence of the current operator on the applied
field. In non-relativistic electrodynamics, this is the
diamagnetic contribution. In the gauge $A_t=0$, the electric field is
$E_x(t)=-\partial_t A_x(t)$, or
$E_x(\omega)=i\omega A_x(\omega)$ with our Fourier convention.
Comparing the induced current with
$\delta\langle J_x(\omega)\rangle=\sigma(\omega)E_x(\omega)$
therefore gives
\begin{equation}
\sigma(\omega)
=\frac{i}{\omega+i0^+}\,
\mathcal K^R_{JJ}(\omega,\mathbf0).
\label{eq:optical-conductivity-general}
\end{equation}
The prescription $i0^+$ specifies the causal response. The factor $1/(\omega+i0^+)$ makes the behaviour at zero
frequency important. Suppose that the response kernel has
a finite limit as $\omega\to0$, and define
\begin{equation}
D=\lim_{\omega\to0}
\operatorname{Re}\mathcal K^R_{JJ}(\omega,\mathbf0),
\end{equation}
with the wave vector held at zero. The constant term $D$
in the kernel contributes $iD/(\omega+i0^+)$ to the
conductivity. Since
$\operatorname{Re}[i/(\omega+i0^+)]=\pi\delta(\omega)$,
we obtain
\begin{equation}
\operatorname{Re}\sigma(\omega)
=\pi D\,\delta(\omega)
+\operatorname{Re}\sigma_{\rm reg}(\omega).
\end{equation}
Here $D$ is the Drude weight in this convention, and
$\operatorname{Re}\sigma_{\rm reg}$ denotes the remainder
after removal of the delta function. A non-zero Drude
weight gives a singular DC response, even if the regular
part has a finite limit. Its value depends on the full
response kernel, including the contact contribution. At non-zero real frequency, the contact term does not
contribute to the real part of the conductivity. Equation~\eqref{eq:optical-conductivity-general}
then gives
\begin{equation}
\operatorname{Re}\sigma_{\rm reg}(\omega)
=-\frac{\operatorname{Im}G^R_{JJ}(\omega,\mathbf0)}{\omega}
=\frac{\rho_{JJ}(\omega,\mathbf0)}{2\omega},
\qquad \omega\neq0.
\label{eq:kubo-sigma-fourier}
\end{equation}
Thus the commutator spectral density determines the
non-zero-frequency absorption, while the Drude contribution
must be obtained from the zero-frequency limit of the full
response kernel. The fluctuation-dissipation relation~\eqref{fluc-diss}
expresses the same regular conductivity in terms of the
symmetrised current correlator:
\begin{equation}
\operatorname{Re}\sigma_{\rm reg}(\omega)
=\frac{\tanh(\omega/2T)}{\omega}\,
G_{{\rm sym},JJ}^{\rm reg}(\omega),
\qquad \omega\neq0.
\end{equation}
Here zero wave vector is understood, and the superscript
${\rm reg}$ on the symmetrised correlator indicates that
any zero-frequency delta function has been removed. A finite DC conductivity requires both a vanishing Drude
weight and a finite zero-frequency limit of the regular
part. Under these assumptions,
\begin{equation}
\begin{split}
\sigma_{\rm DC}
=\lim_{\omega\to0}
\operatorname{Re}\sigma_{\rm reg}(\omega)
=-\lim_{\omega\to0}
\frac{\operatorname{Im}G^R_{JJ}(\omega,\mathbf0)}{\omega}
=\lim_{\omega\to0}
\frac{\rho_{JJ}(\omega,\mathbf0)}{2\omega}.
\end{split}
\label{eq:kubo-sigma-dc}
\end{equation}
If the symmetrised current correlator also contains no
zero-frequency delta function, its regular part is the
full correlator. Using
$\tanh(\omega/2T)/\omega\to1/(2T)$, we then find
\begin{equation}
\sigma_{\rm DC}
=\frac{1}{2T}\lim_{\omega\to0}
G_{{\rm sym},JJ}(\omega).
\label{eq:sigma-dc-frequency}
\end{equation}

To express the same relation in the time domain, define the
zero-momentum symmetrised current autocorrelation by
\begin{equation}
G_{{\rm sym},JJ}(t)
\equiv
\frac12\int d^d x\,
\left\langle
\left\{
J_x(t,\mathbf x),J_x(0,\mathbf0)
\right\}
\right\rangle .
\label{eq:CJJ-time}
\end{equation}
Its Fourier transform is
\begin{equation}
G_{{\rm sym},JJ}(\omega)
=
\int_{-\infty}^{\infty}dt\,
e^{i\omega t}G_{{\rm sym},JJ}(t).
\end{equation}
The zero-momentum equilibrium autocorrelation is even in time. Thus,
\begin{equation}
\sigma_{\rm DC}
=
\frac{1}{T}\int_0^\infty dt\,G_{{\rm sym},JJ}(t).
\label{eq:kubo-sigma-time}
\end{equation}
A non-zero constant contribution to $G_{{\rm sym},JJ}(t)$
makes this integral divergent at large $t$. In quantum field theory, the time-domain correlator may be singular at $t=0$, 
and the integral may require
a distributional prescription.  Subtracting the vacuum correlation function leaves the transport
coefficient unchanged if its zero-frequency Fourier component
vanishes. When the difference is integrable, this subtraction
gives an ordinary convergent time integral, as in the
strong-coupling examples considered in
Section~\ref{holography_results}.

\subsection*{Stress tensor and shear viscosity}
The shear viscosity is obtained in an analogous way from an
off-diagonal component of the stress tensor, for example
$T_{xy}$, with $x\neq y$. At zero wave vector, define
\begin{align}
G^R_{TT}(\omega,\mathbf0)
\equiv
G^R_{T_{xy}T_{xy}}(\omega,\mathbf0)
=
-i\int_0^\infty dt\int d^d x\,
e^{i\omega t}
\left\langle
[T_{xy}(t,\mathbf x),T_{xy}(0,\mathbf0)]
\right\rangle .
\end{align}
The corresponding spectral density is
\begin{equation}
\rho_{TT}(\omega,\mathbf0)
=
-2\,\operatorname{Im}G^R_{TT}(\omega,\mathbf0).
\end{equation}
For a fluid with no non-decaying shear-stress contribution and
a finite zero-frequency transport limit, the Green-Kubo formula
is
\begin{equation}
\eta
=
-\lim_{\omega\to0}
\frac{\operatorname{Im}G^R_{TT}(\omega,\mathbf0)}{\omega}
=
\lim_{\omega\to0}
\frac{\rho_{TT}(\omega,\mathbf0)}{2\omega}.
\label{eq:kubo-eta-fourier}
\end{equation}
Possible real static or contact terms in the stress response
do not affect the imaginary part entering this limit.
Under the same assumptions, Eq.~\eqref{fluc-diss} gives
\begin{equation}
\eta
=
\frac{1}{2T}G_{{\rm sym},TT}(\omega=0).
\label{eq:eta-sym-frequency}
\end{equation}
Here the value at $\omega=0$ means an ordinary finite limit,
not the value of a distribution containing a delta function.
Define the zero-momentum symmetrised shear-stress
autocorrelation by
\begin{equation}
G_{{\rm sym},TT}(t)
\equiv
\frac12\int d^d x\,
\left\langle
\left\{
T_{xy}(t,\mathbf x),T_{xy}(0,\mathbf0)
\right\}
\right\rangle .
\label{eq:CTT-time}
\end{equation}
Its Fourier transform is
\begin{equation}
G_{{\rm sym},TT}(\omega)
=
\int_{-\infty}^{\infty}dt\,
e^{i\omega t}G_{{\rm sym},TT}(t).
\end{equation}
Since $G_{{\rm sym},TT}(t)$ is even in time, we have
\begin{equation}
\eta
=
\frac{1}{T}\int_0^\infty dt\,G_{{\rm sym},TT}(t).
\label{eq:kubo-eta-time}
\end{equation}
In a collisionless theory, the stress autocorrelation can
contain a non-decaying contribution and hence a separate
$\delta(\omega)$ term. For example, in a classical gas of
non-interacting particles, the particle velocities and the
total shear stress are constant. The Green-Kubo time
integral then does not define a finite shear viscosity.

For comparison with molecular dynamics, consider a homogeneous
system of spatial volume $V$ and the volume-averaged shear stress
$\Pi_{xy}(t)\equiv V^{-1}\int_V d^dx\,T_{xy}(t,\mathbf x)$.
Translational invariance implies
\begin{equation}
G_{{\rm sym},TT}(t)
=\frac{V}{2}\left\langle\left\{\Pi_{xy}(t),\Pi_{xy}(0)\right\}\right\rangle
=V\,G_{\rm sym}(t),
\end{equation}
with $G_{\rm sym}$ the molecular-dynamics autocorrelation function of
Eq.~\eqref{eq:CTT-time-0}. The correlation functions are understood to be
connected. For classical dynamics the observables commute,
$G_{{\rm sym},TT}(t)=C_{xy}(t)$, and Eq.~\eqref{eq:kubo-eta-time}
becomes Eq.~\eqref{eq:GK} of the main text.

Thus, conductivity and shear viscosity can be obtained either
from the low-frequency slope of the corresponding spectral
density or from the time integral of an equilibrium
symmetrised autocorrelation. Independent zero-frequency
contributions must be treated separately in either description.

\section{Mode extraction: criteria and stability under resampling}
\label{app:mode_extraction}
This appendix describes how we extract the mode spectra of
Section~\ref{sim_results} from the MD autocorrelation functions.
The problem is to determine the frequencies and amplitudes of a
finite sum of damped exponentials from noisy samples, without
assuming the number of terms in advance. We first discuss the
limitations of this inference and then describe the procedure:
candidate frequencies are obtained with the matrix-pencil method,
a finite-mode representation is selected for each data set, and
the complete analysis is repeated for bootstrap resamples of the
independent trajectories. The recurrence fractions and error bars
characterise the results of this last step. We conclude with stability checks and an example using MD data.

\subsection*{Exponential analysis of noisy data}
\label{app:why-hard}
Each trajectory provides the average of its three off-diagonal stress components, Eq.~\eqref{eq:Gshear}, divided by its own value at $t=0$. Let $y_n$ denote the mean of these normalised trajectory autocorrelation functions at $t_n=n\Delta t$, with $n=0,\dots,N_t-1$ and $\Delta t^*=0.002$. The mean and its standard error are estimated from $N_{\rm traj}=24$ independent trajectories. Normalising the ensemble average instead would change $y_n$ by less than a tenth of its standard error at every $t_n$.
We use $N_t$ for the number of time samples, to
distinguish it from the particle number. The finite-exponential
representation of Eq.~\eqref{eq:mode_expansion} gives
\begin{equation}
y_n\simeq F(t_n)=\sum_{k=1}^{M}a_kz_k^n,
\qquad
z_k=e^{-i\omega_k\Delta t},
\qquad |z_k|<1.
\label{eq:app-samples}
\end{equation}
Thus $M$ counts individual exponential terms: an oscillatory pair
counts as two. The frequencies are obtained from
$\omega_k=(i/\Delta t)\log z_k$. We use the principal logarithm,
which selects one representative from frequencies differing by
an integer multiple of $2\pi/\Delta t$.

Even a very accurate fit need not determine a unique spectrum.
A familiar example is due to Lanczos
\cite{lanczos1956applied},
\begin{align}
f_3(x)&=0.0951e^{-x}+0.8607e^{-3x}+1.5576e^{-5x},\\
f_2(x)&=0.444e^{-1.87x}+2.069e^{-4.64x}.
\end{align}
On $0\leq x\leq1.15$, their difference is less than
$1.3\times10^{-3}$, or approximately $5\times10^{-4}$ of
$f_3(0)$. These two spectra therefore give nearly indistinguishable
functions at that pointwise accuracy. Whether noisy samples can
distinguish them depends also on their number and covariance.
The difficulty arises because decaying exponentials are not
orthogonal. Nearby decay rates are particularly difficult to
separate, as are oscillatory terms that decay before completing
a period. Related difficulties occur in extracting overtones
from numerical black-hole ringdown signals \cite{Berti:2007dg}.

Our aim is therefore not merely to obtain a good fit, but to
identify frequencies that are recovered when the input data and
analysis choices are varied. Recurrence under resampling measures
this reproducibility within the chosen procedure. It does not
prove that a frequency is an isolated pole of the exact correlator.
The smooth evolution across independently analysed state points
provides a further check, but does not remove the finite-resolution
ambiguity.

\subsection*{The matrix-pencil method}
\label{app:pencil}
The matrix-pencil method reduces exponential fitting to an
eigenvalue problem \cite{56027,370583}.
For a chosen pencil length $L_p$, form two
$L_p\times(N_t-L_p)$ Hankel matrices,
\begin{equation}
(Y_0)_{jm}=y_{j+m},
\qquad
(Y_1)_{jm}=y_{j+m+1},
\label{eq:app-hankel}
\end{equation}
where $j=0,\ldots,L_p-1$ and $m=0,\ldots,N_t-L_p-1$.
For exact exponential data, these matrices factorise as
\begin{equation}
\begin{aligned}
Y_0&=Z_L\,\operatorname{diag}(a_k)\,Z_R^T,\\
Y_1&=Z_L\,\operatorname{diag}(a_k)\,
\operatorname{diag}(z_k)\,Z_R^T,
\end{aligned}
\qquad
(Z_L)_{jk}=z_k^j,
\quad (Z_R)_{mk}=z_k^m.
\label{eq:app-factorization}
\end{equation}
Assume that the $z_k$ are distinct and the amplitudes are non-zero.
Columns of successive powers of different $z_k$ are then linearly
independent, so for $M\leq L_p\leq N_t-M$, $Z_L$ and $Z_R$ have
column rank $M$. Consequently,
\begin{equation}
Y_1-\lambda Y_0
=Z_L\,\operatorname{diag}(a_k)\,
\operatorname{diag}(z_k-\lambda)\,Z_R^T
\end{equation}
has rank $M$ except at $\lambda=z_k$, where its rank drops.
The $z_k$ are equivalently the eigenvalues of the pencil reduced
to its $M$-dimensional signal subspace.

For two exponentials, four samples and $L_p=2$ suffice:
\begin{equation}
Y_0=\begin{pmatrix}y_0&y_1\\y_1&y_2\end{pmatrix},
\qquad
Y_1=\begin{pmatrix}y_1&y_2\\y_2&y_3\end{pmatrix}.
\end{equation}
Their determinant is
\begin{equation}
\det(Y_1-\lambda Y_0)
=a_1a_2(z_1-z_2)^2(\lambda-z_1)(\lambda-z_2).
\label{eq:app-det}
\end{equation}
The roots determine both frequencies, after which the amplitudes
follow from a linear fit. The prefactor also shows the degeneracy
at $z_1=z_2$: two ordinary exponential terms then reduce to one.
Near this limit, small perturbations of the samples can produce
large changes in the inferred frequencies.

Noise generally makes $Y_0$ full rank. We retain only its $r$
largest singular values in the decomposition
$Y_0=U\Sigma V^\dagger$, and form the truncated pseudoinverse
\begin{equation}
Y_{0,r}^{+}=V_r\Sigma_r^{-1}U_r^\dagger.
\end{equation}
The non-zero eigenvalues of $Y_{0,r}^{+}Y_1$ are those of the
smaller matrix
\begin{equation}
A_r=\Sigma_r^{-1}U_r^\dagger Y_1V_r.
\label{eq:app-Ar}
\end{equation}
For exact data and $r=M$, $A_r$ is similar to
$\operatorname{diag}(z_k)$. For noisy data, the rank $r$ specifies
the dimension of the retained subspace and controls the number of
candidate frequencies.

Choosing too small a rank can omit or displace signal components.
Choosing too large a rank introduces additional candidates that
may describe noise or departures from a finite-exponential model.
Such candidates are often less stable under changes of rank,
pencil length and record length, but instability is not a universal
criterion separating noise from signal. We therefore survey all
three choices rather than rely on a single pencil.

We discard candidates with $\operatorname{Im}\omega\geq0$,
with $|\operatorname{Im}\omega|>1/\Delta t$, or with
$|\operatorname{Re}\omega|>\pi/(2\Delta t)$. The last bound
is an imposed restriction to half the Nyquist angular frequency. None of the reported modes
is close to these bounds.

\subsection*{From one data set to one spectrum}
\label{app:survey}
A data set consists of the mean normalised correlation function
and its pointwise standard errors, computed either from all
$24$ trajectories or from a bootstrap resample. The fitted record
ends at the first sampled $t_n$ at which the standard error exceeds
the absolute value of the mean. At every state point the mean
correlator remains positive over the retained record, so this is
where the signal falls below the noise. The retained record usually
extends to $t^*$ of order unity.

\paragraph{Survey.} The pencil is not solved once but for a grid of its free choices. Three record lengths are used: the full retained record of $N_t$ samples, and the same record shortened to its first $5N_t/6$ and $2N_t/3$ samples. The shortened records test the sensitivity to the late-time data and can improve the extraction of rapidly damped components. On each record of $N$ samples, pencils of three lengths are formed, $L_p=N/3$, $N/2$ and $2N/3$. 
For each pencil, the rank is varied from $r=2$ to $2M_{\max}$, where $M_{\max}$ is the largest number of terms allowed in the final representation.
It is chosen between $6$ and $18$ for each state point. All candidate frequencies from all pencils are pooled. Frequencies recovered consistently appear as compact groups in this
pool. Less stable candidates are more widely scattered.

\paragraph{Clustering.}
We group candidates by a density-seeded procedure. A candidate at
$\omega^*$ is assigned a ball of radius
$\varepsilon\max(1,|\omega^*|)$. The ball containing the largest
number of candidates defines the first cluster. Its members are
removed and the procedure is repeated. Each cluster is thus
contained in one seed ball and cannot grow by chaining together
neighbouring groups. Its diameter is bounded by twice that ball's
radius. The cluster centre is the mean of its members, and its
population $n_c$ measures recurrence within the pencil survey.
The clustering is repeated for $\varepsilon=0.0025,\,0.005,\dots,0.05$. At each value, the $2M_{\max}$ most populous clusters are retained.

\paragraph{Ranking and model selection.}
A populous cluster need not contribute appreciably to the signal.
We therefore fit the retained frequencies jointly, keeping them fixed at the cluster centres and determining their amplitudes by unweighted linear least squares subject to the constraints of Eq.~\eqref{eq:constraints}:
\begin{equation}
\sum_k a_k=1,
\qquad
\sum_k a_k\omega_k=0,
\qquad
\sum_k a_k\omega_k^3=0.
\label{eq:app-amplitude-constraints}
\end{equation}
We rank the clusters using
\begin{equation}
W_c=n_c|a_c|
\left[\frac{1}{t_f^*}\int_0^{t_f^*}
|e^{-i\omega_c^*t^*}|^2dt^*\right]^{1/2}
=n_c|a_c|
\sqrt{\frac{1-e^{-2\gamma_ct_f^*}}{2\gamma_ct_f^*}},
\label{eq:app-cluster-weight}
\end{equation}
where $t_f$ is the fitted record length and
$\gamma_c=-\operatorname{Im}\omega_c^*>0$.
The square root measures the root-mean-square envelope of the
component over the record. Thus $W_c$ combines cluster population
with fitted amplitude and duration. It is a ranking score, not a
spectral probability or the contribution to the viscosity.

We compare nested models containing the $n$ highest-ranked clusters, with $4\le n\le M_{\max}$, refitting the amplitudes for each model. 
A set of frequencies that is not closed under $\omega\mapsto-\bar\omega$ yields a complex fit. Models whose fitted function is not real to within $10^{-8}$ are discarded, and the retained amplitudes obey $a_{k'}=\bar a_k$.
The lower limit of four terms leaves at least one adjustable real amplitude after imposing three independent real constraints. It is a model-selection choice, rather than a general minimum required for a solution. The models are ranked by the BIC-type score~\cite{c4048c8f-6ca9-3965-96a3-653ab8996955}
\begin{equation}
\operatorname{BIC}(n)
=2n\ln N_t+N_t\ln\!\left(\frac{\operatorname{RSS}_n}{N_t}\right),
\label{eq:app-bic}
\end{equation}
where $\operatorname{RSS}_n$ is the unweighted residual sum of squares of the $n$-term fit, the same quantity minimised in determining its amplitudes.
All models in this comparison are fitted to the same record. The
penalty counts $2n$ real parameters, two for each term: its
frequency and its amplitude. The score treats the residuals at
different lags as independent and equally uncertain. In our data
the errors at neighbouring lags are strongly correlated and their
size varies with the lag, so we use Eq.~\eqref{eq:app-bic} only to
rank models, not as a likelihood ratio. The model size it selects
could change if these correlations were included in the fit.
Coarser sampling would reduce the correlations, but we keep the
fine sampling interval, because the most strongly damped resolved
components decay within ten to twenty samples.

The pair $(\varepsilon,n)$ with the smallest score defines the
spectrum of the data set. Its frequencies are used as they are,
without further merging. The bootstrap analysis below determines how
consistently its components are recovered.

\subsection*{Bootstrap over trajectories and the recurrence criterion}
\label{app:bootstrap}
We draw $N_B=200$ bootstrap ensembles, each containing $24$
trajectories sampled with replacement from the original $24$
\cite{e89fac9c-03d7-3e22-aa30-08f5596f8fce}. Resampling is done over whole trajectories. A resample consists of 24
complete correlators drawn with replacement from the original 24.
Each ensemble is processed by the complete procedure, including the choice of record length,
pencil survey, clustering and model selection. The number and
positions of the poles are determined separately for each resample.
The resulting spectra are shown as grey points in the right panel
of Fig.~\ref{fig:app-example}.

To compare the spectra, we pool the poles of all resamples and cluster them with the seed-ball construction described above, with radius $\max(0.1|\omega^*|,1)$. Clusters represented in at least half of the distinct resamples form the initial reference list, on which conjugate symmetry is imposed. Around each reference frequency $\omega^*_k$, we draw a matching window with radius
\begin{equation}
b_k=\min\left\{
\max(0.25|\omega_k^*|,2),\,
0.45\min_{k' \ne k}|\omega_k^*-\omega_{k'}^*|
\right\}.
\label{eq:app-matching-window}
\end{equation}
The nearest-neighbour restriction keeps the windows disjoint. Each resample contributes at most one pole to each window, chosen as the one nearest its centre. References are then replaced by the means of their matched poles,
references that matched no pole are dropped, conjugate symmetry is
restored, and the matching is repeated. Three such passes were used
throughout. The positions are thus recomputed from the bootstrap spectra, although the assignments can still depend on the reference list and matching windows.

Poles outside all windows are pooled and clustered using the same seed-ball construction, with the same radius $\max(0.25|\omega^*|,2)$ as the matching windows. A cluster represented in at least half of the distinct resamples is added to the reference list and the matching is repeated. These additions, referred to as orphan modes, were needed at only a small number of state points. The reported spectra include them. Non-overlapping windows prevent double counting, but do not prevent a
candidate from falling between windows. The orphan check addresses
that possibility.

For each reference, let $n_k$ be the number of matched resamples.
We report the recurrence fraction $f_k=n_k/N_B$, the mean
frequency over those resamples, and the standard deviations of
its real and imaginary parts. A frequency is called a recurrent
mode if
\begin{equation}
f_k\geq \frac12.
\label{eq:app-recurrence}
\end{equation}
The error bars describe the bootstrap scatter conditional on
selection and matching. They include changes among the selected
models, but not the absence of the mode from the other resamples.
For this reason, the error bars and $f_k$ must be read together.
The standard deviations are not divided by $\sqrt{N_B}$:
increasing $N_B$ estimates the bootstrap distribution more
accurately but does not supply additional MD trajectories.

Recurrence is a measure of stability, not a significance level
or the probability that an exact microscopic pole exists.
Conditional on the original data, independently generated bootstrap
resamples are independent draws. For fixed matching windows, the
Monte Carlo standard error of a recurrence fraction is approximately
\begin{equation}
\delta f_k\simeq\sqrt{\frac{f_k(1-f_k)}{N_B}},
\end{equation}
whose maximum is $0.035$ for $N_B=200$. Since our reference
windows are also estimated from these resamples, this expression
indicates the sampling precision rather than providing a confidence
interval for the full adaptive procedure. A mode close to the
threshold may change classification upon repeating the bootstrap.
In the shear channel, this matters for the two additional purely
decaying branches, whose recurrence is between one half and about
$0.8$ where they are reported, and for the second purely decaying
mode at the lowest densities.

\begin{figure}[t]
\centering
\includegraphics[width=0.31\textwidth]{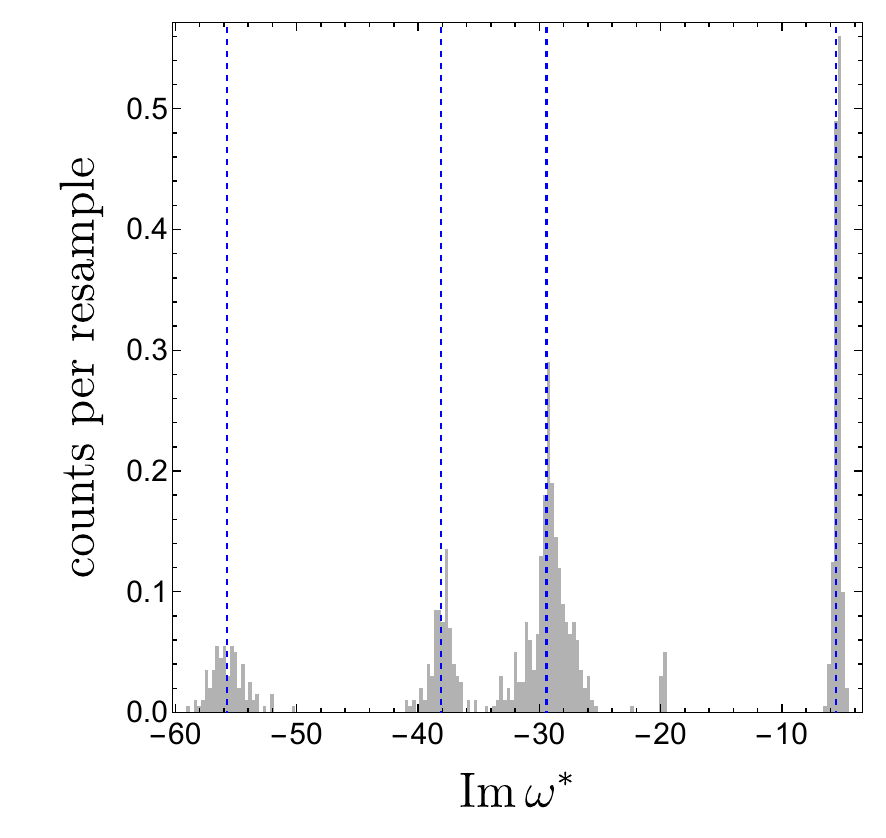}
\hspace{0.01\textwidth}
\includegraphics[width=0.31\textwidth]{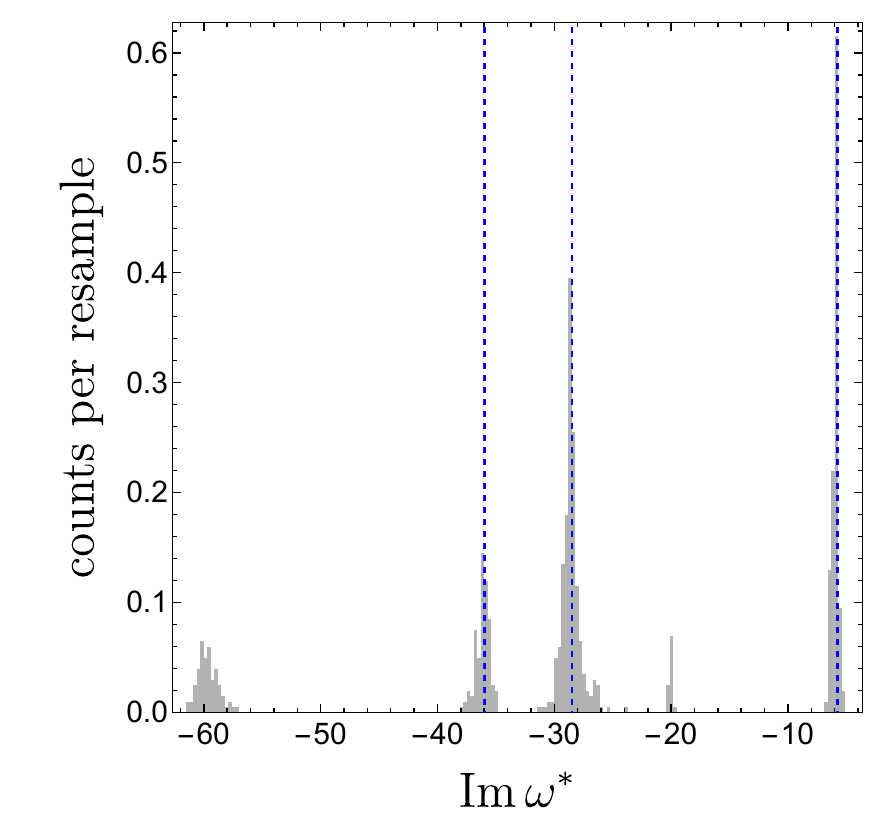}
\hspace{0.01\textwidth}
\includegraphics[width=0.31\textwidth]{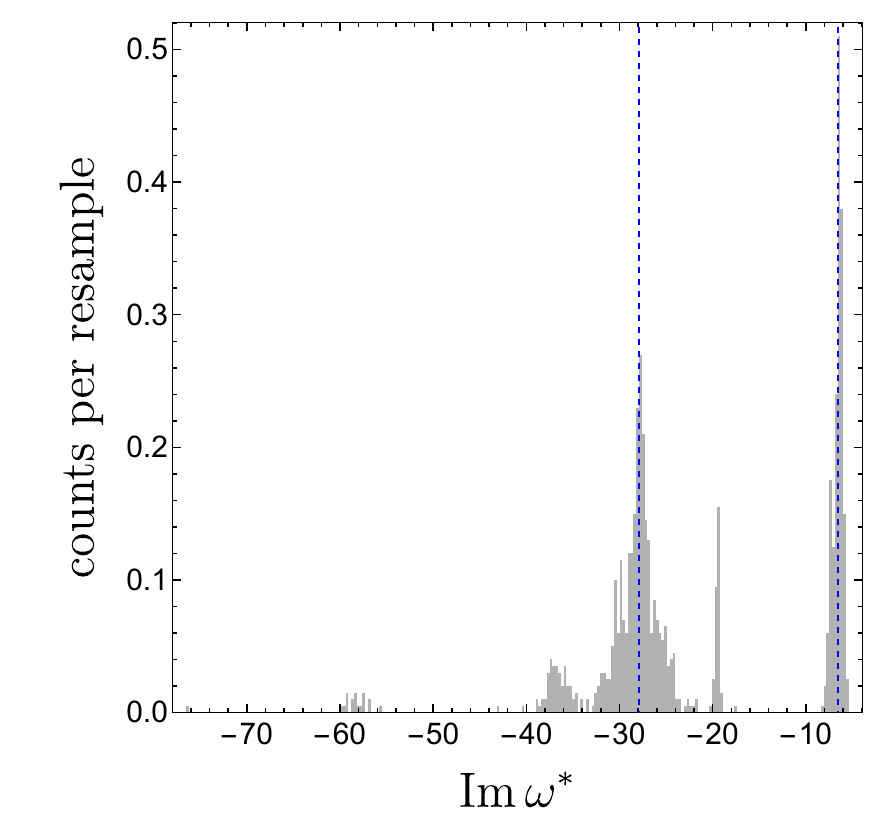}
\caption{
Distributions of purely decaying candidate poles across bootstrap
resamples at $T^*\simeq2.3$, for $n^*=0.50$ (left),
$0.52$ (middle), and $0.55$ (right). Each bin, of width $0.3$
in $\operatorname{Im}\omega^*$, shows the fraction of resamples
containing a pole in that bin. Dashed lines mark recurrent modes.
The more strongly damped additional branch moves from approximately
$-56i$ towards $-60i$ and falls below the recurrence threshold.
The less damped branch approaches the persistent mode near $-29i$,
by $n^*=0.55$ the two are no longer resolved separately.
}
\label{fig:app-axis}
\end{figure}

\begin{figure}[t]
\centering
\includegraphics[width=0.31\textwidth]{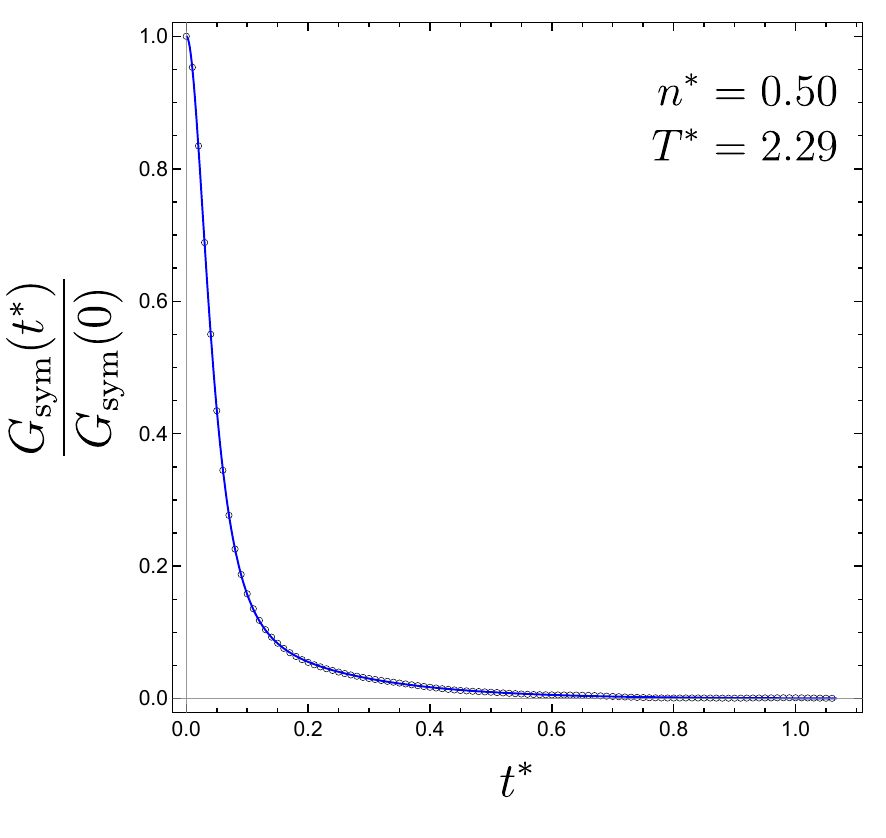}
\hspace{0.01\textwidth}
\includegraphics[width=0.31\textwidth]{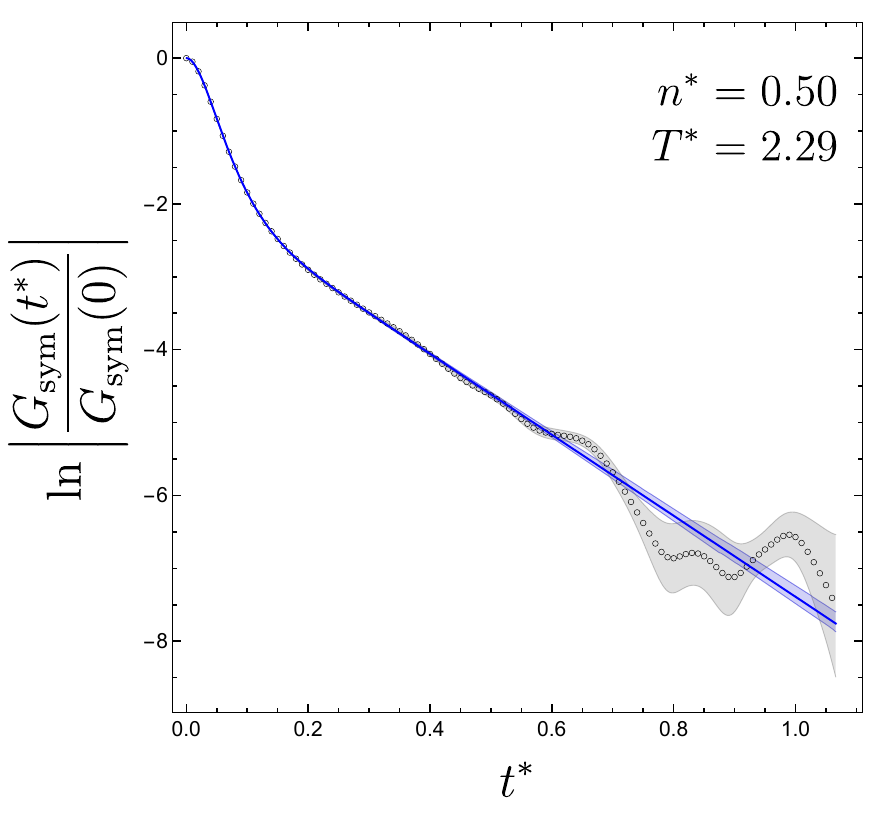}
\hspace{0.01\textwidth}
\includegraphics[width=0.31\textwidth]{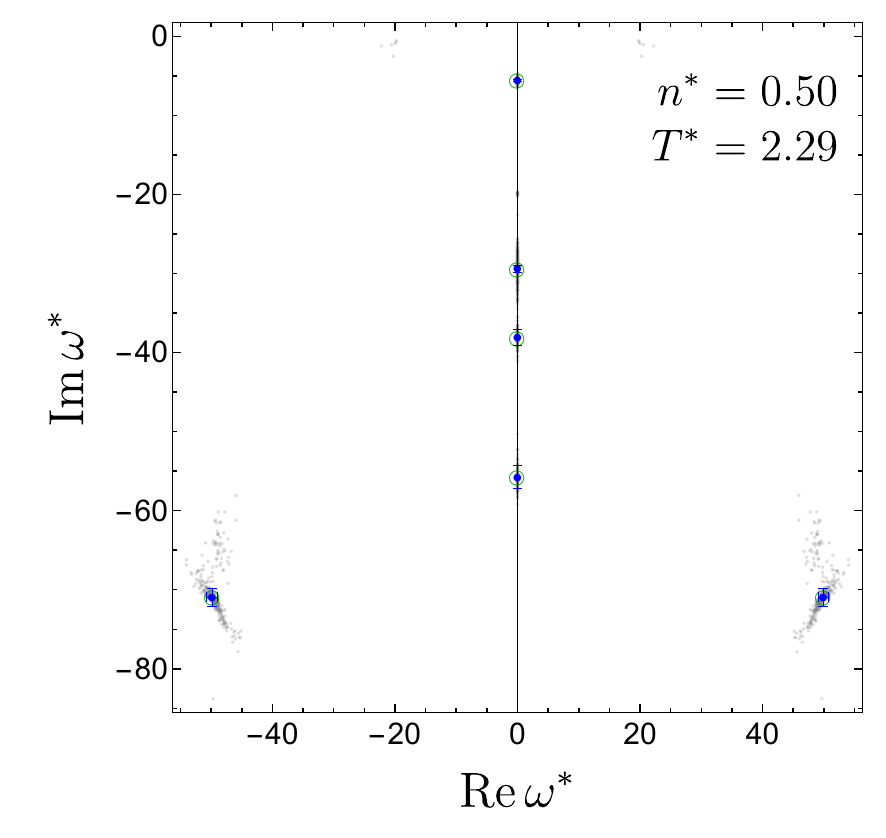}
\caption{
Mode extraction at $n^*=0.50$ and $T^*=2.29$.
Left: the normalised shear-stress autocorrelation (circles, every
fifth sample shown) and the recurrent-mode fit (blue).
Middle: the same comparison on a logarithmic scale. The grey
band shows the standard error across the $24$ trajectories.
The blue band is the pointwise central $68\%$ interval of the
$200$ resampled fits. 
Right: the resampled spectra (grey), the reference frequencies after re-estimation, including orphan modes and references below the recurrence threshold (green), and the recurrent modes (blue). Error bars are the standard
deviations of the matched frequencies, conditional on recovery.
The imaginary-axis distributions at this state point appear in
the left panel of Fig.~\ref{fig:app-axis}.
}
\label{fig:app-example}
\end{figure}

Recurrence and frequency resolution are separate questions. A
recurrent mode is well resolved only when the spread of its
frequencies is small compared with its separation from neighbouring
modes. Broad or overlapping distributions can mark reproducible
relaxation structure without resolving distinct pole locations.
This distinction is illustrated in Fig.~\ref{fig:app-axis}.
At $n^*=0.50$, four purely decaying modes recur. The slowest
is confined to approximately one histogram bin in every resample,
whereas the distributions near
$\operatorname{Im}\omega^*=-29,-38,-56$ are several units wide.
At $n^*=0.52$, the more strongly damped additional branch
is found near $-60$ in fewer than half of the resamples. The other
branch remains recurrent near $-36$, close to the distribution
of the persistent mode. At $n^*=0.55$, these latter
distributions are no longer resolved separately, and a single
recurrent mode is reported near $-28$.

The first branch becomes difficult to resolve as its damping
increases. The second becomes difficult to separate from a nearby
frequency. Neither
observation establishes that a microscopic pole disappears.
A smaller peak near $-20$, found in about one resample in ten,
remains below the reporting threshold. By contrast, the
higher-frequency oscillatory pair is well separated from all other
modes even though its absolute scatter is several frequency units.

The data do not determine whether a broad distribution represents
several unresolved discrete poles or continuous spectral weight.
Finite exponential representations of thermal response functions can have
the same limitation even when the input function is known to very
high numerical precision \cite{Dodelson:2024atp}. Establishing a
branch cut requires information beyond the stability of a finite
set of fitted frequencies.

The curve drawn through the MD data uses the mean recurrent
frequencies, with amplitudes refitted to the full data set. Its
accompanying band is the pointwise central $68\%$ interval of
the $200$ resampled mode sums, each with its own selected poles
and amplitudes. The band therefore includes variation in model
size as well as in frequencies and amplitudes. It is a pointwise
bootstrap band, not a simultaneous confidence band or an independent
test of the model. Its agreement with the data is assessed together
with the residuals and the stability checks below.

\subsection*{Choices, robustness and consistency checks}
\label{app:robustness}
The model-size limit, clustering grid, record length and matching
rules are analysis choices. Their variation tests sensitivity not
captured by the bootstrap scatter at fixed settings.

The model-size limit $M_{\max}$ was set at each state point by inspection of the pooled bootstrap spectra, and lies between $6$ and $18$. No single value serves everywhere, for two different reasons. At low density the record is long and the second purely decaying mode is weak (its amplitude is a few per cent at $n^*=0.20$). It is recovered in half of the resamples only when the model space is large enough to accommodate it alongside the terms that describe the late-time part of the record. Just above the collision, by contrast, the two purely decaying modes are close and carry large amplitudes of opposite sign, the near-degenerate configuration discussed in connection with Eq.~\eqref{eq:app-det}, and their positions are correspondingly sensitive to the sampled data. 

Table~\ref{tab:app-mmax} shows the effect at three representative densities. The positions of all modes change by less than one unit of  $\omega^*$ between $M_{\max}=8$ and $14$, but the recurrence fractions do not stay fixed. Below the collision, the lower-frequency pair recurs for every $M_{\max}$, although less often for the larger values. The higher-frequency pair at $n^*=0.40$ shows the opposite trend. Above the collision, the less damped additional mode recurs for $M_{\max}=8$ and, at $n^*=0.50$, also for $M_{\max}=10$. The more damped one reaches the threshold only for $M_{\max}=8$. 
At both densities and for all three values of $M_{\max}$, the joint fraction (rows labelled ``both'') is close to the recurrence fraction of the more damped mode alone: when that mode is recovered, the less damped one is almost always recovered with it. The two additional modes are therefore selected jointly rather than as alternatives.

Two effects contribute to the dependence on $M_{\max}$. 
First, above the collision the two additional modes lie on the
imaginary axis close to the persistent mode near
$\operatorname{Im}\omega^*\simeq-30$. The three damping rates are
then within a factor of two of each other, and decaying
exponentials with nearby rates are generally difficult to separate. Below the collision the pair lies off the
axis, further from that mode.
Second, for larger $M_{\max}$ the resampled spectra
contain additional candidates close to the real axis, which decay
more slowly than the slowest recurrent mode. None of them passes the
recurrence criterion. A mode that decays this slowly would be
visible at late times unless its amplitude is below the statistical
error there. These candidates are therefore consistent with noise,
although we cannot exclude a weak physical contribution, such as the
hydrodynamic tail discussed in Section~\ref{long-time-tails}. In
either case, a larger $M_{\max}$ allows more descriptions of the
same data that are almost equally good, and each of them, including
the one with the two additional purely decaying modes, is selected
less often.

The other modes do not depend on $M_{\max}$. At the three state
points of Table~\ref{tab:app-mmax}, the positions of the slowest
purely decaying mode, the purely decaying mode near
$\operatorname{Im}\omega^*\simeq-30$ and the higher-frequency pair
agree for the three values of $M_{\max}$ within their bootstrap
scatter. These modes recur in more than $90\%$ of the resamples in
every case. The only exception is the higher-frequency pair at
$n^*=0.40$ for $M_{\max}=8$ (Table~\ref{tab:app-mmax}). Comparison
with neighbouring densities helps to interpret the modes that are
sensitive to $M_{\max}$, but we always apply the
criterion~\eqref{eq:app-recurrence} separately at each state point.
We found a similar dependence on $M_{\max}$ on the other isotherms
we examined.

\begin{table}[t]
\centering
\begin{tabular}{clccc}
\toprule
$n^*$ & mode, $\omega^*$ & $M_{\max}=8$ & $10$ & $14$ \\
\midrule
$0.40$ & $\pm9.6-44.3i$  & $0.985$ & $0.845$ & $0.76$  \\
$0.40$ & $\pm45.1-72.4i$ & $0.685$ & $0.925$ & $0.98$  \\ \midrule
$0.45$ & $-41.0i$        & $0.57$  & $0.475$ & $0.28$  \\
$0.45$ & $-51.4i$        & $0.51$  & $0.37$  & $0.145$ \\
$0.45$ & both            & $0.49$  & $0.315$ & $0.11$  \\ \midrule
$0.50$ & $-38.1i$        & $0.69$  & $0.675$ & $0.46$  \\
$0.50$ & $-55.8i$        & $0.555$ & $0.44$  & $0.215$ \\
$0.50$ & both            & $0.50$  & $0.425$ & $0.19$  \\
\bottomrule
\end{tabular}
\caption{Recurrence fractions of selected modes at $T^*\simeq2.3$ for
three values of the model-size limit $M_{\max}$, from $200$ resamples
each. The positions are those found for $M_{\max}=8$. They change by
less than one unit of $\omega^*$ for the other two values.
The rows labelled ``both'' give the fraction of resamples in which the
two modes at that density are recovered together.}
\label{tab:app-mmax}
\end{table}

The threshold $f_k\geq 1/2$ defines the reporting convention.
Modes recovered in nearly every resample are insensitive to modest
changes of this threshold. Modes near one half are not. The
matching windows also require attention when distributions overlap,
because both the conditional scatter and recurrence fraction can
then depend on the assignments.

Shortening the fitted record mainly reduces the precision of the
slowest mode in the tests described here. Using several record
lengths also tests the influence of the late-time samples on the
fast components. It does not remove the ill-conditioning of
exponential fitting or guarantee that all fast components are
resolved.

The constraints of Eq.~\eqref{eq:constraints} are not used in the
pencil survey or in the clustering, which determine the candidate
frequencies. They enter the amplitude fits that rank the clusters and
select the model size. They therefore affect which modes are selected.
They do not move the frequencies. We repeated the full extraction
with only $F(0)=1$ imposed, at state points before and after the pole
collision. All recurrent frequencies agreed with the constrained
values within their bootstrap standard deviations. Without the
constraints the most strongly damped modes were recovered less often,
and some fell below the recurrence threshold. The constraints are
additional short-time information and do not follow from evenness
alone. Section~\ref{sec:extraction} discusses the smoothness
approximation and the force discontinuity of the LJTS potential.

Three further checks are useful. The integral of the fitted mode sum
is known analytically:
\begin{equation}
\int_0^\infty dt\,F(t)
=\sum_k\frac{a_k}{i\omega_k}
=-i\sum_k\frac{a_k}{\omega_k}.
\label{eq:app-mode-integral}
\end{equation}
For a purely decaying contribution $\omega_k=-i\Gamma_k$,
this gives $a_k/\Gamma_k$. 
Using the recurrent modes, the integral agrees with the numerical Green-Kubo integral to within $4.5\%$ at every state point, and to within $2\%$ at most of them. Where they differ, the fitted value is usually the smaller.
This tests the integrated weight of the representation, not the uniqueness of its poles or its asymptotic continuation. A second check is positivity: the power spectrum of the even extension of the fitted function,
\begin{equation}
	\tilde F(\omega)=\int_{-\infty}^{\infty}dt\,e^{i\omega t}F(|t|)
	=2\operatorname{Re}\sum_k\frac{ia_k}{\omega-\omega_k},
	\label{eq:app-positivity}
\end{equation}
must be non-negative for real $\omega$ if $F$ is to be the autocorrelation of a stationary process. The constraints of Eq.~\eqref{eq:constraints} do not enforce this. We find $\tilde F(\omega)\geq0$ on the real axis for the recurrent-mode fit and for every one of the $200$ resampled fits at every state point.
In addition, the regular evolution of
the spectra with density and temperature is not imposed in the
extraction: each state point is analysed independently. It supplies
a consistency check across data sets rather than a proof of the
microscopic interpretation of every fitted mode.

\subsection*{Illustration}
\label{app:illustration}
Figure~\ref{fig:app-example} shows the analysis at
$n^*=0.50$ and $T^*\simeq2.3$, just above the inferred
collision interval. The left and middle panels compare the data
with the recurrent-mode fit on linear and logarithmic scales.
The right panel shows the individual bootstrap spectra, the
reference frequencies and the recurrent modes. Four purely
decaying modes and one oscillatory pair satisfy the recurrence
criterion. The three more strongly damped imaginary-axis modes
have broader distributions than the slowest one. Their evolution
at neighbouring densities is shown in Fig.~\ref{fig:app-axis}.
The oscillatory pair has a larger absolute scatter, but is much
better separated from its neighbours.

\bibliographystyle{JHEP}
\bibliography{referencesx}

@article{Horowitz:1999jd,
    author = "Horowitz, Gary T. and Hubeny, Veronika E.",
    title = "{Quasinormal modes of AdS black holes and the approach to thermal equilibrium}",
    eprint = "hep-th/9909056",
    archivePrefix = "arXiv",
    reportNumber = "NSF-ITP-99-70",
    doi = "10.1103/PhysRevD.62.024027",
    journal = "Phys. Rev. D",
    volume = "62",
    pages = "024027",
    year = "2000"
}

@article{Birmingham:2001pj,
    author = "Birmingham, Danny and Sachs, Ivo and Solodukhin, Sergey N.",
    title = "{Conformal field theory interpretation of black hole quasinormal modes}",
    eprint = "hep-th/0112055",
    archivePrefix = "arXiv",
    doi = "10.1103/PhysRevLett.88.151301",
    journal = "Phys. Rev. Lett.",
    volume = "88",
    pages = "151301",
    year = "2002"
}

@article{Jain:2020HydroEFT,
    author        = {Jain, Akash},
    title         = {Effective field theory for non-relativistic
                     hydrodynamics},
    journal       = {JHEP},
    volume        = {10},
    pages         = {208},
    year          = {2020},
    doi           = {10.1007/JHEP10(2020)208},
    eprint        = {2008.03994},
    archivePrefix = {arXiv},
    primaryClass  = {hep-th}
}

@article{Kovtun:2003wp,
    author = "Kovtun, Pavel and Son, Dam T. and Starinets, Andrei O.",
    title = "{Holography and hydrodynamics: Diffusion on stretched horizons}",
    eprint = "hep-th/0309213",
    archivePrefix = "arXiv",
    reportNumber = "UW-PT-03-21, INT-PUB-03-17",
    doi = "10.1088/1126-6708/2003/10/064",
    journal = "JHEP",
    volume = "10",
    pages = "064",
    year = "2003"
}

@incollection{Dorfman1973,
  author    = {Dorfman, J. R.},
  title     = {Velocity Correlation Functions for Moderately Dense Gases},
  booktitle = {The Boltzmann Equation: Theory and Applications},
  series    = {Acta Physica Austriaca, Supplementum},
  volume    = {10},
  editor    = {Cohen, E. G. D. and Thirring, W.},
  publisher = {Springer},
  address   = {Vienna},
  year      = {1973},
  pages     = {209--222},
  doi       = {10.1007/978-3-7091-8336-6_11},
  isbn      = {978-3-7091-8336-6}
}

@article{Berti:2009kk,
    author = "Berti, Emanuele and Cardoso, Vitor and Starinets, Andrei O.",
    title = "{Quasinormal modes of black holes and black branes}",
    eprint = "0905.2975",
    archivePrefix = "arXiv",
    primaryClass = "gr-qc",
    doi = "10.1088/0264-9381/26/16/163001",
    journal = "Class. Quant. Grav.",
    volume = "26",
    pages = "163001",
    year = "2009"
}

@article{Buchel:2026ajv,
    author = "Buchel, Alex and Kovtun, Pavel",
    title = "{Causality violation in the holographic approach to N=4 SYM theory at finite 't Hooft coupling}",
    eprint = "2610.28319",
    archivePrefix = "arXiv",
    primaryClass = "hep-th",
    month = "10",
    year = "2026"
}

@article{Buchel:2026rep,
    author = "Buchel, Alex and Hoult, Raphael E. and Kovtun, Pavel",
    title = "{Instability of 5D Gauss-Bonnet black branes}",
    eprint = "2606.19049",
    archivePrefix = "arXiv",
    primaryClass = "hep-th",
    doi = "10.1007/JHEP10(2026)052",
    journal = "JHEP",
    volume = "10",
    pages = "052",
    year = "2026"
}

@book{BoonYip1991,
    author = "Boon, Jean-Pierre and Yip, Sidney",
    title = "{Molecular Hydrodynamics}",
    publisher = "Dover Publications",
    address = "New York",
    year = "1991",
    isbn = "9780486669496"
}

@article{Komargodski:2026oob,
    author = "Komargodski, Zohar",
    title = "{Fate of Bouncing Singularities at Finite $G_N$}",
    eprint = "2609.31309",
    archivePrefix = "arXiv",
    primaryClass = "hep-th",
    month = "9",
    year = "2026"
}

@article{Asplund:2012tg,
    author = "Asplund, Curtis T. and Berenstein, David and Dzienkowski, Eric",
    title = "{Large N classical dynamics of holographic matrix models}",
    eprint = "1211.3425",
    archivePrefix = "arXiv",
    primaryClass = "hep-th",
    doi = "10.1103/PhysRevD.87.084044",
    journal = "Phys. Rev. D",
    volume = "87",
    number = "8",
    pages = "084044",
    year = "2013"
}

@article{Dodelson:2023vrw,
    author = "Dodelson, Matthew and Iossa, Cristoforo and Karlsson, Robin and Zhiboedov, Alexander",
    title = "{A thermal product formula}",
    eprint = "2304.12339",
    archivePrefix = "arXiv",
    primaryClass = "hep-th",
    reportNumber = "CERN-TH-2023-062",
    doi = "10.1007/JHEP01(2024)036",
    journal = "JHEP",
    volume = "01",
    pages = "036",
    year = "2024"
}

@article{Dodelson:2026hjm,
    author = "Dodelson, Matthew and Lin, Henry W. and Xie, Haitian and Yeh, Jessica",
    title = "{Matrix scattering and the black hole interior}",
    eprint = "2610.31700",
    archivePrefix = "arXiv",
    primaryClass = "hep-th",
    month = "10",
    year = "2026"
}

@article{Guarini2023Transverse,
  author  = {Guarini, Eleonora and Neumann, Martin
             and De Francesco, Alessio and Formisano, Ferdinando
             and Cunsolo, Alessandro and Montfrooij, Wouter
             and Colognesi, Daniele and Bafile, Ubaldo},
  title   = {Onset of collective excitations in the transverse
             dynamics of simple fluids},
  journal = {Phys. Rev. E},
  volume  = {107},
  pages   = {014139},
  year    = {2023},
  doi     = {10.1103/PhysRevE.107.014139},
  eprint  = {2206.10922},
  archivePrefix = {arXiv},
  primaryClass  = {cond-mat.stat-mech}
}

@article{BrykMryglod1999,
  author  = {Bryk, T. and Mryglod, I.},
  title   = {Spectra of transverse excitations in liquid
             glass-forming metallic alloy
             {Mg$_{70}$Zn$_{30}$}: temperature dependence},
  journal = {Condens. Matter Phys.},
  volume  = {2},
  number  = {2},
  pages   = {285--292},
  year    = {1999},
  doi     = {10.5488/CMP.2.2.285}
}

@book{AllenTildesley2017,
  author    = {Allen, Michael P. and Tildesley, Dominic J.},
  title     = {Computer Simulation of Liquids},
  edition   = {2},
  publisher = {Oxford University Press},
  address   = {Oxford},
  year      = {2017},
  doi       = {10.1093/oso/9780198803195.001.0001}
}

@book{HansenMcDonald2013,
  author    = {Hansen, Jean-Pierre and McDonald, Ian R.},
  title     = {Theory of Simple Liquids:
               With Applications to Soft Matter},
  edition   = {4},
  publisher = {Academic Press},
  year      = {2013},
  doi       = {10.1016/C2010-0-66723-X}
}

@article{Rahman1964,
  author  = {Rahman, A.},
  title   = {Correlations in the Motion of Atoms in Liquid Argon},
  journal = {Phys. Rev.},
  volume  = {136},
  pages   = {A405--A411},
  year    = {1964},
  doi     = {10.1103/PhysRev.136.A405}
}

@article{FernandezVrabecHasse2004,
  author  = {Fern{\'a}ndez, G. A. and Vrabec, J. and Hasse, H.},
  title   = {A molecular simulation study of shear and bulk
             viscosity and thermal conductivity of simple
             real fluids},
  journal = {Fluid Phase Equilibria},
  volume  = {221},
  pages   = {157--163},
  year    = {2004},
  doi     = {10.1016/j.fluid.2004.05.011}
}

@article{Caron-Huot:2006pee,
    author = "Caron-Huot, Simon and Kovtun, Pavel and Moore, Guy D. and Starinets, Andrei and Yaffe, Laurence G.",
    title = "{Photon and dilepton production in supersymmetric Yang-Mills plasma}",
    eprint = "hep-th/0607237",
    archivePrefix = "arXiv",
    doi = "10.1088/1126-6708/2006/12/015",
    journal = "JHEP",
    volume = "12",
    pages = "015",
    year = "2006"
}

@book{CercignaniIllnerPulvirenti1994,
  author    = {Cercignani, Carlo and Illner, Reinhard
               and Pulvirenti, Mario},
  title     = {The Mathematical Theory of Dilute Gases},
  series    = {Applied Mathematical Sciences},
  volume    = {106},
  publisher = {Springer-Verlag},
  address   = {New York},
  year      = {1994},
  doi       = {10.1007/978-1-4419-8524-8}
}

@article{West:2005Boyle,
  author  = {West, John B.},
  title   = {Robert {Boyle}'s Landmark Book of 1660 with the First
             Experiments on Rarified Air},
  journal = {Journal of Applied Physiology},
  volume  = {98},
  number  = {1},
  pages   = {31--39},
  year    = {2005},
  doi     = {10.1152/japplphysiol.00759.2004}
}

@book{Boyle:1660air,
  author    = {Boyle, Robert},
  title     = {New Experiments Physico-Mechanicall, Touching the
               Spring of the Air, and Its Effects},
  address   = {Oxford},
  publisher = {H. Hall for Thomas Robinson},
  year      = {1660},
  note      = {Experiment 26, pp. 202--204, especially p. 204}
}

@book{CampbellGarnett:1882Maxwell,
  author    = {Campbell, Lewis and Garnett, William},
  title     = {The Life of {James Clerk Maxwell}: With a Selection
               from His Correspondence and Occasional Writings
               and a Sketch of His Contributions to Science},
  publisher = {Macmillan and Co.},
  address   = {London},
  year      = {1882},
  url       = {https://www.gutenberg.org/ebooks/79044}
}

@article{Maxwell:1860gases,
  author  = {Maxwell, James Clerk},
  title   = {Illustrations of the Dynamical Theory of Gases.
             Part {I}. On the Motions and Collisions of
             Perfectly Elastic Spheres},
  journal = {The London, Edinburgh, and Dublin Philosophical Magazine
             and Journal of Science},
  volume  = {19},
  number  = {124},
  pages   = {19--32},
  year    = {1860},
  doi     = {10.1080/14786446008642818}
}

@article{Maxwell:1866viscosity,
  author  = {Maxwell, James Clerk},
  title   = {The Bakerian Lecture: On the Viscosity or Internal
             Friction of Air and Other Gases},
  journal = {Philosophical Transactions of the Royal Society of London},
  volume  = {156},
  pages   = {249--268},
  year    = {1866},
  doi     = {10.1098/rstl.1866.0013}
}

@article{Bell:2021crossover,
  author  = {Bell, Ian H. and Delage-Santacreu, St{\'e}phanie
             and Hoang, Hai and Galliero, Guillaume},
  title   = {{Dynamic Crossover in Fluids: From Hard Spheres to Molecules}},
  journal = {J. Phys. Chem. Lett.},
  volume  = {12},
  number  = {27},
  pages   = {6411--6417},
  year    = {2021},
  doi     = {10.1021/acs.jpclett.1c01594},
  url     = {https://doi.org/10.1021/acs.jpclett.1c01594}
}

@article{Bogolyubov1946Kinetic,
  author  = {Bogolyubov, N. N.},
  title   = {Kinetic Equations},
  journal = {Journal of Physics (USSR)},
  volume  = {10},
  number  = {3},
  pages   = {265--274},
  year    = {1946},
  note    = {Russian version: Zh. Eksp. Teor. Fiz. 16 (1946), 691--702}
}

@article{LacknerPosch1987,
  author  = {Lackner, Thomas and Posch, Maximilian},
  title   = {Dynamical self-structure factor {$S_s(q,\omega)$}
             for inverse-power-law interactions in the
             {Rayleigh} and {Lorentz} limits},
  journal = {Phys. Rev. A},
  volume  = {36},
  number  = {11},
  pages   = {5401--5414},
  year    = {1987},
  doi     = {10.1103/PhysRevA.36.5401}
}

@article{GressmanStrain2011,
  author        = {Gressman, Philip T. and Strain, Robert M.},
  title         = {Global classical solutions of the {Boltzmann}
                   equation without angular cut-off},
  journal       = {J. Amer. Math. Soc.},
  volume        = {24},
  number        = {3},
  pages         = {771--847},
  year          = {2011},
  doi           = {10.1090/S0894-0347-2011-00697-8},
  eprint        = {1011.5441},
  archivePrefix = {arXiv},
  primaryClass  = {math.AP}
}

@article{Klaus1976,
  author  = {Klaus, M.},
  title   = {Note on the spectrum of {Boltzmann}'s collision operator},
  journal = {Helv. Phys. Acta},
  volume  = {49},
  number  = {2},
  pages   = {275--279},
  year    = {1976},
  doi     = {10.5169/seals-114768}
}

@article{Pao1974Boltzmann1,
  author    = {Pao, Young-ping},
  title     = {Boltzmann collision operator with inverse-power intermolecular potentials. I},
  journal   = {Communications on Pure and Applied Mathematics},
  volume    = {27},
  number    = {4},
  pages     = {407--428},
  year      = {1974},
  doi       = {10.1002/cpa.3160270402}
}

@article{Pao1974Boltzmann2,
  author        = {Pao, Young-ping},
  title         = {Boltzmann collision operator with inverse-power intermolecular potentials. II},
  journal       = {Communications on Pure and Applied Mathematics},
  volume        = {27},
  number        = {4},
  pages         = {559--581},
  year          = {1974},
  doi           = {10.1002/cpa.3160270406}
}

@article{MouhotStrain2007Spectral,
  author        = {Mouhot, Cl{\'e}ment and Strain, Robert M.},
  title         = {Spectral gap and coercivity estimates for linearized Boltzmann collision operators without angular cutoff},
  journal       = {Journal de Math{\'e}matiques Pures et Appliqu{\'e}es},
  volume        = {87},
  number        = {5},
  pages         = {515--535},
  year          = {2007},
  doi           = {10.1016/j.matpur.2007.03.003}
}

@InProceedings{Grad1964Theory,
author="Grad, H.",
editor="G{\"o}rtler, Henry",
title="Theory of the Boltzmann equation",
booktitle="Applied Mechanics",
year="1966",
publisher="Springer Berlin Heidelberg",
address="Berlin, Heidelberg",
pages="741--748",
isbn="978-3-662-29364-5"
}

@article{Skvortsov1967Spectrum,
  author        = {Skvortsov, G. E.},
  title         = {Spectrum and Evolution of {B}oltzmann Systems},
  journal       = {Soviet Physics JETP},
  volume        = {25},
  number        = {5},
  pages         = {853--861},
  year          = {1967},
  note          = {Translated from Zh. Eksp. Teor. Fiz. 52, 1283-1295 (May 1967)}
}

@article{Skvortsov1965Propagation,
  author        = {Skvortsov, G. E.},
  title         = {Propagation Solutions of the {B}oltzmann Equation},
  journal       = {Soviet Physics JETP},
  volume        = {22},
  number        = {4},
  pages         = {864--872},
  year          = {1966},
  note          = {Translated from Zh. Eksp. Teor. Fiz. 49, 1248-1260 (October 1965)}
}

@book{cercignani1975theory,
  title     = {Theory and Application of the Boltzmann Equation},
  author    = {Cercignani, Carlo},
  year      = {1975},
  publisher = {Scottish Academic Press / Elsevier},
  address   = {Edinburgh and London / New York},
  isbn      = {9780444194503}
}

@book{Cercignani1990Mathematical,
  author        = {Carlo Cercignani},
  title         = {Mathematical Methods in Kinetic Theory},
  edition       = {2},
  publisher     = {Plenum Press},
  address       = {New York},
  year          = {1990},
  isbn          = {978-1-4899-7291-0},
  doi           = {10.1007/978-1-4899-7291-0}
}

@article{Grozdanov:2026cut,
    author = "Grozdanov, Sa{\v{s}}o and Valach, Samuel and Vrbica, Mile",
    title = "{Bouncing geodesics, black hole singularities, and singularities of thermal correlators}",
    eprint = "2603.15598",
    archivePrefix = "arXiv",
    primaryClass = "hep-th",
    doi = "10.1007/JHEP08(2026)022",
    journal = "JHEP",
    volume = "08",
    pages = "022",
    year = "2026"
}

@article{Zhao:2025Frenkel,
    author        = {Zhao, Zi-Qiang and Nie, Zhang-Yu
                     and Zhang, Jing-Fei and Zhang, Xin},
    title         = {Characterized behaviors of black hole
                     thermodynamics in the supercritical region},
    journal       = {Chin. Phys. Lett.},
    volume        = {42},
    number        = {10},
    pages         = {101102},
    year          = {2025},
    doi           = {10.1088/0256-307X/42/10/101102},
    eprint        = {2504.04995},
    archivePrefix = {arXiv},
    primaryClass  = {gr-qc}
}

@article{Fidkowski:2003nf,
    author        = {Fidkowski, Lukasz and Hubeny, Veronika
                     and Kleban, Matthew and Shenker, Stephen},
    title         = {The Black Hole Singularity in {AdS/CFT}},
    journal       = {JHEP},
    volume        = {02},
    pages         = {014},
    year          = {2004},
    doi           = {10.1088/1126-6708/2004/02/014},
    eprint        = {hep-th/0306170},
    archivePrefix = {arXiv}
}

@article{Festuccia:2005pi,
    author        = {Festuccia, Guido and Liu, Hong},
    title         = {Excursions beyond the horizon: Black hole
                     singularities in {Yang-Mills} theories. {I}},
    journal       = {JHEP},
    volume        = {04},
    pages         = {044},
    year          = {2006},
    doi           = {10.1088/1126-6708/2006/04/044},
    eprint        = {hep-th/0506202},
    archivePrefix = {arXiv}
}

@article{JiaRangamani:2026Spectral,
    author        = {Jia, Hewei Frederic and Rangamani, Mukund},
    title         = {Exact holographic thermal spectral functions:
                     {OPE}, non-perturbative corrections, and
                     black hole singularity},
    year          = {2026},
    eprint        = {2604.10803},
    archivePrefix = {arXiv},
    primaryClass  = {hep-th}
}

@article{HartnollZhiboedov:2026,
  author        = {Hartnoll, Sean A. and Zhiboedov, Alexander},
  title         = {Can one hear the shape of a black hole
                     singularity?},
  journal       = {JHEP},
  volume        = {12},
  pages         = {003},
  year          = {2026},
  doi           = {10.1007/JHEP12(2026)003},
  eprint        = {2609.07514},
  archivePrefix = {arXiv},
  primaryClass  = {hep-th}
}

@article{ErnstDorfman:1975,
    author  = {Ernst, M. H. and Dorfman, J. R.},
    title   = {Nonanalytic dispersion relations for classical fluids.
               {II}. The general fluid},
    journal = {J. Stat. Phys.},
    volume  = {12},
    number  = {4},
    pages   = {311--359},
    year    = {1975},
    doi     = {10.1007/BF01012067}
}

@article{ErnstHaugeVanLeeuwen:1976II,
    author  = {Ernst, M. H. and Hauge, E. H.
               and van Leeuwen, J. M. J.},
    title   = {Asymptotic time behavior of correlation functions.
               {II}. Kinetic and potential terms},
    journal = {J. Stat. Phys.},
    volume  = {15},
    pages   = {7--22},
    year    = {1976},
    doi     = {10.1007/BF01012807}
}

@article{Kovtun:2004de,
  author        = {Kovtun, P. and Son, Dam T. and Starinets, Andrei O.},
  title         = {{Viscosity in strongly interacting quantum field theories from black hole physics}},
  journal       = {Phys. Rev. Lett.},
  volume        = {94},
  pages         = {111601},
  year          = {2005},
  doi           = {10.1103/PhysRevLett.94.111601},
  eprint        = {hep-th/0405231},
  archivePrefix = {arXiv},
  reportNumber  = {INT-PUB-04-09, UW-PT-04-04}
}

@unpublished{IvoKovtunStarinets:toappear,
    author = {Ivo, Victor and Kovtun, Pavel K. and Starinets, Andrei O.},
    title  = {The chiral and complex life of hydrodynamic modes in
              strongly coupled {$\mathcal{N}=4$} supersymmetric
              {Yang--Mills} theory at finite density},
    note   = {to appear}
}

@article{Kovtun:2011np,
    author        = {Kovtun, Pavel and Moore, Guy D. and
                     Romatschke, Paul},
    title         = {The stickiness of sound: An absolute lower
                     limit on viscosity and the breakdown of
                     second order relativistic hydrodynamics},
    journal       = {Phys. Rev. D},
    volume        = {84},
    pages         = {025006},
    year          = {2011},
    doi           = {10.1103/PhysRevD.84.025006},
    eprint        = {1104.1586},
    archivePrefix = {arXiv},
    primaryClass  = {hep-ph}
}

@article{Caron-Huot:2009kyg,
    author = "Caron-Huot, Simon and Saremi, Omid",
    title = "{Hydrodynamic Long-Time tails From Anti de Sitter Space}",
    eprint = "0909.4525",
    archivePrefix = "arXiv",
    primaryClass = "hep-th",
    doi = "10.1007/JHEP11(2010)013",
    journal = "JHEP",
    volume = "11",
    pages = "013",
    year = "2010"
}

@article{Son:2006em,
    author        = {Son, Dam T. and Starinets, Andrei O.},
    title         = {Hydrodynamics of {R}-charged black holes},
    journal       = {JHEP},
    volume        = {03},
    pages         = {052},
    year          = {2006},
    doi           = {10.1088/1126-6708/2006/03/052},
    eprint        = {hep-th/0601157},
    archivePrefix = {arXiv},
    primaryClass  = {hep-th}
}

@article{Mas:2006dy,
    author        = {Mas, Javier},
    title         = {Shear viscosity from {R}-charged {AdS} black holes},
    journal       = {JHEP},
    volume        = {03},
    pages         = {016},
    year          = {2006},
    doi           = {10.1088/1126-6708/2006/03/016},
    eprint        = {hep-th/0601144},
    archivePrefix = {arXiv},
    primaryClass  = {hep-th}
}

@article{AlderWainwright:1967,
    author  = {Alder, B. J. and Wainwright, T. E.},
    title   = {Velocity Autocorrelations for Hard Spheres},
    journal = {Physical Review Letters},
    volume  = {18},
    number  = {23},
    pages   = {988--990},
    year    = {1967},
    doi     = {10.1103/PhysRevLett.18.988}
}

@article{AlderWainwright:1970,
    author  = {Alder, B. J. and Wainwright, T. E.},
    title   = {Decay of the Velocity Autocorrelation Function},
    journal = {Physical Review A},
    volume  = {1},
    number  = {1},
    pages   = {18--21},
    year    = {1970},
    doi     = {10.1103/PhysRevA.1.18}
}

@article{MeierLaeseckeKabelac:2004,
    author  = {Meier, Karsten and Laesecke, Arno and Kabelac, Stephan},
    title   = {Transport coefficients of the {Lennard-Jones} model fluid.
               {I}. Viscosity},
    journal = {The Journal of Chemical Physics},
    volume  = {121},
    number  = {8},
    pages   = {3671--3687},
    year    = {2004},
    doi     = {10.1063/1.1770695}
}

@article{Grozdanov:2019uhi,
    author = "Grozdanov, Sa{\v{s}}o and Kovtun, Pavel K. and Starinets, Andrei O. and Tadi{\'c}, Petar",
    title = "{The complex life of hydrodynamic modes}",
    eprint = "1904.12862",
    archivePrefix = "arXiv",
    primaryClass = "hep-th",
    reportNumber = "MIT-CTP/5101, OUTP-19-02P",
    doi = "10.1007/JHEP11(2019)097",
    journal = "JHEP",
    volume = "11",
    pages = "097",
    year = "2019"
}

@article{Starinets:2002br,
    author = "Starinets, Andrei O.",
    title = "{Quasinormal modes of near extremal black branes}",
    eprint = "hep-th/0207133",
    archivePrefix = "arXiv",
    reportNumber = "INT-PUB-02-46",
    doi = "10.1103/PhysRevD.66.124013",
    journal = "Phys. Rev. D",
    volume = "66",
    pages = "124013",
    year = "2002"
}

@article{Dodelson:2026temperature,
    author        = {Dodelson, Matthew and Gupta, Om and
                     Mezei, M{\'a}rk and Wang, Diandian},
    title         = {On the temperature dependence of quasinormal
                     modes in {SYK} and holography},
    eprint        = {2606.22679},
    archivePrefix = {arXiv},
    primaryClass  = {hep-th},
    year          = {2026}
}

@article{Moore:2010bu,
    author = "Moore, Guy D. and Sohrabi, Kiyoumars A.",
    title = "{Kubo Formulae for Second-Order Hydrodynamic Coefficients}",
    eprint = "1007.5333",
    archivePrefix = "arXiv",
    primaryClass = "hep-ph",
    doi = "10.1103/PhysRevLett.106.122302",
    journal = "Phys. Rev. Lett.",
    volume = "106",
    pages = "122302",
    year = "2011"
}

@incollection{Grad:1963,
    author    = {Grad, Harold},
    title     = {Asymptotic Theory of the {Boltzmann} Equation, {II}},
    booktitle = {Rarefied Gas Dynamics},
    editor    = {Laurmann, J. A.},
    volume    = {1},
    pages     = {26--59},
    publisher = {Academic Press},
    address   = {New York},
    year      = {1963}
}

@article{Kurkela:2017xis,
    author = "Kurkela, Aleksi and Wiedemann, Urs Achim",
    title = "{Analytic structure of nonhydrodynamic modes in kinetic theory}",
    eprint = "1712.04376",
    archivePrefix = "arXiv",
    primaryClass = "hep-ph",
    reportNumber = "CERN-TH-2017-255",
    doi = "10.1140/epjc/s10052-019-7271-9",
    journal = "Eur. Phys. J. C",
    volume = "79",
    number = "9",
    pages = "776",
    year = "2019"
}

@article{Gavassino:2024rck,
    author = "Gavassino, Lorenzo",
    title = "{Gapless nonhydrodynamic modes in relativistic kinetic theory}",
    eprint = "2404.12327",
    archivePrefix = "arXiv",
    primaryClass = "nucl-th",
    doi = "10.1103/PhysRevResearch.6.L042043",
    journal = "Phys. Rev. Res.",
    volume = "6",
    number = "4",
    pages = "L042043",
    year = "2024"
}

@article{Gavassino:2026zsz,
    author = "Gavassino, Lorenzo",
    title = "{Quasinormal modes of relativistic Fokker-Planck kinetic theory}",
    eprint = "2601.19474",
    archivePrefix = "arXiv",
    primaryClass = "nucl-th",
    doi = "10.1103/6vfx-8kmm",
    journal = "Phys. Rev. D",
    volume = "114",
    number = "1",
    pages = "014018",
    year = "2026"
}

@article{Brants:2024wrx,
    author = "Brants, Robbe",
    title = "{New insights into the analytic structure of correlation functions via kinetic theory}",
    eprint = "2409.09022",
    archivePrefix = "arXiv",
    primaryClass = "hep-th",
    doi = "10.1103/PhysRevD.110.116027",
    journal = "Phys. Rev. D",
    volume = "110",
    number = "11",
    pages = "116027",
    year = "2024"
}

@article{Romatschke:2015gic,
    author = "Romatschke, Paul",
    title = "{Retarded correlators in kinetic theory: branch cuts, poles and hydrodynamic onset transitions}",
    eprint = "1512.02641",
    archivePrefix = "arXiv",
    primaryClass = "hep-th",
    doi = "10.1140/epjc/s10052-016-4169-7",
    journal = "Eur. Phys. J. C",
    volume = "76",
    number = "6",
    pages = "352",
    year = "2016"
}

@article{Bajec:2024jez,
    author = "Bajec, Matej and Grozdanov, Sa{\v{s}}o and Soloviev, Alexander",
    title = "{Spectra of correlators in the relaxation time approximation of kinetic theory}",
    eprint = "2403.17769",
    archivePrefix = "arXiv",
    primaryClass = "hep-th",
    doi = "10.1007/JHEP08(2024)065",
    journal = "JHEP",
    volume = "08",
    pages = "065",
    year = "2024"
}

@article{Rocha:2024cge,
  author        = {Rocha, Gabriel S. and Danhoni, Isabella and Ingles, Kevin and Denicol, Gabriel S. and Noronha, Jorge},
  title         = {Branch-cut in the shear-stress response function of massless {$\lambda\varphi^4$} with {Boltzmann} statistics},
  journal       = {Phys. Rev. D},
  volume        = {110},
  number        = {7},
  pages         = {076003},
  year          = {2024},
  doi           = {10.1103/PhysRevD.110.076003},
  eprint        = {2404.04679},
  archivePrefix = {arXiv},
  primaryClass  = {nucl-th}
}

@article{Hartnoll:2005ju,
    author = "Hartnoll, Sean A. and Kumar, S. Prem",
    title = "{AdS black holes and thermal Yang-Mills correlators}",
    eprint = "hep-th/0508092",
    archivePrefix = "arXiv",
    reportNumber = "DAMTP-2005-73",
    doi = "10.1088/1126-6708/2005/12/036",
    journal = "JHEP",
    volume = "12",
    pages = "036",
    year = "2005"
}

@article{Moore:2018mma,
    author = "Moore, Guy D.",
    title = "{Stress-stress correlator in $\phi^{4}$ theory: poles or a cut?}",
    eprint = "1803.00736",
    archivePrefix = "arXiv",
    primaryClass = "hep-ph",
    reportNumber = "CRC-TR 211, CRC-TR-211",
    doi = "10.1007/JHEP05(2018)084",
    journal = "JHEP",
    volume = "05",
    pages = "084",
    year = "2018"
}

@article{Kovtun:2005ev,
    author = "Kovtun, Pavel K. and Starinets, Andrei O.",
    title = "{Quasinormal modes and holography}",
    eprint = "hep-th/0506184",
    archivePrefix = "arXiv",
    reportNumber = "NSF-KITP-05-41",
    doi = "10.1103/PhysRevD.72.086009",
    journal = "Phys. Rev. D",
    volume = "72",
    pages = "086009",
    year = "2005"
}

@article{Grozdanov:2016fkt,
    author = "Grozdanov, Sa{\v{s}}o and Starinets, Andrei O.",
    title = "{Second-order transport, quasinormal modes and zero-viscosity limit in the Gauss-Bonnet holographic fluid}",
    eprint = "1611.07053",
    archivePrefix = "arXiv",
    primaryClass = "hep-th",
    reportNumber = "OUTP-16-21P",
    doi = "10.1007/JHEP03(2017)166",
    journal = "JHEP",
    volume = "03",
    pages = "166",
    year = "2017"
}

@article{Buchel:2004di,
    author = "Buchel, Alex and Liu, James T. and Starinets, Andrei O.",
    title = "{Coupling constant dependence of the shear viscosity in N=4 supersymmetric Yang-Mills theory}",
    eprint = "hep-th/0406264",
    archivePrefix = "arXiv",
    reportNumber = "UWO-TH-04-08, MCTP-04-35",
    doi = "10.1016/j.nuclphysb.2004.11.055",
    journal = "Nucl. Phys. B",
    volume = "707",
    pages = "56--68",
    year = "2005"
}

@article{Buchel:2008sh,
  author        = {Buchel, Alex},
  title         = {{Resolving disagreement for eta/s in a CFT plasma at finite coupling}},
  journal       = {Nucl. Phys. B},
  volume        = {803},
  pages         = {166--170},
  year          = {2008},
  doi           = {10.1016/j.nuclphysb.2008.05.024},
  eprint        = {0805.2683},
  archivePrefix = {arXiv},
  primaryClass  = {hep-th}
}

@article{Miranda:2008,
    author        = {Miranda, Alex S. and Morgan, Jaqueline and Zanchin, Vilson T.},
    title         = {Quasinormal modes of plane-symmetric black holes according to the {AdS/CFT} correspondence},
    journal       = {JHEP},
    volume        = {11},
    pages         = {030},
    year          = {2008},
    doi           = {10.1088/1126-6708/2008/11/030},
    eprint        = {0809.0297},
    archivePrefix = {arXiv},
    primaryClass  = {hep-th}
}

@article{Baggioli:2018,
    author        = {Baggioli, Matteo and Trachenko, Kostya},
    title         = {Low frequency propagating shear waves in holographic liquids},
    journal       = {JHEP},
    volume        = {03},
    pages         = {093},
    year          = {2019},
    doi           = {10.1007/JHEP03(2019)093},
    eprint        = {1807.10530},
    archivePrefix = {arXiv},
    primaryClass  = {hep-th}
}

@article{Grozdanov:2018,
    author        = {Grozdanov, Sa{\v{s}}o and Lucas, Andrew and Poovuttikul, Napat},
    title         = {Holography and hydrodynamics with weakly broken symmetries},
    journal       = {Phys. Rev. D},
    volume        = {99},
    number        = {8},
    pages         = {086012},
    year          = {2019},
    doi           = {10.1103/PhysRevD.99.086012},
    eprint        = {1810.10016},
    archivePrefix = {arXiv},
    primaryClass  = {hep-th}
}

@article{Heyes:2019,
  author  = {Heyes, D. M. and Smith, E. R. and Dini, D.},
  title   = {Shear stress relaxation and diffusion in simple liquids by molecular
             dynamics simulations: Analytic expressions and paths to viscosity},
  journal = {J. Chem. Phys.},
  volume  = {150},
  pages   = {174504},
  year    = {2019},
  doi     = {10.1063/1.5095501}
}

@article{ChtchelkatchevRyltsev:2015,
  author        = {Chtchelkatchev, N. M. and Ryltsev, R. E.},
  title         = {Complex singularities of the fluid velocity autocorrelation function},
  journal       = {JETP Letters},
  volume        = {102},
  pages         = {643--649},
  year          = {2015},
  doi           = {10.1134/S0021364015220038},
  eprint        = {1507.04532},
  archivePrefix = {arXiv}
}

@article{PhysRevLett.111.145901,
  title = {``Liquid-Gas'' Transition in the Supercritical Region: Fundamental Changes in the Particle Dynamics},
  author = {Brazhkin, V. V. and Fomin, Yu. D. and Lyapin, A. G. and Ryzhov, V. N. and Tsiok, E. N. and Trachenko, Kostya},
  journal = {Phys. Rev. Lett.},
  volume = {111},
  issue = {14},
  pages = {145901},
  numpages = {5},
  year = {2013},
  month = {Oct},
  publisher = {American Physical Society},
  doi = {10.1103/PhysRevLett.111.145901},
  url = {https://link.aps.org/doi/10.1103/PhysRevLett.111.145901}
}

@article{Kovtun:2012rj,
    author = "Kovtun, Pavel",
    title = "{Lectures on hydrodynamic fluctuations in relativistic theories}",
    eprint = "1205.5040",
    archivePrefix = "arXiv",
    primaryClass = "hep-th",
    doi = "10.1088/1751-8113/45/47/473001",
    journal = "J. Phys. A",
    volume = "45",
    pages = "473001",
    year = "2012"
}

@book{LandauLifshitz1987,
    author    = {Landau, L. D. and Lifshitz, E. M.},
    title     = {Fluid Mechanics},
    series    = {Course of Theoretical Physics},
    volume    = {6},
    edition   = {2},
    publisher = {Pergamon Press},
    address   = {Oxford},
    year      = {1987},
    isbn      = {978-0-08-033933-7},
    note      = {Second English edition, revised; translated from the Russian
                 by J. B. Sykes and W. H. Reid}
}

@article{Kovtun:2003vj,
    author = "Kovtun, Pavel and Yaffe, Laurence G.",
    title = "{Hydrodynamic fluctuations, long time tails, and supersymmetry}",
    eprint = "hep-th/0303010",
    archivePrefix = "arXiv",
    reportNumber = "UW-PT-03-05",
    doi = "10.1103/PhysRevD.68.025007",
    journal = "Phys. Rev. D",
    volume = "68",
    pages = "025007",
    year = "2003"
}

@book{Forster1975,
    author    = {Forster, Dieter},
    title     = {Hydrodynamic Fluctuations, Broken Symmetry, and Correlation Functions},
    publisher = {W. A. Benjamin},
    address   = {Reading, Massachusetts},
    year      = {1975}
}

@article{Aharony:2008ug,
    author = "Aharony, Ofer and Bergman, Oren and Jafferis, Daniel Louis and Maldacena, Juan",
    title = "{N=6 Superconformal Chern-Simons-Matter Theories, M2-Branes and Their Gravity Duals}",
    eprint = "0806.1218",
    archivePrefix = "arXiv",
    primaryClass = "hep-th",
    doi = "10.1088/1126-6708/2008/10/091",
    journal = "JHEP",
    volume = "10",
    pages = "091",
    year = "2008"
}

@book{Ammon:2015wua,
    author = "Ammon, Martin and Erdmenger, Johanna",
    title = "{Gauge/Gravity Duality: Foundations and Applications}",
    publisher = "Cambridge University Press",
    year = "2015",
    doi = "10.1017/CBO9780511846373"
}

@book{Zaanen:2015oix,
    author = "Zaanen, Jan and Liu, Yan and Sun, Ya-Wen and Schalm, Koenraad",
    title = "{Holographic Duality in Condensed Matter Physics}",
    publisher = "Cambridge University Press",
    year = "2015",
    doi = "10.1017/CBO9781139942492"
}

@book{CasalderreySolana:2014,
    author = "Casalderrey-Solana, Jorge and Liu, Hong and Mateos, David
              and Rajagopal, Krishna and Wiedemann, Urs Achim",
    title = "{Gauge/String Duality, Hot QCD and Heavy Ion Collisions}",
    publisher = "Cambridge University Press",
    year = "2014",
    eprint = "1101.0618",
    archivePrefix = "arXiv",
    primaryClass = "hep-th",
    doi = "10.1017/CBO9781139136747"
}

@book{Hartnoll:2018xx,
    author = "Hartnoll, Sean A. and Lucas, Andrew and Sachdev, Subir",
    title = "{Holographic Quantum Matter}",
    publisher = "MIT Press",
    year = "2018",
    isbn = "978-0-262-03843-0"
}

@article{Aharony:1999ti,
    author = "Aharony, Ofer and Gubser, Steven S. and Maldacena, Juan M.
              and Ooguri, Hirosi and Oz, Yaron",
    title = "{Large N Field Theories, String Theory and Gravity}",
    eprint = "hep-th/9905111",
    archivePrefix = "arXiv",
    reportNumber = "CERN-TH-99-122",
    doi = "10.1016/S0370-1573(99)00083-6",
    journal = "Phys. Rept.",
    volume = "323",
    pages = "183--386",
    year = "2000"
}

@article{Son:2002sd,
    author = "Son, Dam T. and Starinets, Andrei O.",
    title = "{Minkowski-space correlators in AdS/CFT correspondence:
              Recipe and applications}",
    eprint = "hep-th/0205051",
    archivePrefix = "arXiv",
    doi = "10.1088/1126-6708/2002/09/042",
    journal = "JHEP",
    volume = "09",
    pages = "042",
    year = "2002"
}

@article{Teaney:2006nc,
    author = "Teaney, Derek",
    title = "{Finite temperature spectral densities of momentum and R-charge correlators in N=4 Yang Mills theory}",
    eprint = "hep-ph/0602044",
    archivePrefix = "arXiv",
    doi = "10.1103/PhysRevD.74.045025",
    journal = "Phys. Rev. D",
    volume = "74",
    pages = "045025",
    year = "2006"
}

@article{Kovtun:2006pf,
    author = "Kovtun, Pavel and Starinets, Andrei",
    title = "{Thermal spectral functions of strongly coupled N=4 supersymmetric Yang-Mills theory}",
    eprint = "hep-th/0602059",
    archivePrefix = "arXiv",
    reportNumber = "NSF-KITP-06-06",
    doi = "10.1103/PhysRevLett.96.131601",
    journal = "Phys. Rev. Lett.",
    volume = "96",
    pages = "131601",
    year = "2006"
}

@article{Grozdanov:2018gfx,
    author = "Grozdanov, Sa{\v{s}}o and Starinets, Andrei O.",
    title = "{Adding new branches to the {\textquotedblleft}Christmas tree{\textquotedblright} of the quasinormal spectrum of black branes}",
    eprint = "1812.09288",
    archivePrefix = "arXiv",
    primaryClass = "hep-th",
    reportNumber = "MIT-CTP/5092, OUTP-18-10P",
    doi = "10.1007/JHEP04(2019)080",
    journal = "JHEP",
    volume = "04",
    pages = "080",
    year = "2019"
}

@article{Grozdanov:2021jfw,
    author = "Grozdanov, Sa{\v{s}}o and Starinets, Andrei O. and Tadi{\'c}, Petar",
    title = "{Hydrodynamic dispersion relations at finite coupling}",
    eprint = "2104.11035",
    archivePrefix = "arXiv",
    primaryClass = "hep-th",
    reportNumber = "OUTP-21-11P",
    doi = "10.1007/JHEP06(2021)180",
    journal = "JHEP",
    volume = "06",
    pages = "180",
    year = "2021"
}

@article{Casalderrey-Solana:2018rle,
    author = "Casalderrey-Solana, Jorge and Grozdanov, Sa{\v{s}}o and Starinets, Andrei O.",
    title = "{Transport Peak in the Thermal Spectral Function of $\mathcal N=4$ Supersymmetric Yang-Mills Plasma at Intermediate Coupling}",
    eprint = "1806.10997",
    archivePrefix = "arXiv",
    primaryClass = "hep-th",
    reportNumber = "MIT-CTP/5008, OUTP-18-03P, MIT-CTP-5008",
    doi = "10.1103/PhysRevLett.121.191603",
    journal = "Phys. Rev. Lett.",
    volume = "121",
    number = "19",
    pages = "191603",
    year = "2018"
}

@article{Grozdanov:2016vgg,
    author = "Grozdanov, Sa{\v{s}}o and Kaplis, Nikolaos and Starinets, Andrei O.",
    title = "{From strong to weak coupling in holographic models of thermalization}",
    eprint = "1605.02173",
    archivePrefix = "arXiv",
    primaryClass = "hep-th",
    reportNumber = "OUTP-16-11P, INT-PUB-15-076",
    doi = "10.1007/JHEP07(2016)151",
    journal = "JHEP",
    volume = "07",
    pages = "151",
    year = "2016"
}

@article{Myers:2007we,
    author = "Myers, Robert C. and Starinets, Andrei O. and Thomson, Rowan M.",
    title = "{Holographic spectral functions and diffusion constants for fundamental matter}",
    eprint = "0706.0162",
    archivePrefix = "arXiv",
    primaryClass = "hep-th",
    doi = "10.1088/1126-6708/2007/11/091",
    journal = "JHEP",
    volume = "11",
    pages = "091",
    year = "2007"
}

@article{Nunez:2003eq,
    author = "Nunez, Alvaro and Starinets, Andrei O.",
    title = "{AdS / CFT correspondence, quasinormal modes, and thermal correlators in N=4 SYM}",
    eprint = "hep-th/0302026",
    archivePrefix = "arXiv",
    reportNumber = "NYU-TH-03-02-01, INT-PUB-03-02",
    doi = "10.1103/PhysRevD.67.124013",
    journal = "Phys. Rev. D",
    volume = "67",
    pages = "124013",
    year = "2003"
}

@article{Herzog:2007ij,
    author = "Herzog, Christopher P. and Kovtun, Pavel and Sachdev, Subir and Son, Dam Thanh",
    title = "{Quantum critical transport, duality, and M-theory}",
    eprint = "hep-th/0701036",
    archivePrefix = "arXiv",
    reportNumber = "NSF-KITP-06-129, INT-PUB-07-01",
    doi = "10.1103/PhysRevD.75.085020",
    journal = "Phys. Rev. D",
    volume = "75",
    pages = "085020",
    year = "2007"
}

@article{Herzog:2002fn,
    author = "Herzog, Christopher P.",
    title = "{The Hydrodynamics of M theory}",
    eprint = "hep-th/0210126",
    archivePrefix = "arXiv",
    reportNumber = "NSF-ITP-02-155",
    doi = "10.1088/1126-6708/2002/12/026",
    journal = "JHEP",
    volume = "12",
    pages = "026",
    year = "2002"
}

@article{Policastro:2001yc,
  author        = {Policastro, G. and Son, Dam T. and Starinets, Andrei O.},
  title         = {{The Shear viscosity of strongly coupled N=4 supersymmetric Yang-Mills plasma}},
  journal       = {Phys. Rev. Lett.},
  volume        = {87},
  pages         = {081601},
  year          = {2001},
  doi           = {10.1103/PhysRevLett.87.081601},
  eprint        = {hep-th/0104066},
  archivePrefix = {arXiv},
  reportNumber  = {NYU-TH-01-04-02, SNS-PH-01-05}
}

@article{PhysRevE.92.042166,
  title = {Time dependence of the velocity autocorrelation function of a fluid: An eigenmode analysis of dynamical processes},
  author = {Bellissima, S. and Neumann, M. and Guarini, E. and Bafile, U. and Barocchi, F.},
  journal = {Phys. Rev. E},
  volume = {92},
  issue = {4},
  pages = {042166},
  numpages = {8},
  year = {2015},
  month = {Oct},
  publisher = {American Physical Society},
  doi = {10.1103/PhysRevE.92.042166},
  url = {https://link.aps.org/doi/10.1103/PhysRevE.92.042166}
}

@article{PhysRevE.95.012108,
  title = {Density of states and dynamical crossover in a dense fluid revealed by exponential mode analysis of the velocity autocorrelation function},
  author = {Bellissima, S. and Neumann, M. and Guarini, E. and Bafile, U. and Barocchi, F.},
  journal = {Phys. Rev. E},
  volume = {95},
  issue = {1},
  pages = {012108},
  numpages = {14},
  year = {2017},
  month = {Jan},
  publisher = {American Physical Society},
  doi = {10.1103/PhysRevE.95.012108},
  url = {https://link.aps.org/doi/10.1103/PhysRevE.95.012108}
}

@Article{LAMMPS,
  author = "A. P. Thompson and H. M. Aktulga and R. Berger and
     D. S. Bolintineanu and W. M. Brown and P. S. Crozier and
     P. J. in 't Veld and A. Kohlmeyer and S. G. Moore and T. D. Nguyen and
     R. Shan and M. J. Stevens and J. Tranchida and C. Trott and S. J. Plimpton",
  title = "{LAMMPS} - a flexible simulation tool for
     particle-based materials modeling at the
     atomic, meso, and continuum scales",
  journal = "Comp. Phys. Comm.",
  volume =  "271",
  pages =   "108171",
  year =    "2022",
  doi = "10.1016/j.cpc.2021.108171"
}

@ARTICLE{56027,
  author={Hua, Y. and Sarkar, T.K.},
  journal={IEEE Transactions on Acoustics, Speech, and Signal Processing}, 
  title={Matrix pencil method for estimating parameters of exponentially damped/undamped sinusoids in noise}, 
  year={1990},
  volume={38},
  number={5},
  pages={814-824},
  doi={10.1109/29.56027}}

@article{Dodelson:2024atp,
    author = "Dodelson, Matthew",
    title = "{Ringdown in the SYK model}",
    eprint = "2408.05790",
    archivePrefix = "arXiv",
    primaryClass = "hep-th",
    reportNumber = "CERN-TH-2024-135",
    doi = "10.21468/SciPostPhys.19.3.081",
    journal = "SciPost Phys.",
    volume = "19",
    number = "3",
    pages = "081",
    year = "2025"
}

@article{PhysRevE.85.022102,
  title = {Exact exponential function solution of the generalized Langevin equation for autocorrelation functions of many-body systems},
  author = {Barocchi, Fabrizio and Bafile, Ubaldo and Sampoli, Marco},
  journal = {Phys. Rev. E},
  volume = {85},
  issue = {2},
  pages = {022102},
  numpages = {4},
  year = {2012},
  month = {Feb},
  publisher = {American Physical Society},
  doi = {10.1103/PhysRevE.85.022102},
  url = {https://link.aps.org/doi/10.1103/PhysRevE.85.022102}
}

@book{lanczos1956applied,
  title={Applied Analysis},
  author={Lanczos, Cornelius},
  year={1956},
  publisher={Prentice-Hall},
  address={Englewood Cliffs, NJ}
}

@article{Berti:2007dg,
    author = "Berti, Emanuele and Cardoso, Vitor and Gonzalez, Jose A. and Sperhake, Ulrich",
    title = "{Mining information from binary black hole mergers: A Comparison of estimation methods for complex exponentials in noise}",
    eprint = "gr-qc/0701086",
    archivePrefix = "arXiv",
    doi = "10.1103/PhysRevD.75.124017",
    journal = "Phys. Rev. D",
    volume = "75",
    pages = "124017",
    year = "2007"
}

@ARTICLE{370583,
  author={Sarkar, T.K. and Pereira, O.},
  journal={IEEE Antennas and Propagation Magazine}, 
  title={Using the matrix pencil method to estimate the parameters of a sum of complex exponentials}, 
  year={1995},
  volume={37},
  number={1},
  pages={48-55},
  doi={10.1109/74.370583}}

@article{c4048c8f-6ca9-3965-96a3-653ab8996955,
  author        = {Gideon Schwarz},
  title         = {Estimating the Dimension of a Model},
  journal       = {The Annals of Statistics},
  volume        = {6},
  number        = {2},
  pages         = {461--464},
  publisher     = {Institute of Mathematical Statistics},
  year          = {1978},
  doi           = {10.1214/aos/1176344136},
  url           = {http://www.jstor.org/stable/2958889},
  issn          = {00905364, 21688966},
  urldate       = {2026-09-10}
}

@article{e89fac9c-03d7-3e22-aa30-08f5596f8fce,
  author        = {B. Efron},
  title         = {Bootstrap Methods: Another Look at the Jackknife},
  journal       = {The Annals of Statistics},
  volume        = {7},
  number        = {1},
  pages         = {1--26},
  publisher     = {Institute of Mathematical Statistics},
  year          = {1979},
  doi           = {10.1214/aos/1176344552},
  url           = {http://www.jstor.org/stable/2958830},
  issn          = {00905364, 21688966},
  urldate       = {2026-09-10}
}

@article{Vrabec10052006,
  author        = {Jadran Vrabec and Gaurav Kumar Kedia and Guido Fuchs and Hans Hasse},
  title         = {Comprehensive study of the vapour–liquid coexistence of the truncated and shifted Lennard–Jones fluid including planar and spherical interface properties},
  journal       = {Molecular Physics},
  volume        = {104},
  number        = {9},
  pages         = {1509--1527},
  publisher     = {Taylor \& Francis},
  year          = {2006},
  doi           = {10.1080/00268970600556774},
  url           = { 
    
        https://doi.org/10.1080/00268970600556774
}
}

@book{ChapmanCowling1970,
  author        = {Chapman, Sydney and Cowling, T. G.},
  title         = {The Mathematical Theory of Non-Uniform Gases},
  edition       = {3},
  publisher     = {Cambridge University Press},
  year          = {1970}
}

@book {MR151255,
    AUTHOR = {Uhlenbeck, G. E. and Ford, G. W.},
     TITLE = {Lectures in statistical mechanics},
    SERIES = {Lectures in Applied Mathematics (Proceedings of the Summer
              Seminar, Boulder, Colorado, 1960)},
    VOLUME = {Vol. I},
      NOTE = {With an appendix on quantum statistics of interacting
              particles by E. W. Montroll},
 PUBLISHER = {American Mathematical Society, Providence, RI},
      YEAR = {1963},
     PAGES = {x+181},
   MRCLASS = {82.00},
  MRNUMBER = {151255},
MRREVIEWER = {R.\ Balescu},
}

@article {MR155541,
    AUTHOR = {Grad, Harold},
     TITLE = {Asymptotic theory of the {B}oltzmann equation},
   JOURNAL = {Phys. Fluids},
  FJOURNAL = {The Physics of Fluids},
    VOLUME = {6},
      YEAR = {1963},
     PAGES = {147--181},
      ISSN = {0031-9171},
   MRCLASS = {76.35 (76.60)},
  MRNUMBER = {155541},
MRREVIEWER = {J.\ Naze},
       DOI = {10.1063/1.1706716},
       URL = {https://doi.org/10.1063/1.1706716},
}

@book {MR1313028,
    AUTHOR = {Cercignani, Carlo},
     TITLE = {The {B}oltzmann equation and its applications},
    SERIES = {Applied Mathematical Sciences},
    VOLUME = {67},
 PUBLISHER = {Springer-Verlag, New York},
      YEAR = {1988},
     PAGES = {xii+455},
      ISBN = {0-387-96637-4},
   MRCLASS = {82C40 (35Q99 45G10 76P05)},
  MRNUMBER = {1313028},
       DOI = {10.1007/978-1-4612-1039-9},
       URL = {https://doi.org/10.1007/978-1-4612-1039-9},
}

@article{10.1063/1.1701689,
  author  = {Barker, J. A. and Henderson, D.},
  title   = {Perturbation theory and equation of state for fluids. {II}. {A} successful theory of liquids},
  journal = {J. Chem. Phys.},
  volume  = {47},
  pages   = {4714},
  year    = {1967},
  doi     = {10.1063/1.1701689}
}

@article{Liu:2018kfw,
    author = "Liu, Hong and Glorioso, Paolo",
    title = "{Lectures on non-equilibrium effective field theories and fluctuating hydrodynamics}",
    eprint = "1805.09331",
    archivePrefix = "arXiv",
    primaryClass = "hep-th",
    reportNumber = "MIT-CTP/5018; EFI-18-8, MIT-CTP-5018, EFI-18-8",
    doi = "10.22323/1.305.0008",
    journal = "PoS",
    volume = "TASI2017",
    pages = "008",
    year = "2018"
}

@article{Baier:2007ix,
    author = "Baier, Rudolf and Romatschke, Paul and Son, Dam Thanh and Starinets, Andrei O. and Stephanov, Mikhail A.",
    title = "{Relativistic viscous hydrodynamics, conformal invariance, and holography}",
    eprint = "0712.2451",
    archivePrefix = "arXiv",
    primaryClass = "hep-th",
    reportNumber = "BI-TP-2007-29, INT-PUB-07-45, SHEP-07-47",
    doi = "10.1088/1126-6708/2008/04/100",
    journal = "JHEP",
    volume = "04",
    pages = "100",
    year = "2008"
}

@article{Bhattacharyya:2007vjd,
    author = "Bhattacharyya, Sayantani and Hubeny, Veronika E and Minwalla, Shiraz and Rangamani, Mukund",
    title = "{Nonlinear Fluid Dynamics from Gravity}",
    eprint = "0712.2456",
    archivePrefix = "arXiv",
    primaryClass = "hep-th",
    reportNumber = "TIFR-TH-07-44, DCPT-07-73, NI07097",
    doi = "10.1088/1126-6708/2008/02/045",
    journal = "JHEP",
    volume = "02",
    pages = "045",
    year = "2008"
}

@article{Buchel:2008bz,
    author = "Buchel, Alex and Paulos, Miguel",
    title = "{Relaxation time of a CFT plasma at finite coupling}",
    eprint = "0806.0788",
    archivePrefix = "arXiv",
    primaryClass = "hep-th",
    reportNumber = "UWO-TH-08-9, DAMTP-2008-49",
    doi = "10.1016/j.nuclphysb.2008.07.002",
    journal = "Nucl. Phys. B",
    volume = "805",
    pages = "59--71",
    year = "2008"
}

@article{Grozdanov:2014kva,
    author = "Grozdanov, Sa{\v{s}}o and Starinets, Andrei O.",
    title = "{On the universal identity in second order hydrodynamics}",
    eprint = "1412.5685",
    archivePrefix = "arXiv",
    primaryClass = "hep-th",
    reportNumber = "OUTP-14-20P",
    doi = "10.1007/JHEP03(2015)007",
    journal = "JHEP",
    volume = "03",
    pages = "007",
    year = "2015"
}

@article{Pedersen2013,
    author = {Pedersen, Ulf R.},
    title = {Direct calculation of the solid-liquid Gibbs free energy difference in a single equilibrium simulation},
    journal = {The Journal of Chemical Physics},
    volume = {139},
    number = {10},
    pages = {104102},
    year = {2013},
    month = {09},
    issn = {0021-9606},
    doi = {10.1063/1.4818747},
    url = {https://doi.org/10.1063/1.4818747},
}

\end{document}